%% file: main.tex
\pdfoutput=1
\documentclass[11pt,a4paper]{article}
\usepackage[T1]{fontenc}
\usepackage[utf8]{inputenc}
\usepackage{newtxtext}
\usepackage{amsmath,amssymb,amsthm}
\usepackage{newtxmath}
\usepackage{microtype}
\usepackage[margin=20mm]{geometry}
\usepackage{booktabs}
\usepackage{array}
\usepackage{tabularx}
\usepackage{multirow}
\usepackage{float}
\usepackage{graphicx}
\usepackage{xcolor}
\usepackage{xurl}
\usepackage[authoryear,round]{natbib}
\usepackage{longtable}
\usepackage[colorlinks=true,linkcolor=blue!55!black,citecolor=blue!55!black,urlcolor=blue!55!black]{hyperref}
\providecommand{\doi}[1]{doi:\,\href{https://doi.org/#1}{\nolinkurl{#1}}}
\input{generated/numbers}

\newfloat{algorithm}{tbp}{loa}
\floatname{algorithm}{Algorithm}
\newtheorem{proposition}{Proposition}
\newcommand{\uV}{\,\mu\text{V}}

\hypersetup{
  pdftitle={Model-agnostic calibration of deep reconstruction models for valid event-related potential inference from corrupted EEG},
  pdfauthor={Xiao Jia}
}

\title{\textbf{Model-agnostic calibration of deep reconstruction models for valid event-related potential inference from corrupted EEG}}
\author{Xiao Jia\\[0.35em]
\normalsize School of Artificial Intelligence, The Chinese University of Hong Kong, Shenzhen, China\\
\normalsize \href{mailto:xiaojia@link.cuhk.edu.cn}{xiaojia@link.cuhk.edu.cn} \quad|\quad ORCID: \href{https://orcid.org/0009-0006-7711-4067}{0009-0006-7711-4067}}
\date{}

\begin{document}
\maketitle

\begin{abstract}
Deep time-series imputers and electroencephalography (EEG) foundation models recover realistic waveforms from corrupted recordings, yet valid scientific measurement requires accurate individual inference beyond population fidelity. In event-related potential (ERP) studies, artifacts routinely contaminate epochs. Discarding trials inflates variance and attrition, whereas substituting reconstructed waveforms introduces cross-subject amortization bias because population models target cohort expectations while individual ERPs vary widely. Direct substitution shrinks contrasts toward cohort means ($\beta = 0.83$), degrades interval coverage, and yields larger error than 25\% trial rejection across \vDirWorseRa\ cognitive comparisons (7/9 with condition-labeled predictors). We introduce CalibEEG, a model-agnostic framework separating cross-subject prediction from finite-population inference across irregular three-dimensional masks. Evaluating any fixed predictor strictly outside the readout via covering shadow masks lets clean residuals cancel participant bias under mask exchangeability while exporting completed epochs whose average matches the calibrated ERP. Vectorized positive-semidefinite multi-block covariance provides finite-sample intervals paired with a common-support propensity gate. Across five benchmarks (63 unique participants; \vNsubTotal\ participant--paradigm records), seven predictor families, and four regimes, CalibEEG cut bias $\vBiasRatioRaMin$--$\vBiasRatioRaMax$-fold ($\beta = 1.00$), reduced error up to $\vBestRaMax\%$ on temporal gaps and $\vBestRdMax$--$\vBestRcMax\%$ on artifact-triggered and bad-channel masks, and achieved $\vCovRbMed$--$\vCovRdMed\%$ median 95\% coverage. On raw ERP CORE recordings (30 participants; 90 sessions), CalibEEG retained 99.7\% of all epochs with up to $1.20\times$ precision in high-loss N170 participants, while ablations verify an exact Euclidean phase cone ($\rho > r/2$) governing relative variance gains over a native baseline.
\end{abstract}


% =====================================================================================
\section{Introduction}
\label{sec:intro}
Event-related potentials (ERPs) remain a cornerstone of human cognitive and clinical electrophysiology. The N400 indexes semantic retrieval and integration \citep{kutas2011n400}, the N170 face-selective structural encoding \citep{bentin1996n170}, the P3 attentional and context updating \citep{polich2007p300}, and the late positive potential (LPP) sustained affective engagement \citep{hajcak2010emotion}. Across these domains, the primary inferential target is a within-participant linear contrast between condition averages of time-locked trials \citep{luck2014erp,kappenman2021erpcore}. Every paradigm confronts the same empirical bottleneck: a sizeable fraction of recorded trials is contaminated by ocular blinks, saccades, myogenic bursts, electrode pop-offs or amplifier transients. Standard preprocessing pipelines---threshold or data-driven epoch rejection \citep{jas2017autoreject,bailey2023relax,bigdely2015prep}, independent-component decomposition and classification \citep{delorme2004eeglab,piontonachini2019iclabel}, and artifact subspace reconstruction \citep{chang2020asr}---ultimately either discard damaged epochs or spatially interpolate affected channels. Discarding preserves nominal unbiasedness under completely random artifact occurrence, yet losing a fraction $q$ of trials inflates condition-mean variance by $(1-q)^{-1}$ and scales standardized measurement error (SME) by $(1-q)^{-1/2}$ \citep{luck2021sme}. That variance inflation directly erodes statistical power \citep{boudewyn2018trials}. In clinical, pediatric or dense-array affective cohorts where clean trial counts are constrained, rejection frequently forces the exclusion of entire participants and exacerbates limited-data attrition \citep{kappenman2016clinical,tabejamaat2025eegcluster}.

Signal reconstruction offers an appealing route to recovering lost trials, and reconstruction models have advanced rapidly across physical, statistical and deep-learning traditions. Classical spherical-spline interpolation grounded in scalp surface Laplacians \citep{perrin1989spherical,dong2021resit} has been joined by multivariate imputation by chained equations \citep{rubin1987mi,vanbuuren2011mice,ciarleglio2022functional} and reproducing-kernel regression \citep{scholkopf2002kernels}. Recent neural architectures extend further to diagonally masked self-attention networks \citep{du2023saits}, conditional score-based diffusion and state-space models tailored to neural time series \citep{tashiro2021csdi,vetter2024diffusion,liu2022sri,wang2026dbscf,liu2026taste,norskov2025eeg2erp,valdesjara2026rddmpi}, and large-scale EEG foundation models pretrained via self-supervision on thousands of hours of heterogeneous recordings \citep{kostas2021bendr,yang2023biot,jiang2024labram,wang2024eegpt,jiang2025neurolm,wang2025cbramod,warner2026zuna,yin2024gitgan,zhang2025pssseeeg}. Rapid gains in single-trial waveform fidelity have accordingly motivated direct replacement of corrupted EEG segments prior to standard ERP averaging and statistical testing.

The rapid rise of large-scale EEG foundation models rests on an intuitive premise: that higher single-trial waveform fidelity automatically yields more accurate downstream ERP estimates. Direct substitution, however, encounters a structural statistical barrier that this study formalizes as the cross-subject amortization paradox. At its core, a reconstruction model trained across external cohorts is optimized to predict what an average brain produces, whereas an ERP experiment seeks to measure what one specific participant's brain actually produced. Formally, by the $L^2$ Bayes-risk projection property, any reconstruction model fitted on external participants to minimize expected squared error targets the population conditional expectation $f^\ast(\mathbf Y_{\mathrm{vis}},g)=\mathbb{E}_{\mathrm{pop}}[\mathbf Y\mid \mathbf Y_{\mathrm{vis}},g]$ given visible context and, where supplied, experimental condition $g$. Because single-trial visible EEG carries substantial ongoing background noise, that optimal population predictor shrinks uncertain predictions toward the cohort mean---a bias inherent even to specialized few-trial neural ERP estimators \citep{norskov2025eeg2erp}.

\begin{figure}[tbp]
  \centering
  \includegraphics[width=0.98\textwidth]{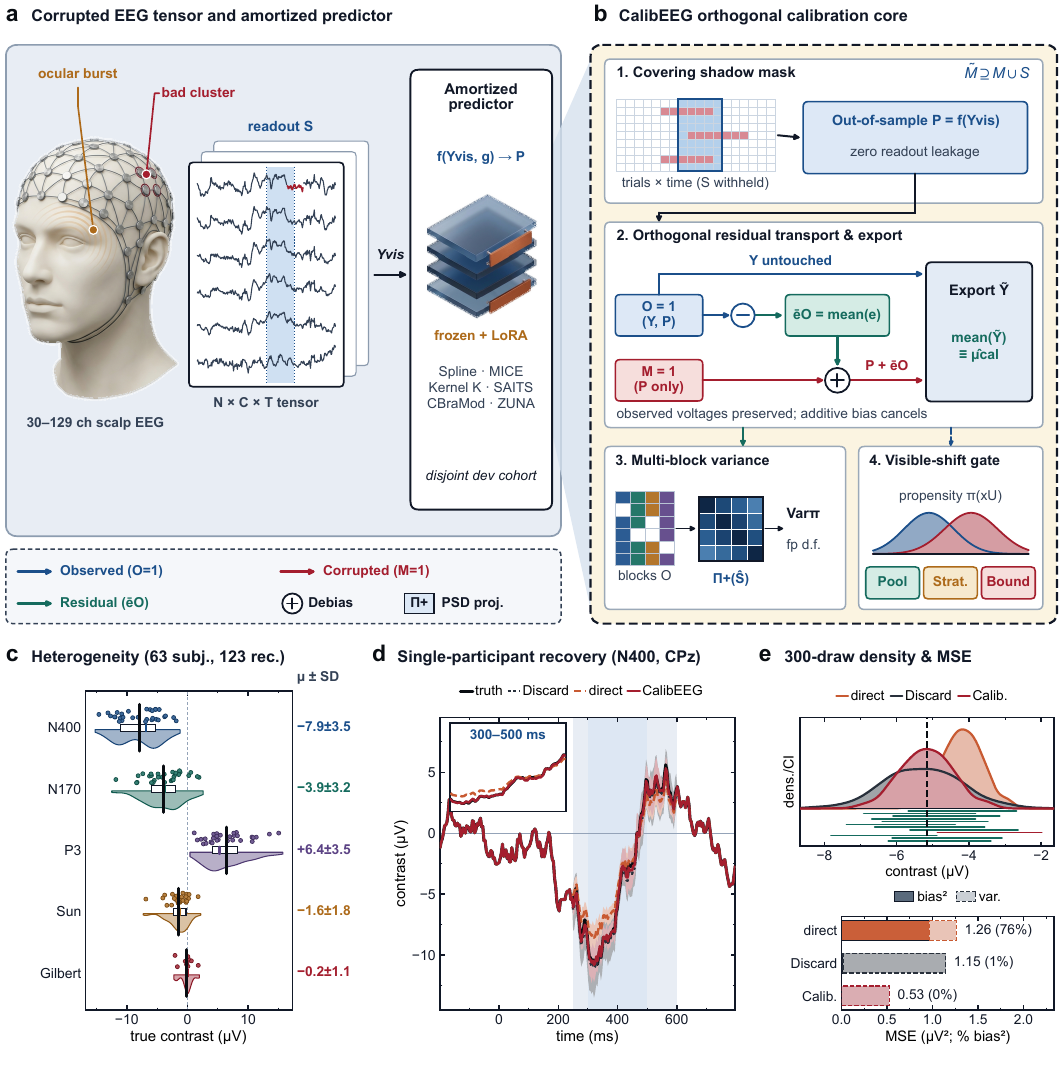}
  \caption{\textbf{CalibEEG architectural overview and empirical proof.} (\textbf{a}) Corrupted scalp EEG recordings (frontal ocular bursts, clustered bad electrodes) produce a masked trial tensor ($N\times C\times T$); any cross-subject amortized predictor fitted on participant-disjoint development data---classical, statistical or a frozen foundation backbone with low-rank adapters---maps visible context $\mathbf Y_{\mathrm{vis}}$ to predictions $\mathbf P$; the dashed bar below defines the routed signal streams. (\textbf{b}) Zoomed orthogonal calibration core comprising four coupled stages: (1) covering shadow masks ($\tilde M\supseteq M\cup S$) withholding the full readout support $S$ on every trial for strictly out-of-sample predictions; (2) dual-stream residual transport computing observed-support residuals $\bar e_O$ and exporting signal-consistent epochs $\tilde{\mathbf Y}$ whose arithmetic mean equals $\hat\mu^{\mathrm{cal}}$ identically; (3) vectorized PSD-projected multi-block finite-population design variance over observation-pattern blocks $\mathbf O\to\Pi_+(\hat{\mathbf S})\to\mathrm{Var}_\pi$; and (4) visible-context propensity gating on common support $\mathcal U$. (\textbf{c}) Ground-truth contrast amplitudes across 63 unique held-out participants (\vNsubTotal\ participant--paradigm records; dots), IQRs (boxes) and cohort means (vertical lines); right column, mean $\pm$ SD. (\textbf{d}) One held-out N400 participant (CPz; R1 corruption, 25\% of trials): ground truth, Discard, direct substitution and CalibEEG with 5--95\% bands across corruption draws and upper-left inset zooming the 300--500\,ms readout window. (\textbf{e}) Empirical sampling densities over 300 corruption draws with 12 representative CalibEEG 95\% confidence intervals (teal, covers truth; crimson, misses; top) and exact bias$^2$ + variance MSE decomposition (bottom). Conceptual scalp and backbone schematic icons in (\textbf{a}) were generated with Google Gemini; all data plots in (\textbf{c})--(\textbf{e}) and Figs.~2--6 were computed directly from benchmark results.}
  \label{fig:overview}
\end{figure}

An ERP experiment, however, targets each participant's finite-population contrast $\theta_s=\sum_g c_g\langle \mathbf w,\bar{\mathbf Y}_{s,g}\rangle$ between condition-averaged waveforms $\bar{\mathbf Y}_{s,g}$ over region-of-interest weights $\mathbf w$ \citep{luck2014erp}. Because cortical folding geometry, skull conductivity, volume-conduction leadfields and cognitive response scaling vary markedly across individuals \citep{nunez2006electric}, single-participant ERP amplitudes routinely differ several-fold within the same paradigm (Fig.~\ref{fig:overview}c; \citealp{clayson2017psychometric}). The population conditional expectation is therefore systematically miscalibrated for any specific held-out participant. Substituting predictions directly for corrupted entries pulls individual contrasts toward cohort expectations, while treating imputed voltages as physical observations understates uncertainty and collapses interval coverage. Supplying the experimental condition label leaves this structural mismatch intact: conditioning on $g$ eliminates attenuation toward the condition-pooled grand mean while preserving shrinkage toward the development cohort's condition-specific expectation. Indeed, in our confirmation benchmark, direct substitution was less accurate than simply discarding 25\% of trials across \vDirWorseRa\ cognitive paradigm--predictor pairs overall and 7/9 among condition-labeled predictors (kernel regression, CBraMod and ZUNA1.1; Section~\ref{sec:res_bias}). Scaling population-level waveform pretraining alone therefore leaves the divide between amortized fidelity and valid participant-level inference unresolved.

Prior methodological traditions negotiate this divide through distinct structural priors whose breakdown boundaries mirror one another (Table~\ref{tab:taxonomy}). Within electrophysiology, complete-case rejection \citep{jas2017autoreject,bailey2023relax} enforces strict model avoidance at the cost of $(1-q)^{-1}$ variance inflation. Spatial interpolation \citep{perrin1989spherical,dong2021resit} relies on instantaneous harmonic smoothness across the scalp, which degrades over contiguous bad-electrode clusters and vanishes during full-channel temporal occlusions. Statistical multiple imputation \citep{rubin1987mi,vanbuuren2011mice,ciarleglio2022functional} propagates estimation uncertainty through Rubin's combining rules under a congenial, correctly specified conditional model---a premise directly broken by cross-subject amortization and high-dimensional shrinkage. Large-scale neural and foundation architectures \citep{du2023saits,wang2025cbramod,warner2026zuna,liu2026cria} supply rich spatiotemporal priors, yet as recent work on deep neural uncertainty \citep{spanos2026uncertainty} and adaptive conformal confidence prediction \citep{szabadvary2026aci} highlights, predictive representations alone carry no finite-sample bias or coverage guarantee for an unseen individual under irregular sensor masks. Parallel statistical frameworks---generalized difference and model-assisted survey estimation \citep{cassel1976difference,sarndal1992modelassisted,breidt2017modelassisted,beaumont2005calibrated,pannekoek2013calibrated}, augmented inverse-probability weighting \citep{robins1994aipw}, double/debiased machine learning \citep{chernozhukov2018dml}, finite-population randomization inference \citep{imbens2015causal,li2017fpclt}, and prediction-powered inference \citep{angelopoulos2023ppi,angelopoulos2026ppipp,zhao2025ipi}---show how auxiliary predictions can be calibrated against labeled observations without assuming model correctness. Those frameworks, however, target independent super-population units, scalar estimands and uniform observation indicators. Corrupted EEG presents arbitrarily irregular three-dimensional trial--channel--time masks $M_{i,c,t}$ inside a fixed finite trial set, and empirical neuroscience requires complete single-trial signal tensors for downstream topographic, statistical and spectral analyses \citep{gramfort2013mne,delorme2004eeglab,cohen2014neural}.

\begin{table}[tbp]
\centering
\caption{\textbf{Prior taxonomy across paradigms for corrupted EEG inference.} Each class encodes an implicit structural prior that determines where it breaks; CalibEEG orthogonally decouples cross-subject prediction from participant-level finite-population inference.}
\label{tab:taxonomy}
\footnotesize
\setlength{\tabcolsep}{4.5pt}
\begin{tabularx}{\textwidth}{@{}>{\raggedright\arraybackslash}p{0.22\textwidth}>{\raggedright\arraybackslash}p{0.22\textwidth}>{\raggedright\arraybackslash}p{0.26\textwidth}>{\raggedright\arraybackslash}X@{}}
\toprule
Paradigm family & Implicit structural prior & Structural failure mode & CalibEEG resolution \\
\midrule
Complete-case rejection (\citealp{jas2017autoreject,bailey2023relax}) & Zero model error may enter condition means & Variance inflation $(1-q)^{-1}$; loss of power or participants & Retains unbiased anchor while cutting design variance via visible context \\
Spatial interpolation (\citealp{perrin1989spherical,dong2021resit}) & Instantaneous scalp Laplacian smoothness & Fails on full-channel temporal gaps or clustered bad channels & Plugs any temporal or foundation prior into exact finite-population calibration \\
Parametric imputation (\citealp{vanbuuren2011mice,ciarleglio2022functional}) & Correctly specified conditional model & High-dimensional shrinkage; biased under cross-subject transfer & Needs only residual correlation $\rho(Y,P)$; cancels arbitrary shift $\delta_{s,g}$ \\
Neural \& foundation models (\citealp{du2023saits,wang2025cbramod,warner2026zuna}) & Population-amortized manifold expectation & Individual shrinkage bias $\delta_{s,g}$ and invalid intervals & Model-agnostic validity even under negative transfer; turns gains into precision \\
Asymptotic PPI / AIPW (\citealp{robins1994aipw,angelopoulos2023ppi}) & Super-population IID units; single scalar mask & Breaks on irregular 3D masks; exports no single-trial EEG & Multi-block finite-population variance on arbitrary $M_{i,c,t}$ + signal-consistent export \\
\bottomrule
\end{tabularx}
\end{table}

Here we develop CalibEEG, a design-based inferential framework that treats each participant's trials as a finite population and any fixed reconstruction model as an auxiliary predictor (Fig.~\ref{fig:overview}). Intuitively, CalibEEG masks the target readout window identically across intact and damaged trials, measures the predictor's systematic error on that participant's clean observations, and restores that participant-specific offset to every corrupted segment. Formally, three coupled layers orthogonally separate representation learning from participant-level statistical estimation: an offline cross-subject predictor fitted strictly on participant-disjoint cohorts, a closed-form multi-block orthogonal residual calibration core generalizing finite-population difference estimation \citep{cassel1976difference,sarndal1992modelassisted,chernozhukov2018dml}, and an outer visible-context propensity gate with covariate-stratified fallback. CalibEEG evaluates the fixed predictor out of sample on every trial---including intact epochs---under a covering shadow mask, measures coordinate-wise residuals on observed samples, and transports that exact finite-population debiasing correction to corrupted entries. This unified operator delivers four coupled contributions. First, it guarantees design-based unbiasedness for any fixed predictor regardless of architecture or misspecification. Second, it introduces a vectorized positive-semidefinite multi-block finite-population variance and degrees-of-freedom rule valid across arbitrarily irregular three-dimensional masks. Third, it establishes an exact single-trial signal-consistency identity whose reconstructed epochs reproduce the calibrated ERP under ordinary arithmetic averaging while leaving all observed voltages untouched, preserving downstream topographic, factorial and spectral analyses \citep{gramfort2013mne,delorme2004eeglab,cohen2014neural}. Fourth, it couples an observable propensity gate with an exact geometric variance-reduction criterion for auditing foundation-model transfer. Across public cognitive and affective electrophysiological benchmarks spanning classical interpolants, statistical imputers and pretrained EEG foundation models, orthogonal calibration eliminates cross-subject bias, restores finite-sample interval coverage and rescues rejected raw recordings without per-participant retraining.

% =====================================================================================
\section{Methodology: Design-based measurement calibration}
\label{sec:theory}
\subsection{Notation and estimand}
\label{sec:notation}
Table~\ref{tab:notation} summarizes all core symbols alongside plain-language neurophysiological interpretations so that both experimentalists and statisticians can track every operator directly. A participant contributes $N$ time-locked epochs $\mathbf Y_i\in\mathbb R^{C\times T}$ in unified physical microvolts ($\mu\text{V}$), where $C$ is the channel count and $T$ is the number of time samples per epoch. Each trial $i\in\{1,\dots,N\}$ carries an experimental condition label $g_i\in\{1,\dots,G\}$, partitioning the trials into disjoint condition sets $\mathcal I_g=\{i:g_i=g\}$ of size $N_g=|\mathcal I_g|$. A binary mask $M_{i,c,t}\in\{0,1\}$ marks artifact-corrupted or missing coordinates, while $O_{i,c,t}=1-M_{i,c,t}$ indicates observed coordinates; within condition $g$, let $\mathcal O_{g,c,t}=\{i\in\mathcal I_g:O_{i,c,t}=1\}$ denote the observed trial set at $(c,t)$ with cardinality $n_{g,c,t}=|\mathcal O_{g,c,t}|$. Defining the linear trial-level readout functional $L(\mathbf Y_i)=\sum_{(c,t)\in\Omega}w_{c,t}Y_{i,c,t}$ supported on the non-zero weight set $S=\{(c,t):w_{c,t}\neq 0\}\subseteq\Omega$, the participant's finite-population estimand is the linear condition contrast
\begin{equation}
\label{eq:estimand}
\theta=\sum_{g=1}^{G}c_g\sum_{(c,t)\in\Omega}w_{c,t}\bar Y_{g,c,t}=\sum_{g=1}^{G}\frac{c_g}{N_g}\sum_{i\in\mathcal I_g}L(\mathbf Y_i),\qquad \bar Y_{g,c,t}=\frac{1}{N_g}\sum_{i\in\mathcal I_g}Y_{i,c,t},
\end{equation}
with predefined contrast weights $c_g\in\mathbb R$ and uniform readout weights $w_{c,t}$ averaging a region of interest (ROI) across a target latency window $\Omega$ (Section~\ref{sec:datasets}). The complete-case Discard baseline averages the trials observed at each coordinate independently, $\hat\mu^{\mathrm{disc}}_{g,c,t}=n_{g,c,t}^{-1}\sum_{i\in\mathcal O_{g,c,t}}Y_{i,c,t}$, yielding $\hat\theta^{\mathrm{disc}}=\sum_g c_g\sum_{(c,t)\in\Omega}w_{c,t}\hat\mu^{\mathrm{disc}}_{g,c,t}$.

\begin{table}[tbp]
\centering
\caption{\textbf{Unified notation and plain-language EEG interpretation guide.}}
\label{tab:notation}
\footnotesize
\setlength{\tabcolsep}{4.5pt}
\begin{tabularx}{\textwidth}{@{}>{\raggedright\arraybackslash}p{0.17\textwidth}>{\raggedright\arraybackslash}p{0.34\textwidth}>{\raggedright\arraybackslash}X@{}}
\toprule
Symbol & Mathematical definition & Plain-language EEG interpretation \\
\midrule
$\mathbf Y_i \in \mathbb R^{C\times T}$ & Complete single-trial voltage tensor ($\mu\text{V}$) & One participant's $i$-th recorded EEG epoch across $C$ channels and $T$ time points \\
$M_{i,c,t},\;O_{i,c,t}$ & Binary corruption mask ($O=1-M$) & Marks which electrodes and time points were flagged by artifacts ($M=1$) or clean ($O=1$) \\
$S,\;\tilde M_i$ & Readout support and covering shadow mask ($\tilde M_i\supseteq M_i\cup S$) & Target ERP ROI--latency window $S$, withheld from the model on every trial so predictions stay strictly out of sample \\
$\mathbf P_i,\;e_{i,c,t}$ & Predictor output and residual $Y_{i,c,t}-P_{i,c,t}$ & Reconstructed voltage from any fixed model and its prediction error on observed EEG samples \\
$\bar e_{O,g,c,t}$ & Mean observed residual in condition $g$ & Average participant- and condition-specific bias of the predictor measured on clean trials \\
$\hat\mu^{\mathrm{cal}}_{g,c,t},\;\tilde{\mathbf Y}_i$ & Calibrated ERP mean and exported single trials & Bias-corrected ERP waveform and completed epochs whose ordinary average equals $\hat\mu^{\mathrm{cal}}$ identically \\
$\Omega_b,\;\mathbf O,\;K_{bb'}$ & Observation-pattern blocks and overlap kernel & Groups of ROI coordinates sharing the same clean-trial subset, tracking multi-block overlap across irregular masks \\
$\hat{\mathbf S}_{+},\;\hat\nu_{\mathrm{WS}}$ & PSD block residual covariance and effective d.f. & Uncertainty matrix accounting for spatial--temporal correlation across bad-channel clusters and small corrupted-trial counts \\
$\mathrm{AUC}_{\mathrm{CV}},\;\mathcal U$ & Visible-shift propensity AUC on common support $\mathcal U$ & Pre-pooling check asking whether damaged trials differ systematically from clean trials on uncorrupted EEG segments \\
$(r,\rho)$ & Adjustment scale $\sigma_d/\sigma_e$ and alignment $\mathrm{Corr}(e,d)$ & Geometric coordinates determining whether a neural model beats kernel $K$ in calibrated variance ($\rho>r/2$) \\
\bottomrule
\end{tabularx}
\end{table}

\subsection{Calibrated estimator and signal-consistent export}
\label{sec:estimator}
Let $f$ denote any reconstruction predictor fixed strictly before the target participant's recordings are observed. To generate out-of-sample predictions across every epoch, $f$ is evaluated on each trial $i\in\{1,\dots,N\}$ under a prediction-context (shadow) mask $\tilde M_i\supseteq M_i$ specified below, yielding $\mathbf P_i=f(\mathbf Y_i\odot(1-\tilde M_i), \tilde M_i, g_i)$, where condition-agnostic predictors omit $g_i$ and masked coordinates are withheld from model input. Within condition $g$ and coordinate $(c,t)$, write $e_{i,c,t}=Y_{i,c,t}-P_{i,c,t}$ and denote the observed-support residual mean by $\bar e_{O,g,c,t}=n_{g,c,t}^{-1}\sum_{i\in\mathcal O_{g,c,t}}e_{i,c,t}$. The generalized finite-population difference estimator \citep{cassel1976difference,sarndal1992modelassisted} and its signal-consistent single-trial reconstruction are
\begin{equation}
\hat\mu^{\mathrm{cal}}_{g,c,t}=\frac{1}{N_g}\sum_{i\in\mathcal I_g}P_{i,c,t}+\bar e_{O,g,c,t},\qquad
\tilde Y_{i,c,t}=\begin{cases}Y_{i,c,t},&O_{i,c,t}=1,\\P_{i,c,t}+\bar e_{O,g,c,t},&O_{i,c,t}=0.\end{cases}
\label{eq:cal}
\end{equation}
For a cross-subject predictor fitted on a development cohort with population condition mean $\mu_{\mathrm{pop},g}$, the participant-level bias on a held-out participant $s$ decomposes as
\begin{equation}
\delta_{s,g}=\mathbb E_s[P_{i,g}-Y_{i,g}]=(\mu_{\mathrm{pop},g}-\mu_{s,g})+\mathbb E_s\!\big[f(\mathbf Y_i^{\mathrm{vis}},g)-\mu_{\mathrm{pop},g}-(Y_{i,g}-\mu_{s,g})\big],
\label{eq:amort}
\end{equation}
which remains non-zero whenever individual amplitudes diverge from $\mu_{\mathrm{pop},g}$, even when $f$ receives $g$.

\begin{proposition}[single-trial conservation, shift invariance and design unbiasedness]
For every mask $M$, coordinate $(c,t)$ and fixed predictor $f$, the completed epochs in Eq.~\eqref{eq:cal} satisfy $N_g^{-1}\sum_{i\in\mathcal I_g}\tilde Y_{i,c,t}=\hat\mu^{\mathrm{cal}}_{g,c,t}$ while preserving $\tilde Y_{i,c,t}=Y_{i,c,t}$ on all observed entries ($O_{i,c,t}=1$), and shifting $f$ by any coordinate- and condition-specific constant $a_{g,c,t}$ leaves $\hat\mu^{\mathrm{cal}}_{g,c,t}$ invariant. Furthermore, if within condition $g$ the corruption patterns $\{M_i\}_{i\in\mathcal I_g}$ are assigned by a uniformly random permutation $\pi$ and the shadow-mask construction satisfies out-of-sample residual orthogonality $\mathbb E_{\pi,d}[\bar e_{O,g,c,t}]=\mathbb E_{\pi,d}[\bar e_{g,c,t}]$, then $\mathbb E_{\pi,d}[\hat\mu^{\mathrm{cal}}_{g,c,t}]=\bar Y_{g,c,t}$ for every fixed predictor $f$ (proofs in \hyperref[sec:si_theory]{Supplementary Section~S1}).
\end{proposition}
\noindent Out-of-sample residual orthogonality holds deterministically under the context-invariant \emph{union} mask, $\tilde M_i^{\mathrm{union}}=\bigcup_{j\in\mathcal I_g}M_j\cup S$, because $\mathbf P_i$ then depends solely on coordinates observed across all trials and is invariant to $\pi$. To retain richer trial-specific visible context while keeping every readout residual strictly out of sample, the default \emph{covering} construction sets $\tilde M_i^{\mathrm{cov}}=M_i\cup S$ for damaged trials (those with $M_i\cap S\neq\varnothing$) and $\tilde M_i^{\mathrm{cov}}=M_{d(i)}\cup S$ for complete trials, where $d(i)$ is drawn uniformly with replacement from damaged trials in condition $g$. By contrast, geometry-matched \emph{donor} masking, $\tilde M_i^{\mathrm{don}}=M_{d(i)}$, violates out-of-sample orthogonality whenever $M_{d(i)}\not\supseteq S$. Potential in-sample leakage is quantified directly by the observable readout diagnostic
\begin{equation}
\hat\rho_{\mathrm{in}}=\frac{1}{|\mathcal O_S|}\sum_{(i,c,t)\in\mathcal O_S}\mathbb I\!\left(|Y_{i,c,t}-P_{i,c,t}|\le 10^{-9}\right),
\label{eq:insample}
\end{equation}
where $\mathcal O_S=\{(i,c,t):O_{i,c,t}=1,\,(c,t)\in S\}$ and $\hat\rho_{\mathrm{in}}>0.01$ indicates exposure of observed readout targets during prediction. Where amplitude-threshold detectors could couple coordinate-level mask boundaries to local voltage, an optional readout-coarsening operator $\tilde M^{\mathrm{coarse}}_i=M_i\cup S$ whenever $M_i\cap S\neq\varnothing$, grounded in coarsening-at-random theory \citep{heitjan1991coarsening}, elevates missingness to the trial-readout level; all R4 confirmation benchmarks evaluated unmodified threshold masks without coarsening.

\subsection{Multi-block finite-population variance}
\label{sec:variance}
Coordinates $(c,t)\in S$ sharing an identical trial-level observation vector $\{O_{i,c,t}\}_{i\in\mathcal I_g}$ are collapsed via exact column deduplication into $B\le |S|$ disjoint equivalence blocks $\Omega_1,\dots,\Omega_B$. Let $\mathbf O\in\{0,1\}^{N_g\times B}$ denote the binary block indicator matrix with block counts $n_b=\sum_{i\in\mathcal I_g}O_{i,b}$ and pairwise overlap matrix $\mathbf N=\mathbf O^\top\mathbf O$ (entries $n_{bb'}$). Defining weighted block residual scores $U_{i,b}=\sum_{(c,t)\in\Omega_b}w_{c,t}e_{i,c,t}$ and their finite-population covariance $S_{bb'}=(N_g-1)^{-1}\sum_{i\in\mathcal I_g}(U_{i,b}-\bar U_b)(U_{i,b'}-\bar U_{b'})$ yields the exact multi-block randomization variance (proof in \hyperref[sec:si_var]{Supplementary Section~S2}).

\begin{proposition}[multi-block finite-population randomization variance]
Under uniformly random permutation $\pi$ of joint observation patterns $\{M_i\}_{i\in\mathcal I_g}$ and fixed out-of-sample block residual scores $\{U_{i,b}\}$, the randomization variance of the calibrated condition readout $\sum_{(c,t)\in S}w_{c,t}\hat\mu^{\mathrm{cal}}_{g,c,t}$ is
\begin{equation}
\mathrm{Var}_\pi\Big(\sum_{(c,t)\in S}w_{c,t}\hat\mu^{\mathrm{cal}}_{g,c,t}\Big)=\sum_{b=1}^{B}\sum_{b'=1}^{B}K_{bb'}S_{bb'},\qquad K_{bb'}=\frac{n_{bb'}}{n_bn_{b'}}-\frac{1}{N_g},
\label{eq:var}
\end{equation}
which reduces to the classical single-block finite-population variance $(1-n/N_g)S_e^2/n$ when $B=1$ \citep{cochran1977sampling}.
\end{proposition}
\noindent In deployment, letting $\tilde{\mathbf U}=\mathbf U\odot\mathbf O$ zero out unobserved entries, all pairwise overlap sums are evaluated in one vectorized pass via two BLAS matrix products, $\mathbf M_1=\tilde{\mathbf U}^\top\mathbf O$ and $\mathbf M_2=\tilde{\mathbf U}^\top\tilde{\mathbf U}$, yielding raw sample covariances on jointly observed pairs ($n_{bb'}\ge 2$):
\begin{equation}
\hat S^{\mathrm{raw}}_{bb'}=\frac{(\mathbf M_2)_{bb'}-(\mathbf M_1)_{bb'}(\mathbf M_1)_{b'b}/n_{bb'}}{n_{bb'}-1},\qquad
\hat{\mathbf S}_{+}=\mathbf Q\max(\mathbf\Lambda,0)\mathbf Q^\top.
\label{eq:psd}
\end{equation}
Diagonal entries $\hat S_{bb}$ are computed over all $n_b$ observed trials in block $b$. Off-diagonal entries are clipped to the Cauchy--Schwarz envelope $[-\sqrt{\hat S_{bb}\hat S_{b'b'}},\sqrt{\hat S_{bb}\hat S_{b'b'}}]$ and symmetrized as $0.5(\hat{\mathbf S}+\hat{\mathbf S}^\top)$, after which eigendecomposition yields the Frobenius-nearest symmetric positive semidefinite projection $\hat{\mathbf S}_{+}$ \citep{higham1988psd}; linear diagonal shrinkage \citep{ledoit2004shrinkage} is compared in Section~\ref{sec:res_validity}. The deployed variance is $\hat V_g=\sum_{b,b'}K_{bb'}(\hat{\mathbf S}_{+})_{bb'}$, falling back to the non-negative diagonal sum $\sum_b K_{bb}\hat S_{bb}$ if numerical rounding yields a negative value, and contrast variances add across independent conditions with weights $c_g^2$.

When visible-context stratification partitions condition $g$ into $H$ strata ($h=1,\dots,H$) with trial shares $w_{gh}=N_{gh}/N_g$, stratum means, variances and Welch--Satterthwaite effective degrees of freedom \citep{satterthwaite1946variance,welch1947student} combine as
\begin{equation}
\begin{aligned}
\hat\mu^{\mathrm{strat}}_{g,c,t} &= \sum_{h=1}^{H}w_{gh}\big(\bar P_{gh,c,t}+\bar e_{O,gh,c,t}\big), \qquad
\widehat{\mathrm{Var}}_\pi(\hat\theta^{\mathrm{strat}}) = \sum_{g,h}c_g^2w_{gh}^2\hat V_{gh},\\
\hat\nu_{\mathrm{WS}} &= \frac{\big(\widehat{\mathrm{Var}}_\pi(\hat\theta^{\mathrm{strat}})\big)^2}{\sum_{g,h}c_g^4w_{gh}^4\hat V_{gh}^2/\hat\nu_{gh}}.
\end{aligned}
\label{eq:strat}
\end{equation}
Within each condition--stratum $(g,h)$ containing active corrupted blocks $\mathcal B_{\mathrm{act}}=\{b:n_b<N_{gh}\}$, the default finite-population rule sets $\hat\nu_{gh}=\max\{1,\,\min_{b\in\mathcal B_{\mathrm{act}}}\min(n_b,N_{gh}-n_b)-1\}$ in accordance with finite-population central limit theory \citep{li2017fpclt}, whereas the classical Welch comparator uses $\min_{b\in\mathcal B_{\mathrm{act}}}n_b-1$. Confidence intervals take the form $\hat\theta^{\mathrm{cal}}\pm t_{1-\alpha/2,\hat\nu_{\mathrm{WS}}}\widehat{\mathrm{Var}}_\pi^{1/2}$. When no readout sample is corrupted ($\hat V=0$), $\hat\nu_{\mathrm{WS}}=\infty$ and $t_{\mathrm{crit}}=0$; the estimate equals the complete-data contrast identically and coverage is scored with tolerance $10^{-9}\uV$. For raw recordings without ground truth (R5), the analytic standardized measurement error of the completed pool, $\mathrm{SME}_c=\{\sum_g c_g^2 s_{Y,g}^2/n_g\}^{1/2}$ \citep{luck2021sme}, combines in quadrature with design variance as $\mathrm{SE}_{\mathrm{total}}=\{\mathrm{SME}_{\mathrm{cal}}^2+\widehat{\mathrm{Var}}_\pi\}^{1/2}$, yielding the effective trial-equivalent precision gain $N_{\mathrm{eff}}/N_{\mathrm{AR}}=(\mathrm{SME}_{\mathrm{AR}}/\mathrm{SE}_{\mathrm{total}})^2$.

\subsection{Variance-reduction phase cone and MSE decision boundary}
\label{sec:phasecone}
Comparing two auxiliary predictors and comparing calibrated estimation against direct substitution yield two closed-form analytical boundaries (derivations in \hyperref[sec:si_boundary]{Supplementary Sections~S3} and~\hyperref[sec:si_cov]{S5}).

\begin{proposition}[variance-reduction phase cone and point-risk dominance boundary]
\label{prop:phasecone}
(i) Let $e=Y-P^{(0)}$ denote the scalar readout residual of a control predictor and $d=P^{(1)}-P^{(0)}$ the adjustment of a candidate predictor, with normalized scale $r=\sigma_d/\sigma_e$ and alignment $\rho=\mathrm{Corr}(e,d)$. Then $S_e^2-S_{e-d}^2=2\,\mathrm{Cov}(e,d)-\mathrm{Var}(d)=\sigma_e^2(2\rho r-r^2)$, so $P^{(1)}$ strictly reduces calibrated design variance relative to $P^{(0)}$ if and only if $\rho>r/2$.
(ii) For a balanced two-condition contrast ($c_1=+1, c_2=-1$) with $N_g$ trials per condition, corrupted fraction $q\in(0,1)$ covering $S$, common residual variance $\sigma_e^2$ and per-trial predictor contrast bias $\delta$,
\begin{align}
\mathrm{MSE}_{\mathrm{cal}} &= \frac{2q}{(1-q)N_g}\sigma_e^2,\qquad
\mathrm{MSE}_{\mathrm{dir}} = (q\delta)^2+\frac{2q(1-q)}{N_g}\sigma_e^2, \label{eq:boundary_mse}\\
\mathrm{MSE}_{\mathrm{cal}} &< \mathrm{MSE}_{\mathrm{dir}}\iff\frac{|\delta|}{\sigma_e}>\sqrt{\frac{2(2-q)}{N_g(1-q)}}.
\label{eq:boundary}
\end{align}
\end{proposition}
\noindent Because the threshold in Eq.~\eqref{eq:boundary} decays at rate $N_g^{-1/2}$, calibration dominates direct substitution in point risk whenever predictor bias exceeds a shrinking fraction of single-trial residual noise. Below the boundary, direct substitution may attain slightly lower point RMSE while forfeiting nominal interval coverage whenever $\delta\neq 0$. Empirical operating points in Section~\ref{sec:res_boundaries} are computed directly from the R1 confirmation results using $q=0.25$, $\delta=|\text{direct bias}|/q$ and $\sigma_e$ recovered from the median calibrated standard error.

\subsection{Visible-context propensity gate and algorithmic workflow}
\label{sec:gate}
Following the missing-data hierarchy of \citet{rubin1976missing} and \citet{little2019missing} alongside propensity-score balance diagnostics \citep{rosenbaum1983propensity,austin2009balance}, the outer gate compares damaged trials ($D_i=\mathbb I[\exists(c,t)\in S:M_{i,c,t}=1]=1$, size $n_{\mathrm{dam}}$) against complete trials ($D_i=0$, size $n_{\mathrm{comp}}$) strictly on observable coordinates. Let $\mathcal U=\{(c,t):\forall i,\,O_{i,c,t}=1\}$ denote the common channel--time support observed on every trial, falling back to trial-specific visible supports only if $|\mathcal U|/(CT)<0.05$. Evaluating four core visible-signal summary features on $\mathcal U$---root-mean-square amplitude, standard deviation, 95th percentile of absolute amplitude, and mean DC offset (augmented with pre-stimulus baseline RMS as a fifth feature when baseline indices are supplied; R5 uses the four core features)---prevents differences in mask extent from masquerading as covariate shift under completely random missingness. When $n_{\mathrm{dam}}\ge 3$ and $n_{\mathrm{comp}}\ge 3$, an $\ell_2$-regularized ($C=1.0$) logistic regression fitted inside stratified cross-validation (with fold-wise feature standardization and $k=\min(5,n_{\mathrm{dam}},n_{\mathrm{comp}})$ folds) produces out-of-fold propensity scores $\hat\pi_i^{\mathrm{CV}}$ and cross-validated area under the ROC curve $\mathrm{AUC}_{\mathrm{CV}}$. These scores are evaluated jointly with the maximal standardized mean difference and central-95\% propensity overlap, defined by
\begin{align}
\mathrm{SMD}_j &= \frac{|\bar x_{1,j}-\bar x_{0,j}|}{\sqrt{0.5(s_{1,j}^2+s_{0,j}^2)}},\qquad
\tau_{\mathrm{SMD}} = \max\!\left(0.25,\;1.5\sqrt{n_{\mathrm{dam}}^{-1}+n_{\mathrm{comp}}^{-1}}\right), \label{eq:gate1}\\
\mathrm{Overlap}_{95} &= \frac{1}{n_{\mathrm{dam}}}\sum_{i:D_i=1}\mathbb I\!\left(\hat\pi_i^{\mathrm{CV}}\in\big[q_{0.025}^{(0)},q_{0.975}^{(0)}\big]\right). \label{eq:gate2}
\end{align}
The gate also records the standardized estimator discrepancy $z_{\mathrm{shift}}=|\hat\theta^{\mathrm{dir}}-\hat\theta^{\mathrm{cal}}|/\widehat{\mathrm{SE}}(\hat\theta^{\mathrm{cal}})$. It assigns low shift when $\mathrm{AUC}_{\mathrm{CV}}<0.58$, $\max_j\mathrm{SMD}_j<\tau_{\mathrm{SMD}}$ and $\mathrm{Overlap}_{95}\ge0.80$ (unstratified pooling), moderate shift when $\mathrm{AUC}_{\mathrm{CV}}<0.72$ and $\mathrm{Overlap}_{95}\ge0.65$ (visible-context stratified calibration), and high shift otherwise (stratify with MNAR sensitivity bounds or revert to trial rejection). Algorithm~1 summarizes the complete end-to-end measurement-calibration procedure.

\begin{algorithm}[tbp]
\centering
\caption{\textbf{End-to-end CalibEEG measurement-calibration workflow.}}
\label{alg:calibeeg}
\footnotesize
\setlength{\tabcolsep}{4pt}
\begin{tabularx}{\textwidth}{@{}>{\raggedright\arraybackslash}X@{}}
\toprule
\textbf{Inputs:} Participant epochs $\{\mathbf Y_i\in\mathbb R^{C\times T}\}_{i=1}^N$, artifact masks $\{M_i\}_{i=1}^N$ ($O_i=1-M_i$), conditions $\{g_i\}_{i=1}^N$, readout support $S$ with weights $w_{c,t}$, contrast weights $c_g$, and any fixed participant-disjoint predictor $f$.\\
\midrule
\textbf{Step 1 (Stage 1 --- Covering shadow-mask isolation):} For each trial $i\in\mathcal I_g$, set $\tilde M_i=M_i\cup S$ if $M_i\cap S\neq\varnothing$, else sample damaged donor $d(i)\in\mathcal I_g$ and set $\tilde M_i=M_{d(i)}\cup S$. Evaluate $\mathbf P_i=f(\mathbf Y_i\odot(1-\tilde M_i),\tilde M_i,g_i)$ and verify $\hat\rho_{\mathrm{in}}\le 0.01$ via Eq.~\eqref{eq:insample}.\\[0.25em]
\textbf{Step 2 (Stage 4 --- Common-support propensity gate):} Extract visible-signal summary features $\mathbf x_i$ on the common observed support $\mathcal U$ (4 core features, 5 with baseline); compute $\le$5-fold $\mathrm{AUC}_{\mathrm{CV}}$, $\max_j\mathrm{SMD}_j$, and $\mathrm{Overlap}_{95}$ via Eqs.~\eqref{eq:gate1}--\eqref{eq:gate2}, routing the session to unstratified ($H=1$), visible-context stratified ($H>1$), or MNAR-bounded/rejection mode.\\[0.25em]
\textbf{Step 3 (Stage 2 --- Residual calibration \& completed-tensor export):} Within each $(g,h)$ and coordinate $(c,t)$, compute clean residual mean $\bar e_{O,gh,c,t}=n_{gh,c,t}^{-1}\sum_{i\in\mathcal O_{gh,c,t}}(Y_{i,c,t}-P_{i,c,t})$, calibrated waveform $\hat\mu^{\mathrm{cal}}_{g,c,t}$, exported epochs $\tilde{\mathbf Y}_i$ via Eqs.~\eqref{eq:cal} and~\eqref{eq:strat}, and calibrated contrast $\hat\theta^{\mathrm{cal}}=\sum_g c_g\sum_{(c,t)\in\Omega}w_{c,t}\hat\mu^{\mathrm{cal}}_{g,c,t}$.\\[0.25em]
\textbf{Step 4 (Stage 3 --- Vectorized PSD multi-block covariance):} Deduplicate $\{O_{i,c,t}\}_{(c,t)\in S}$ into $B$ equivalence blocks $\mathbf O$; evaluate $\mathbf M_1=\tilde{\mathbf U}^\top\mathbf O$, $\mathbf M_2=\tilde{\mathbf U}^\top\tilde{\mathbf U}$, and Frobenius-nearest PSD projection $\hat{\mathbf S}_{+}$ via Eq.~\eqref{eq:psd}; compute $\hat V_{gh}=\sum_{b,b'}K_{bb'}(\hat{\mathbf S}_{+})_{bb'}$ via Eq.~\eqref{eq:var}, per-block d.f.\ $\hat\nu_{gh}=\max\{1,\min_b\min(n_b,N_{gh}-n_b)-1\}$, and $\hat\nu_{\mathrm{WS}}$ via Eq.~\eqref{eq:strat}.\\
\midrule
\textbf{Outputs:} Debiased contrast $\hat\theta^{\mathrm{cal}}$, $(1-\alpha)$ CI $\hat\theta^{\mathrm{cal}}\pm t_{1-\alpha/2,\hat\nu_{\mathrm{WS}}}\widehat{\mathrm{Var}}_\pi^{1/2}$, signal-consistent completed epochs $\{\tilde{\mathbf Y}_i\}_{i=1}^N$, gate diagnostics, and phase-cone coordinates $(r,\rho)$.\\
\bottomrule
\end{tabularx}
\end{algorithm}

% =====================================================================================
\section{Experimental setup and protocol governance}
\label{sec:setup}
\subsection{Datasets, cohort partitions, and corruption regimes}
\label{sec:datasets}
Five public EEG datasets were standardized to physical microvolts (Table~\ref{tab:datasets}): ERP CORE N400, N170 and P3 \citep{kappenman2021erpcore}, the Sun 2023 facial-emotion LPP dataset \citep{sun2023emotion} and the 129-channel Gilbert 2026 affective-picture LPP dataset \citep{gilbert2026pictures,santosmayo2026concept2brain} (a $2\times 3$ origin $\times$ emotion factorial design yielding three contrasts). Participants were partitioned strictly into development cohorts---used exclusively for model fitting and hyperparameter selection---and disjoint confirmation cohorts requiring at least eight clean trials per condition. Because the same ERP CORE participants completed all three tasks (IDs 1--10 development; IDs 11--40 confirmation), while Sun 2023 ($n=23$ confirmation) and Gilbert 2026 ($n=10$ confirmation) are independent samples, the confirmation benchmark comprises 63 unique held-out participants contributing \vNsubTotal\ participant--paradigm records. For ERP CORE, controlled benchmarks (R1--R4) used Autoreject-accepted epochs as clean ground-truth pools, whereas raw unrejected epochs (30 unique confirmation participants across 3 tasks; 90 sessions) were reserved exclusively for R5.

\begin{table}[tbp]
\centering
\caption{\textbf{Public benchmark datasets, primary ERP contrasts, and participant-disjoint cohort splits.} ERP CORE N400, N170, and P3 share the same 10 development and 30 confirmation participants, yielding 63 unique held-out confirmation participants (123 participant--paradigm records) across all five benchmarks; R5 uses all 90 raw unrejected ERP CORE sessions from those 30 confirmation participants.}
\label{tab:datasets}
\scriptsize
\setlength{\tabcolsep}{3pt}
\begin{tabular*}{\textwidth}{@{\extracolsep{\fill}}llllllcc@{}}
\toprule
Dataset (OSF) & Domain / ERP & Primary contrast(s) & Ch.\ / Fs & ROI & Readout (s) & Dev ($n$ / trials) & Confirm ($n$ / trials) \\
\midrule
ERP CORE N400 (\texttt{29xpq}) & Semantic / N400 & Unrelated $-$ related & 30 / 256\,Hz & \texttt{CPz} & 0.30--0.50 & 10 / 995 & 30 / 3,282 \\
ERP CORE N170 (\texttt{pfde9}) & Visual / N170 & Faces $-$ cars & 30 / 256\,Hz & \texttt{PO8} & 0.11--0.15 & 10 / 1,434 & 30 / 4,319 \\
ERP CORE P3 (\texttt{etdkz}) & Attention / P3 & Rare $-$ frequent & 30 / 256\,Hz & \texttt{Pz} & 0.30--0.60 & 10 / 1,649 & 30 / 5,236 \\
Sun 2023 (\texttt{26rhz}) & Emotion / LPP & High/middle $-$ low & 30 / 500\,Hz & \texttt{Pz} & 0.40--0.70 & 30 sess.\ / 8,400 & 23 / 4,456 \\
Gilbert 2026 (\texttt{qrx8u}) & Affective / LPP & AI, emotion, interaction & 129 / 500\,Hz & 10-ch CP & 0.40--0.80 & 33 / 6,463 & 10 / 2,027 \\
\bottomrule
\end{tabular*}
\end{table}

Five corruption regimes spanned idealized to fully empirical missingness. Regime R1 applied a full-channel temporal gap spanning the readout latency window on 25\% of trials per condition across 50 independent draws per record, reusing one out-of-sample prediction per model because every trial shares the same gap support. Regime R2 generated random-onset temporal bursts spanning 50--200\% of the readout window across 60--100\% of channels in 35\% of trials, while R3 masked 3--8 bad electrodes intersecting the ROI in 35\% of trials using a 50/50 mixture of spatially clustered and randomly scattered channel dropouts. Regime R4 harvested each participant's own high-amplitude raw epochs (peak-to-peak $\ge 120\uV$, or the top 15\% highest-amplitude epochs), tapered and injected them into 30\% of clean trials to trigger realistic 65-$\mu$V amplitude-threshold plus temporal-padding ($\max(6,\lfloor T/32\rfloor)$ samples) detection masks, and evaluated reconstruction of the underlying clean EEG under those artifact-triggered masks; because each irregular realization requires fresh forward inference across all predictors, R2--R4 used eight independent realizations per record. Regime R5 operated directly on genuine unrejected raw ERP CORE recordings (30 unique confirmation participants; 90 sessions), rescuing Autoreject-discarded epochs by masking only artifact-flagged coordinates. Outcome-dependent MNAR sensitivity sweeps generated condition-balanced selection probabilities $\Pr(M_i=1\mid Y_i)=\mathrm{logit}^{-1}(\alpha_g+\gamma z_{i,g})$ over $\gamma\in\{0,0.25,0.5,0.75,1.0,1.5,2.0\}$ across 200 draws per record, where $z_{i,g}$ is the within-condition standardized readout score $L(\mathbf Y_i)$ and $\alpha_g$ calibrates the target missingness rate $q=0.25$ \citep{scharfstein1999mnar}.

\subsection{Reconstruction predictor architectures}
\label{sec:predictors}
Seven predictor families received strictly masked visible inputs, with automated verification confirming zero hidden-target access. Four classical and statistical baselines established interpretable comparators. First, linear interpolation reconstructed each missing segment independently within channel. Second, spherical-spline interpolation \citep{perrin1989spherical} mirrored Autoreject's spatial repair using precomputed Legendre harmonic matrices, falling back to temporal interpolation whenever all channels were occluded simultaneously. Third, multivariate imputation by chained equations (MICE; \citealp{rubin1987mi,vanbuuren2011mice}) ran ridge regression over $8\times$ temporally downsampled spatiotemporal vectors across six iterations, averaging three imputations. Fourth, our native observation-anchored kernel ridge regression $K$ \citep{scholkopf2002kernels} used standardized $4\times$-downsampled anchor features concatenated with one-hot condition codes. Kernel $K$ solves $(\mathbf H+m\lambda\mathbf I)\mathbf\Gamma=\mathbf U-\bar{\mathbf U}$ ($\lambda=10^{-3}$) for the residual over the spherical-spline anchor $\mathbf A_i$ with composite kernel $\mathbf H=0.75\,\mathbf K_{\mathrm{lin}}+0.25\,\tilde{\mathbf K}_{\mathrm{RBF}}$ using median pairwise squared-distance bandwidth, double-centered and trace-normalized.

Three deep neural architectures spanned self-attention imputation and large-scale EEG foundation models. Fifth, SAITS \citep{du2023saits} implemented a dual-block diagonally masked self-attention network ($d_{\mathrm{model}}=128$, 4 heads, 2 layers per block, $d_{\mathrm{ff}}=256$) with learned sigmoid gating trained for 35 epochs. Sixth, CBraMod \citep{wang2025cbramod} adapted a 4.92M-parameter criss-cross transformer pretrained on the Temple University Hospital EEG corpus \citep{obeid2016tueg}, resampled via polyphase filtering to 200\,Hz in 1-second (200-sample) patches. Its frozen backbone was paired with rank-8 LoRA adapters \citep{hu2022lora} on attention and feed-forward projections plus a LayerNorm-stabilized residual head fusing encoder features, condition embeddings, mask projections and anchor projections (160 AdamW updates; \citealp{loshchilov2019adamw}). Seventh, ZUNA1.1 \citep{warner2026zuna} adapted a 382M-parameter 3D-coordinate diffusion autoencoder resampled to 256\,Hz in 32-sample tokens. Its frozen backbone received rank-8 LoRA adapters on decoder query and value projection matrices together with a zero-initialized observation-feature projection added to frozen encoder latents to predict the anchored residual velocity (100--120 AdamW updates).

Kernel $K$, CBraMod and ZUNA1.1 receive the experimental condition label, whereas linear interpolation, spherical spline, MICE and SAITS are condition-agnostic. Every learned predictor was trained exclusively on participant-disjoint development cohorts under the same covering shadow-mask context encountered at confirmation evaluation.

\subsection{Statistical analysis}
\label{sec:stats}
Within each paradigm, held-out confirmation participants constitute strictly independent inferential units ($n=30, 30, 30, 23, 10$), and paired comparisons report two-sided paired $t$-tests, nonparametric Wilcoxon signed-rank tests, standardized paired effect sizes (Cohen's $d_z$) and Holm--Bonferroni sequential adjustment across the five paradigms \citep{holm1979sequential}. Because the same 30 ERP CORE participants completed N400, N170 and P3, all \vNsubTotal\ participant--paradigm records are used for descriptive cross-benchmark summaries, whereas pooled cross-paradigm hypothesis tests (three-seed foundation pretraining ablations, seeds 20261--20263) report strictly independent participant-level inference ($N=63$ unique participants, averaging the three ERP CORE tasks equally within each repeated participant) alongside 123-record summaries. Primary controlled R1--R4 metrics report the core unstratified calibration estimator alongside a gated-stratification sensitivity comparator (which attempts stratification on moderate- or high-shift draws and falls back to unstratified pooling if stratum support is insufficient), while R5 applies that automated stratification rule across flagged sessions. The exact variance-reduction identity $S_e^2-S_{e-d}^2=2\,\mathrm{Cov}(e,d)-\mathrm{Var}(d)$ was evaluated within each condition and pooled via exact variance-normalized Euclidean coordinates $(r_{\mathrm{eff}},\rho_{\mathrm{eff}})$. Auxiliary time--frequency spectral fidelity (Section~\ref{sec:res_practice}) was audited across 50 sessions from 30 unique participants (10 ERP CORE across 3 tasks, 10 Sun, 10 Gilbert) by computing Morlet wavelet power spectra ($4$--$30\,$Hz; \citealp{cohen2014neural}) on exported versus ground-truth epochs.

\subsection{Protocol governance and reproducibility}
\label{sec:governance}
Participant partitions, corruption generators and benchmark structure were recorded prior to confirmation scoring in a local SHA-256 cryptographic governance manifest (\nolinkurl{protocol_v2_locked.json}, 2026-12-03, distinct from external public preregistration registries). Two transparent execution updates are disclosed verbatim without modifying the original archive. First, whereas the initial manifest listed 100 mask draws per record across R1--R4, execution scaled draws to 50 (R1) and 8 (R2--R4) to remain computationally tractable across seven predictors including 382M-parameter ZUNA1.1. Second, following a 2026-12-04 diagnostic audit establishing that geometry-matched donor prediction contexts leave unmasked readout coordinates exposed on complete trials and that exact zero-width intervals incur floating-point rounding misses, a versioned cryptographic record (\nolinkurl{amendment_A1_covering_shadow_mask.json}, 2026-12-05, hashed across all six core source and configuration files prior to rescoring) formalized covering shadow masks, finite-population per-block degrees of freedom, $10^{-9}\uV$ coverage tolerance and common-support visible-shift features while holding participant partitions and primary endpoints strictly unchanged. Results from both constructions are archived verbatim in the repository and compared directly in Section~\ref{sec:res_validity}.

% =====================================================================================
\section{Experimental results}
\label{sec:results}
We evaluate CalibEEG across five public EEG datasets drawn from three independent laboratories: cognitive ERPs from ERP CORE (N400, N170 and P3; \citealp{kappenman2021erpcore}) and affective late positive potentials from 30-channel Sun 2023 \citep{sun2023emotion} and 129-channel Gilbert 2026 \citep{gilbert2026pictures,santosmayo2026concept2brain}. Together, these cohorts comprise 63 unique held-out confirmation participants (\vNsubTotal\ participant--paradigm records) evaluated across seven predictor families and five progressive corruption regimes (Table~\ref{tab:datasets}). The regimes span uniform readout-window gaps (R1), random-onset multi-channel bursts (R2), mixed clustered/scattered bad electrodes (R3), realistic artifact-triggered masks from high-amplitude raw epochs (R4), and unrejected raw ERP CORE recordings (R5). As illustrated on a single held-out N400 participant under R1 corruption (Fig.~\ref{fig:overview}d--e), direct substitution collapses individual amplitude and incurs 76\% squared-bias MSE, whereas orthogonal residual transport eliminates squared bias completely (0\%) and halves total MSE relative to complete-case rejection while keeping 95\% confidence intervals properly calibrated. We first establish bias erasure, contrast error reduction and multi-regime coverage (Fig.~\ref{fig:bias}), then evaluate realistic spatial bad channels, authentic physiological artifacts and raw-trial rescue (Fig.~\ref{fig:real}). We next dissect foundation-model pretraining through an exact geometric phase cone (Fig.~\ref{fig:pretraining}), isolate the structural conditions and analytical boundaries governing inferential validity (Fig.~\ref{fig:validity}), and establish methodological generalization across covariate shift, factorial designs, high-density computational scaling and downstream spectral analysis (Fig.~\ref{fig:practice}).

\subsection{Calibration eliminates cross-subject reconstruction bias across every predictor}
\label{sec:res_bias}
Under uniform full-channel temporal occlusion (R1), masking 25\% of trials per condition across the complete readout window in all \vNsubTotal\ confirmation records (63 unique participants) isolates the core bias--variance trade-off among complete-case Discard, direct substitution and CalibEEG. All seven predictor families were fitted exclusively on participant-disjoint development cohorts and received strictly masked inputs, enforcing complete hidden-target isolation (Section~\ref{sec:predictors}).

\begin{figure}[tbp]
  \centering
  \includegraphics[width=\textwidth]{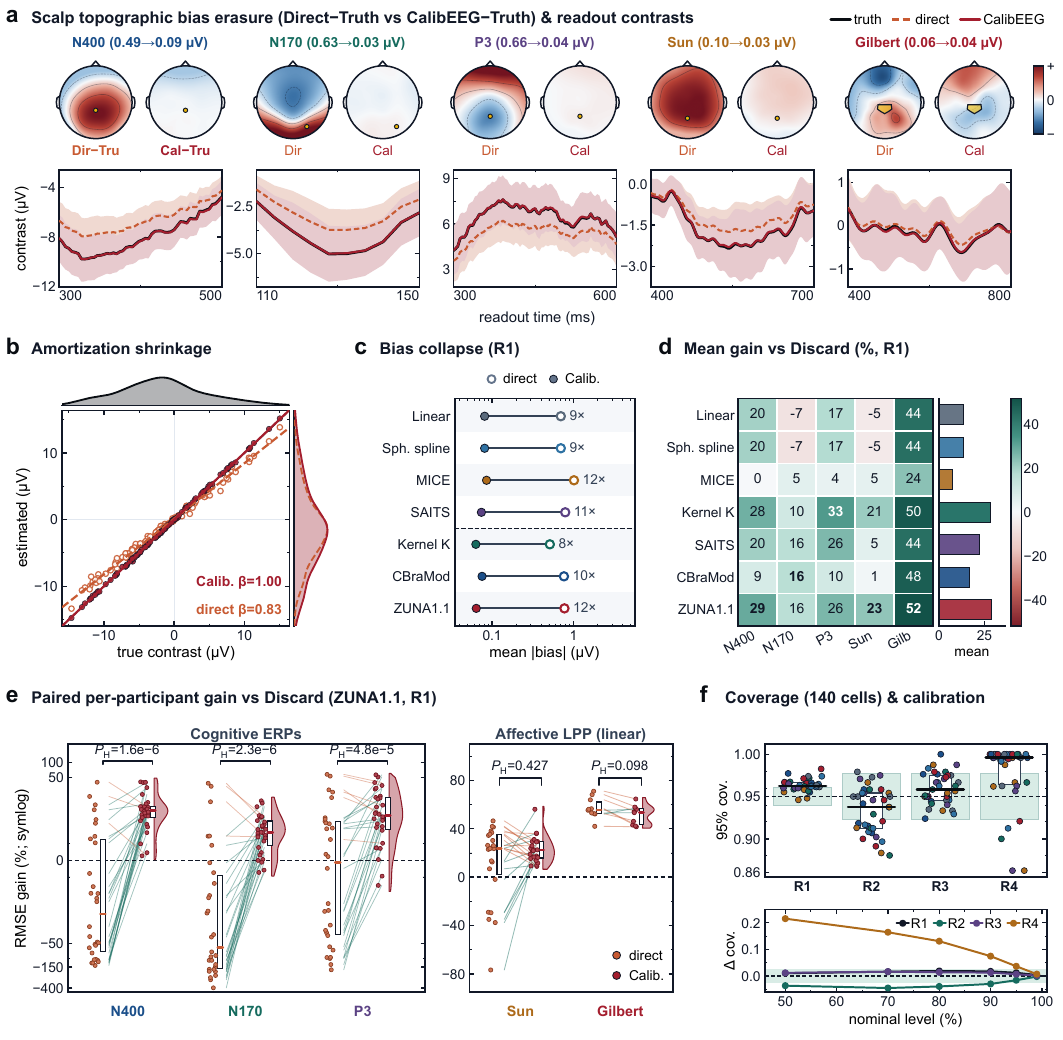}
  \caption{\textbf{Direct substitution is biased; calibration restores unbiased topographies, contrasts and valid intervals.} (\textbf{a}) Five-paradigm scalp topographic bias-erasure gallery (top: enlarged Direct $-$ Truth versus CalibEEG $-$ Truth average-referenced maps over the readout window, with header values showing scalp RMS error collapse in $\mu\text{V}$ and gold markers/hull marking the ROI) stacked directly above grand-average readout contrast waveforms (R1, ZUNA1.1; shading, 95\% CI over participants). (\textbf{b}) Participant-level estimated versus ground-truth contrast amplitude across \vNsubTotal\ records from 63 unique held-out participants (R1, ZUNA1.1) with OLS slopes and top/right marginal KDEs, showing direct-substitution shrinkage ($\beta=0.83$) versus unity slope under CalibEEG ($\beta=1.00$). (\textbf{c}) Mean absolute contrast bias of direct substitution (open) and CalibEEG (filled) across seven predictor families grouped by condition conditioning; labels give fold reductions. (\textbf{d}) R1 $7\times 5$ mean contrast RMSE reduction relative to Discard (bold, best per paradigm) with flush right family-mean bars. (\textbf{e}) Split dual-scale paired per-participant RMSE gain relative to Discard linking direct substitution to CalibEEG (ZUNA1.1): cognitive ERPs on a symlog scale (left) and affective LPP paradigms on a linear scale (right); $P_{\mathrm{H}}$, five-paradigm Holm-adjusted paired Wilcoxon signed-rank test (Gilbert unadjusted $P=0.049$). (\textbf{f}) Empirical 95\% coverage across all 140 paradigm--family cells in R1--R4 (top; green bands, Monte Carlo 95\% acceptance range) and calibration residual deviation across nominal levels from 50\% to 99\% (bottom).}
  \label{fig:bias}
\end{figure}

Direct substitution systematically attenuated the target contrast across every predictor family, regardless of model capacity or condition conditioning (Fig.~\ref{fig:bias}a--c). Scalp topographic difference maps across all five paradigms expose this distortion directly (Fig.~\ref{fig:bias}a). Direct ZUNA1.1 substitution left broad topographic residual errors over the active ROI (scalp RMS error $0.49\uV$ on N400, $0.63\uV$ on N170 and $0.66\uV$ on P3; peak discrepancy up to $1.80\uV$). CalibEEG erased that topographic bias across every montage down to $0.03$--$0.09\uV$ RMS, achieving a $5.4$--$17.8$-fold reduction in scalp-wide topographic distortion. Across all seven predictor families, mean absolute contrast bias under direct substitution spanned $\vDBiasRaKer\uV$ (kernel $K$) to $\vDBiasRaMice\uV$ (MICE); supplying the experimental condition label left condition-informed predictors similarly attenuated (CBraMod $\vDBiasRaCbra\uV$ and ZUNA1.1 $\vDBiasRaZuna\uV$, versus condition-agnostic SAITS $\vDBiasRaSaits\uV$). Plotting all \vNsubTotal\ confirmation records (63 unique participants) directly confirmed cross-subject amortization shrinkage driven by inter-individual amplitude heterogeneity \citep{nunez2006electric,clayson2017psychometric}: direct substitution compressed individual contrast amplitudes toward cohort expectations with OLS slope $\beta=0.83$, whereas CalibEEG recovered exact unity slope $\beta=1.00$ (Fig.~\ref{fig:bias}b; Eq.~\eqref{eq:amort}). Residual calibration reduced systematic contrast bias $\vBiasRatioRaMin$--$\vBiasRatioRaMax$-fold across families, lowering mean absolute bias to $\vCBiasRaZuna\uV$ with ZUNA1.1 and $\vCBiasRaKer\uV$ with kernel $K$ (Fig.~\ref{fig:bias}c).

Because squared bias dominates estimation error in large-amplitude cognitive ERPs, direct substitution yielded higher contrast error than complete-case Discard in $\vDirWorseRa$ predictor--paradigm combinations across N400, N170 and P3 (including 7/9 among the three condition-labeled families: kernel $K$, CBraMod and ZUNA1.1). On N400, Discard achieved $\vDiscRaNfour\uV$ contrast RMSE whereas uncalibrated ZUNA1.1 degraded to $\vDirRaNfourZuna\uV$. Passing those identical ZUNA1.1 predictions through CalibEEG inverted the degradation into a major precision gain, reducing N400 contrast RMSE to $\vCalRaNfourZuna\uV$ ($\vGRaNfourZuna\%$ below Discard). Across the full $7\times 5$ R1 matrix, core unstratified calibration outperformed Discard in every paradigm: N400 ($\vBestRaNfour\%$), N170 ($\vBestRaNonesev\%$), P3 ($\vBestRaPthree\%$), Sun LPP ($\vBestRaSun\%$) and Gilbert LPP ($\vBestRaGil\%$; gated sensitivity comparator reached $50.4\%$ three-seed mean on Gilbert, up to $51.2\%$ in a single seed; Fig.~\ref{fig:bias}d). Full-epoch waveforms and scalp topographies appear in \hyperref[fig:si_atlas]{Supplementary Fig.~S1}, and participant-level gains across all 63 unique participants (\vNsubTotal\ records) appear in \hyperref[fig:si_heatmap]{Supplementary Fig.~S2} and \hyperref[sec:si_tables]{Supplementary Tables~S1--S5}. Within each cognitive paradigm ($n=30$ independent participants), split-scale paired trajectories verified that CalibEEG significantly reduced per-participant error over direct substitution (five-paradigm Holm-adjusted Wilcoxon $P_{\mathrm{H}}=1.6\times 10^{-6}$ on N400, $2.3\times 10^{-6}$ on N170 and $4.8\times 10^{-5}$ on P3) while preserving matched accuracy on Sun LPP ($P_{\mathrm{H}}=0.43$) and a nominally significant gain on Gilbert LPP (unadjusted Wilcoxon $P=0.049$, $P_{\mathrm{H}}=0.098$; Fig.~\ref{fig:bias}e). Simultaneously, calibrated intervals maintained strong empirical coverage across all 140 paradigm--family--regime cells: median 95\% coverage stood at $\vCovRaMed\%$ in R1 (range $\vCovRaMin$--$\vCovRaMax\%$), $\vCovRbMed\%$ in R2 ($88.0$--$97.9\%$), $\vCovRcMed\%$ in R3 ($92.4$--$100.0\%$) and $\vCovRdMed\%$ in R4 ($86.2$--$100.0\%$, with lowest tail cells in small-trial 129-channel Gilbert R4 and Sun R2; \hyperref[sec:si_tables]{Supplementary Tables~S1--S5}), tracking nominal levels closely from 50\% to 99\% (Fig.~\ref{fig:bias}f).

\subsection{Spatiotemporal calibration rescues bad-channel masks, artifact-triggered masks, and raw recordings}
\label{sec:res_real}
\begin{figure}[tbp]
  \centering
  \includegraphics[width=\textwidth]{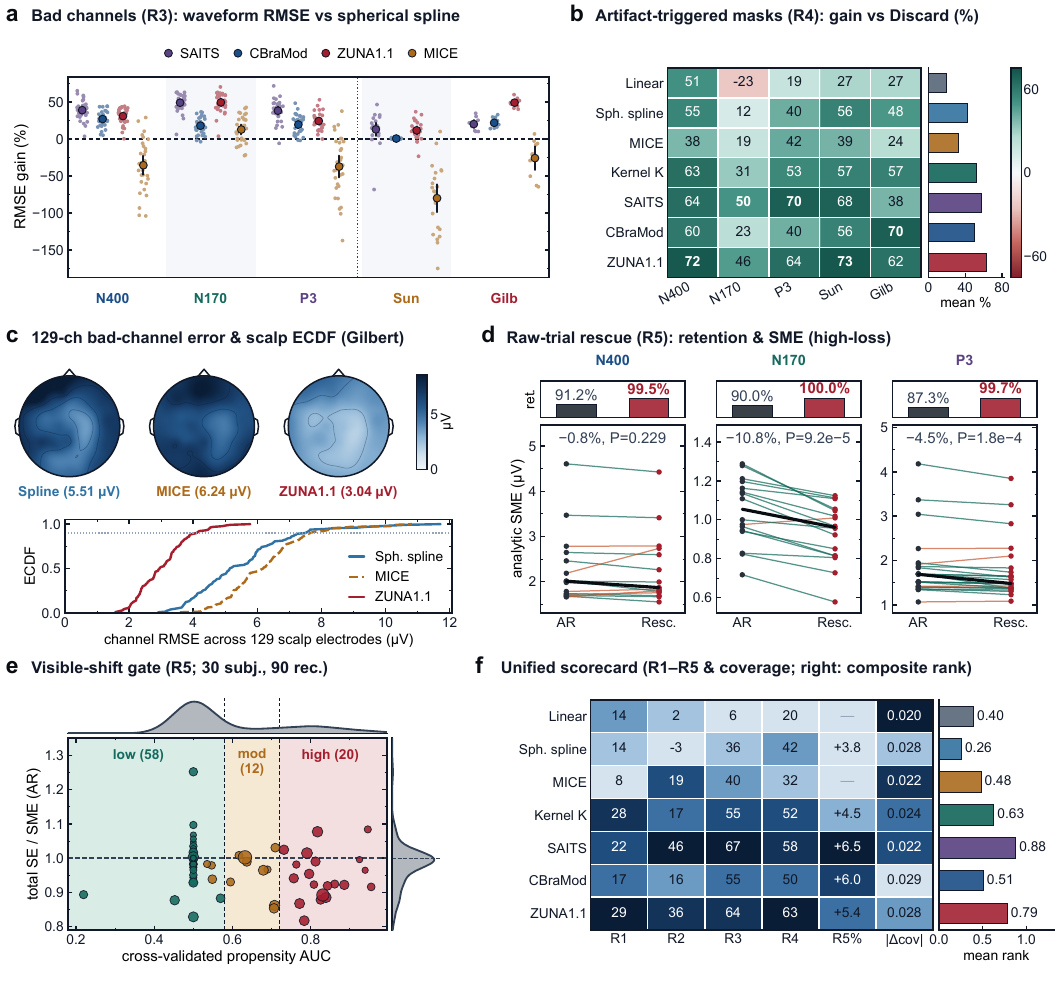}
  \caption{\textbf{Calibrated restoration across clustered bad channels, artifact-triggered masks and unrejected raw recordings.} (\textbf{a}) Per-participant calibrated waveform RMSE reduction relative to spherical-spline interpolation under 3--8 bad channels (R3); dots, participants; markers and bars, mean and 95\% CI. (\textbf{b}) Artifact-triggered threshold masks (R4): $7\times 5$ diverging contrast RMSE gain heatmap relative to Discard (bold, best per paradigm; 34/35 positive) paired with flush right family-mean bars. (\textbf{c}) Channel-wise reconstruction RMSE over the 129-channel Gilbert whole-scalp probe (6--10-electrode dropouts, 4 draws per participant; top, mean error over missing electrodes) and the corresponding 129-electrode empirical cumulative distribution function (bottom; dotted line, 90th percentile). (\textbf{d}) Raw ERP CORE recordings (R5): mean epoch retention (top bars) and paired analytic SME trajectories (bottom; bold black line, cohort median; teal, decrease) for participants losing more than five epochs under Autoreject alone versus calibrated rescue. (\textbf{e}) Visible-shift gate on raw recordings (30 unique participants, 90 sessions): cross-validated propensity AUC against the ratio of rescue total SE to Autoreject SME with flush top and right marginal KDEs; marker area scales with rejected epochs; dashed lines mark gate thresholds. (\textbf{f}) Unified scorecard across R1--R5 and mean absolute coverage deviation (shading encodes within-column rank) paired with flush right composite mean-rank bars.}
  \label{fig:real}
\end{figure}

Mixed clustered/scattered bad channels (R3) and real-artifact-triggered masks (R4) retain neighboring electrodes at affected latencies, permitting direct comparison against spatial and multivariate restoration baselines standard in electrophysiology (Fig.~\ref{fig:real}). Under R3, 3--8 bad electrodes (50\% spatially clustered, 50\% randomly scattered) intersected the ROI in 35\% of trials (Fig.~\ref{fig:real}a). Wrapping the strongest deep spatiotemporal predictor inside CalibEEG reduced calibrated waveform RMSE by $\vRcVsSplMin$--$\vRcVsSplMax\%$ relative to spherical-spline interpolation---the spatial repair engine of Autoreject \citep{perrin1989spherical,jas2017autoreject}---and by $\vRcVsMiceMin$--$\vRcVsMiceMax\%$ relative to ridge chained-equation MICE \citep{vanbuuren2011mice} across all five paradigms. A dedicated whole-scalp topographic probe on the 129-channel Gilbert montage (6--10 bad electrodes across all 129 channels, 4 draws per participant; Fig.~\ref{fig:real}c) exposes the spatial mechanism driving this gap. Instantaneous spherical splines (mean missing-channel RMSE $5.51\uV$) and MICE ($6.24\uV$) accumulate concentrated error inside contiguous 6--10-electrode dropouts where local harmonic boundary constraints thin out. Pretrained ZUNA1.1 ($3.04\uV$) couples non-local scalp geometry with temporal dynamics to compress error across the entire 129-electrode cumulative distribution.

Under R4, high-amplitude raw epochs harvested from each participant were tapered and injected into 30\% of clean trials to trigger realistic 65-$\mu$V amplitude-threshold plus temporal-padding masks, under which reconstruction of the clean EEG was evaluated. Across the complete $7\times 5$ paradigm--family matrix, calibrated estimation outperformed complete-case Discard in 34 of 35 cells, spanning every spatial, multivariate and neural family in all five paradigms (Fig.~\ref{fig:real}b). Peak contrast RMSE reductions reached $\vBestRdNfour\%$ on N400, $\vBestRdNonesev\%$ on N170, $\vBestRdPthree\%$ on P3, $\vBestRdSun\%$ on Sun LPP and $\vBestRdGil\%$ on Gilbert LPP (up to $\vBestRdMax\%$ overall). Pretrained ZUNA1.1 and SAITS consistently topped the family-mean gains across heterogeneous masks, while linear temporal interpolation remained positive in four of five paradigms, differing solely on the 40-ms N170 peak where sharp transient curvature exceeds piecewise-linear extrapolation.

Deploying CalibEEG directly on genuine unrejected raw ERP CORE recordings across all 30 unique confirmation participants (3 tasks; 90 sessions; R5) removes synthetic masking entirely. Across all 14,400 raw epochs, standard Autoreject retained 89.1\% (12,837/14,400 epochs: $\vRetARNfour\%$ N400, $\vRetARNonesev\%$ N170 and $\vRetARPthree\%$ P3); CalibEEG masked only artifact-flagged coordinates while preserving intact portions of each trial, lifting overall epoch retention to 99.7\% (14,363/14,400 epochs: $\vRetNfourZuna\%$, $\vRetNonesevZuna\%$ and $\vRetPthreeZuna\%$) and recovering 97.6\% (1,526/1,563) of Autoreject-rejected trials (Fig.~\ref{fig:real}d, top). Among high-loss participants losing more than five epochs under Autoreject, analytic SME \citep{luck2021sme} declined by $\vSmeRedNonesevZuna\%$ on N170 ($n=\vNHighNonesev$, $P_W=\vSmeRedPNonesevZuna$), $\vSmeRedPthreeZuna\%$ on P3 ($n=\vNHighPthree$, $P_W=\vSmeRedPPthreeZuna$) and $\vSmeRedNfourZuna\%$ on N400 ($n=\vNHighNfour$) with ZUNA1.1 (Fig.~\ref{fig:real}d, bottom). In practical terms, that SME drop yielded a mean effective trial-equivalent precision gain $N_{\mathrm{eff}}/N_{\mathrm{AR}}$ of $1.20\times$ (median $1.18\times$) in high-loss N170 participants and $1.08\times$ in high-loss P3 participants---equivalent to acquiring 20\% more clean N170 trials without extra recording time. Self-contained SAITS ($1.18\times$) and CPU kernel $K$ ($1.16\times$) captured nearly the entire gain independently. Prior to pooling, the visible-shift propensity gate \citep{rosenbaum1983propensity,austin2009balance} audited every raw session on common visible support (N400: $\vGreenNfour$ low, $\vYellowNfour$ moderate, $\vRedNfour$ high shift; N170: $\vGreenNonesev$/$\vYellowNonesev$/$\vRedNonesev$; P3: $\vGreenPthree$/$\vYellowPthree$/$\vRedPthree$; Fig.~\ref{fig:real}e), automatically stratifying moderate/high-shift sessions when stratum support permitted; per-session retention, five-predictor SME reductions and group-level Cohen's $d$ stability are detailed in \hyperref[fig:si_r5]{Supplementary Fig.~S3} and \hyperref[tab:si_r5]{Supplementary Table~S6}. Synthesizing all five corruption regimes and interval calibration errors into a unified ranking scorecard positioned SAITS and pretrained ZUNA1.1 highest overall, while every calibrated family improved decisively over complete-case Discard (Fig.~\ref{fig:real}f).

\subsection{Residual alignment inside an exact geometric phase cone governs foundation-model transfer}
\label{sec:res_phase}
\begin{figure}[tbp]
  \centering
  \includegraphics[width=\textwidth]{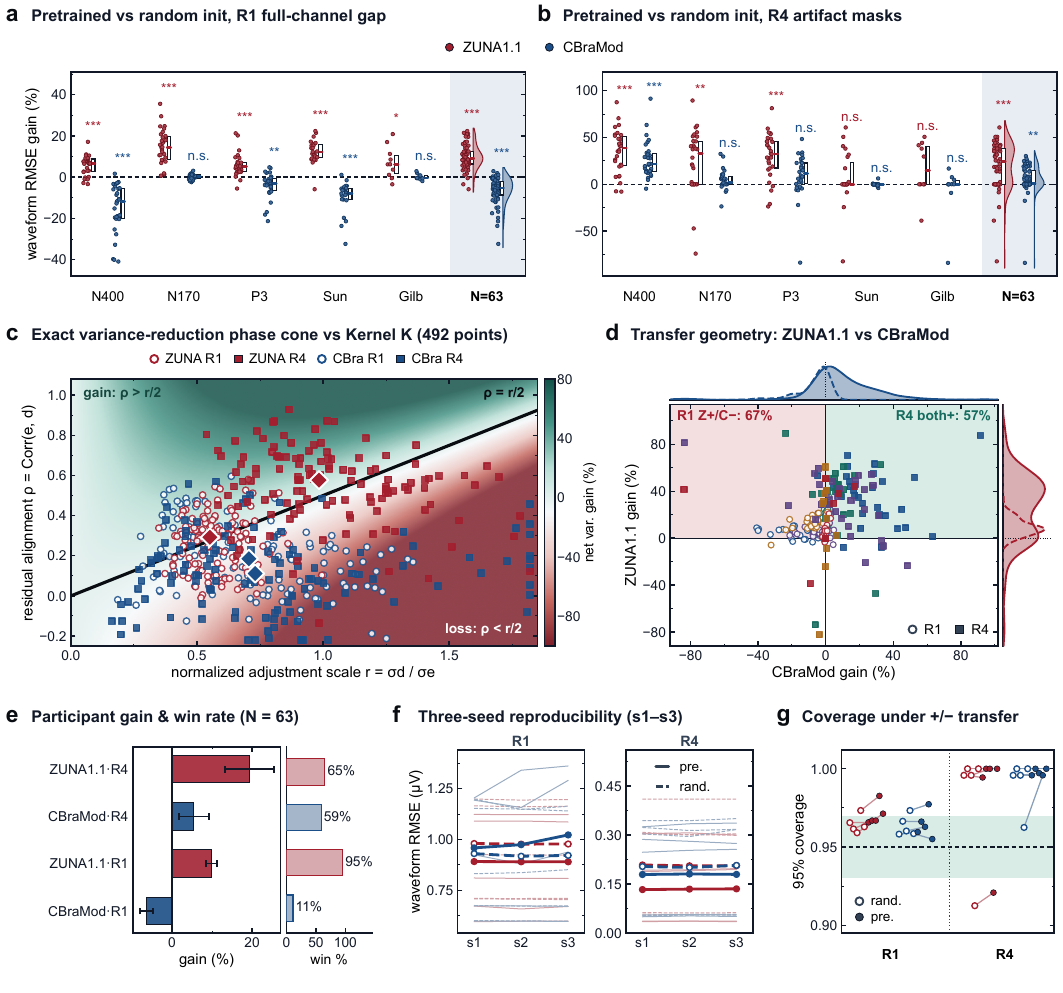}
  \caption{\textbf{Pretraining ablations and geometric phase-cone decomposition against native kernel $K$.} (\textbf{a},\textbf{b}) Calibrated waveform RMSE reduction of pretrained over randomly initialized backbones across the five paradigms and strictly independent participant averages ($N=63$; three seeds averaged; unaffected R4 records set to $0\%$) for R1 (a) and R4 (b); clouds show records or unique participants, white boxes IQRs and stars Holm-adjusted paired $t$-tests. (\textbf{c}) Exact 492-point geometric variance-reduction phase cone comparing pretrained backbones against kernel $K$ using exact condition-pooled variance-normalized coordinates $(r_{\mathrm{eff}},\rho_{\mathrm{eff}})$ (identity error $<1.2\times 10^{-13}$, zero sign flips; 14 extreme R4 loss outliers with $r_{\mathrm{eff}}\le 3.27$ or $\rho_{\mathrm{eff}}\ge -0.44$ pinned to panel borders with sign preserved) overlaid on the continuous percentage-gain field $100(2\rho r-r^2)$ and the analytical boundary $\rho=r/2$ (thick black line separating teal gain and burgundy loss zones; diamonds mark regime medians). (\textbf{d}) Participant-level pretraining transfer of ZUNA1.1 against CBraMod (open circles, R1; filled squares, R4) with top and right marginal KDEs highlighting CBraMod's geometry-dependent sign reversal. (\textbf{e}) Strictly independent participant-level ($N=63$) pretraining gain (mean $\pm$ 95\% CI, left) paired with participant win rate (\%, right). (\textbf{f}) Twin dual-scale three-seed reproducibility trajectories across R1 (left) and R4 (right) showing per-paradigm lines (thin) and pooled means (bold) for pretrained (solid) and randomly initialized (dashed) backbones. (\textbf{g}) Paradigm-level 95\% CI coverage comparing random (open) and pretrained (filled) initializations across positive and negative transfer.}
  \label{fig:pretraining}
\end{figure}

The divergent rankings of ZUNA1.1 and CBraMod across corruption geometries motivate isolating the causal contribution of large-scale pretraining itself. Because residual calibration guarantees design validity independently of predictor specification, comparing pretrained against randomly initialized backbones becomes a clean statistical-efficiency test. We fine-tuned both foundation architectures---ZUNA1.1 and CBraMod---from pretrained weights and from matched random initializations under identical optimization budgets across three random seeds each, quantifying calibrated ROI waveform RMSE across 63 unique held-out participants (\vNsubTotal\ records; Fig.~\ref{fig:pretraining}; \hyperref[tab:si_pretrain]{Supplementary Table~S7}). Because 24 of 123 R4 records (8 N170, 12 Sun, 4 Gilbert) experienced zero active readout masking across all eight draws ($\mathrm{RMSE}_{\mathrm{rand}}<10^{-9}\uV$), we define their relative gain as $0\%$ to avoid floating-point division noise and co-report full-cohort absolute RMSE reductions alongside an active-masked sensitivity subset (99 records, 47 unique participants). Pretraining of the 3D-coordinate diffusion autoencoder ZUNA1.1 delivered positive error reductions across every paradigm: on strictly independent participant-level inference ($N=63$ unique participants), mean gain reached $\vPreRaZunaGain\%$ on full-channel temporal gaps (R1; $t=\vPreRaZunaT$, $P=\vPreRaZunaP$, $\vPreRaZunaK$ improved; Holm-significant in $\vPreRaZunaNSig$ paradigms, $\max P_{\mathrm{Holm}}=0.017$; descriptive 123-record mean $\vPreRaZunaRecGain\%$, $\vPreRaZunaRecK$) and $\vPreRdZunaGain\%$ under R4 artifact-triggered masks ($t=\vPreRdZunaT$, $P=\vPreRdZunaP$, $\vPreRdZunaK$; absolute reduction $\vPreRdZunaDiffUv\uV$, $P=\vPreRdZunaDiffP$; active-masked sensitivity $\vPreRdZunaActGain\%$, $t=\vPreRdZunaActT$, $P=\vPreRdZunaActP$, $\vPreRdZunaActK$; descriptive 123-record mean $\vPreRdZunaRecGain\%$, $\vPreRdZunaRecK$; Fig.~\ref{fig:pretraining}a,b,e). By contrast, the clinical criss-cross transformer CBraMod exhibited a sharp geometry-dependent sign reversal, producing $\vPreRaCbraGain\%$ negative transfer under R1 full-channel gaps ($t=\vPreRaCbraT$, $P=\vPreRaCbraP$, $\vPreRaCbraK$ unique participants; descriptive 123-record mean $\vPreRaCbraRecGain\%$, $\vPreRaCbraRecK$) alongside $\vPreRdCbraGain\%$ positive transfer under R4 partial-channel masks ($t=\vPreRdCbraT$, $P=\vPreRdCbraP$, $\vPreRdCbraK$ unique participants; absolute reduction $\vPreRdCbraDiffUv\uV$, $P=\vPreRdCbraDiffP$; active-masked sensitivity $\vPreRdCbraActGain\%$, $t=\vPreRdCbraActT$, $P=\vPreRdCbraActP$, $\vPreRdCbraActK$; descriptive 123-record mean $\vPreRdCbraRecGain\%$, $\vPreRdCbraRecK$; Fig.~\ref{fig:pretraining}d,e). In the paired transfer plane, 67\% of R1 records fell into the ZUNA1.1-positive / CBraMod-negative quadrant, whereas 57\% of all R4 records (71\% of active-masked records) achieved joint positive transfer (Fig.~\ref{fig:pretraining}d). This divergence reflects an architecture--corruption matching mechanism. Like other coarse-window cross-dataset transformers operating without sensor coordinates \citep{yang2023biot,wang2025cbramod}, CBraMod tokenizes one-second segments without 3D electrode geometry. Full-channel temporal occlusion therefore starves its attention priors and induces negative transfer \citep{wang2019negtransfer}, whereas partial-channel masks preserve intact neighboring channels that criss-cross attention exploits effectively.

Distinct from the pretrained-versus-random ablation above, the exact finite-population variance-reduction identity follows directly from Euclidean inner products in residual space, $\|e-d\|^2=\|e\|^2-2\langle e,d\rangle+\|d\|^2$, giving $S_e^2-S_{e-d}^2 = 2\,\mathrm{Cov}(e,d)-\mathrm{Var}(d)$ within every condition (max condition-level error $8.5\times 10^{-14}$; Fig.~\ref{fig:pretraining}c). Let $e=Y-P^{(0)}$ denote the residual of the native kernel $K$ control and $d=P^{(1)}-P^{(0)}$ the prediction adjustment introduced by a foundation model. Calibrated variance decreases relative to kernel $K$ if and only if normalized adjustment scale $r=\sigma_d/\sigma_e$ and residual alignment $\rho=\mathrm{Corr}(e,d)$ satisfy $\rho>r/2$, yielding exact percentage variance gain $100(2\rho r-r^2)$. Using exact condition-pooled variance-normalized Euclidean coordinates $r_{\mathrm{eff}}=\{\overline{r_g^2}\}^{1/2}$ and $\rho_{\mathrm{eff}}=\overline{\rho_g r_g}/r_{\mathrm{eff}}$, all 492 record--backbone--regime operating points ($123\times 2\times 2$) satisfy $G_{\mathrm{net}}=100(2\rho_{\mathrm{eff}}r_{\mathrm{eff}}-r_{\mathrm{eff}}^2)$ within $<1.2\times 10^{-13}$ with zero sign discrepancies (0/492). In R1, ZUNA1.1 improved over random initialization on 113/123 records while improving calibrated variance over kernel $K$ on 61/123; under R4 it achieved median alignment $\rho_{\mathrm{eff}}=0.58$, placing $56.9\%$ of records inside the positive-gain cone $\rho_{\mathrm{eff}}>r_{\mathrm{eff}}/2$ (median net variance gain $+13.1\%$ over kernel $K$). By contrast, CBraMod exhibited weak residual alignment against kernel $K$ ($\rho_{\mathrm{eff}}=0.19$ in R1 and $0.11$ in R4) alongside large adjustment scales ($r_{\mathrm{eff}}=0.71$ and $0.73$), placing 69.9\% (R1) and 82.9\% (R4) of records below the $\rho=r/2$ threshold.

Twin-scale reproducibility trajectories confirmed that seed-to-seed variation remained negligible compared with both paradigm structure and pretraining shifts across all three independent initializations (Fig.~\ref{fig:pretraining}f). Crucially, calibrated 95\% confidence-interval coverage stayed anchored near nominal levels across both positive and negative transfer directions for both backbones (Fig.~\ref{fig:pretraining}g), demonstrating empirically that design-based inferential protection remains resilient to backbone degradation.

\subsection{Valid intervals require out-of-sample residuals and multi-block covariance}
\label{sec:res_validity}
Maintaining that backbone-invariant coverage across irregular three-dimensional masks rests on two structural conditions: strictly out-of-sample readout residuals and multi-block covariance estimation. Evaluating an auxiliary predictor on complete trials alongside damaged epochs requires a prediction context that preserves residual exchangeability across the entire readout support. A natural candidate drawn from self-supervised neural denoising copies the corruption geometry of a randomly chosen damaged trial from the same condition (geometry-matched blind-spot masking; \citealp{krull2019noise2void,batson2019noise2self,lecoq2021deepinterpolation}). Controlled ablation across irregular corruption regimes shows why geometry matching breaks inferential validity. Because a donor mask typically occludes only part of the readout support on a complete trial, predictors directly observe the unmasked readout coordinates and return the observed voltage ($P_{i,c,t}=Y_{i,c,t}$). Those exposed entries inject artificial zero residuals into $\bar e_{O,c,t}$ and $\hat S_{bb'}$, pulling the bias correction toward direct substitution and compressing estimated design variance. Under geometry-matched masks, median empirical coverage of 95\% intervals dropped to $\vOldCovRbMed\%$ in R2, $\vOldCovRcMed\%$ in R3 and $\vOldCovRdMed\%$ in R4, with individual paradigm--family cells falling as low as $\vOldCovRcMin\%$ in R3 and $\vOldCovRdMin\%$ in R4 (Fig.~\ref{fig:validity}a).

Preventing clean-trial readout exposure across the full readout support resolves this undercoverage structurally. Under the covering shadow-mask construction (Section~\ref{sec:estimator}), every trial withholds the full readout support $S$ during prediction: damaged trials additionally withhold their own corrupted coordinates, while complete trials retain a donor mask outside $S$. Every residual entering the estimator and covariance operator therefore represents a genuine out-of-sample error so that finite-population randomization orthogonality holds under exchangeable masks \citep{chernozhukov2018dml,imbens2015causal}. Switching from geometry-matched to covering masks restored empirical coverage across every irregular regime and predictor family while concurrently reducing contrast RMSE (Fig.~\ref{fig:validity}a). Across all held-out participants, families and regimes, the resulting deployment standard error tracked the hidden-truth oracle design standard error closely (log--log $r=\vSeLogR$, median ratio $\vSeRatioMed$; Fig.~\ref{fig:validity}b). On the demanding 129-channel Gilbert R3 topology ($B=9$ observation-pattern equivalence blocks across the 10-channel ROI at $N_g\approx 33$ trials per condition), the empirical block-residual correlation matrix revealed strong off-diagonal spatial coupling (median inter-block correlation $0.71$, range $0.28$--$0.94$) that accounted for $49.0\%$ of total design variance (Fig.~\ref{fig:validity}c, left). Consequently, omitting off-diagonal covariance terms lowered 1,800-draw coverage to $\vGilDiagCov\%$, whereas Frobenius-nearest positive-semidefinite covariance estimation attained $\vGilPsdCov\%$, matching the hidden-truth oracle ($\vGilOracleCov\%$) identically (Fig.~\ref{fig:validity}c, right).

A complementary finite-sample condition governs draws where localized artifacts corrupt only a few trials inside a short readout window, such as the 40-ms N170 latency band or brief R4 ocular bursts. Because the finite-population difference error equals a scaled contrast between the mean residual on the $N_g-n_b$ corrupted trials and that on the $n_b$ observed trials, its sampling tail is dictated by whichever set is smaller. When $N_g-n_b$ is small, heavy-tailed single-trial residuals dominate and a classical Welch reference with $n_b-1$ degrees of freedom \citep{welch1947student,satterthwaite1946variance} understates interval width. Assigning each active block $\min(n_b,N_g-n_b)-1$ degrees of freedom, following finite-population central limit theory \citep{li2017fpclt}, maintained valid coverage across draws with at least one corrupted readout sample (Fig.~\ref{fig:validity}f). Median coverage stood at $\vCovInfRdMed\%$ in R4 versus $\vCovWelchInfRdMed\%$ under Welch degrees of freedom; full R2--R4 coverage matrices, SE-to-oracle ratios and CI widths appear in \hyperref[fig:si_coverage]{Supplementary Fig.~S4}. On draws where no readout coordinate is corrupted ($\vFracExactRd\%$ of R4 draws), the calibrated estimate matches the complete-data contrast identically and its zero-width interval is exact.

\subsection{Analytical boundaries decouple predictor bias from outcome-dependent selection}
\label{sec:res_boundaries}
\begin{figure}[tbp]
  \centering
  \includegraphics[width=\textwidth]{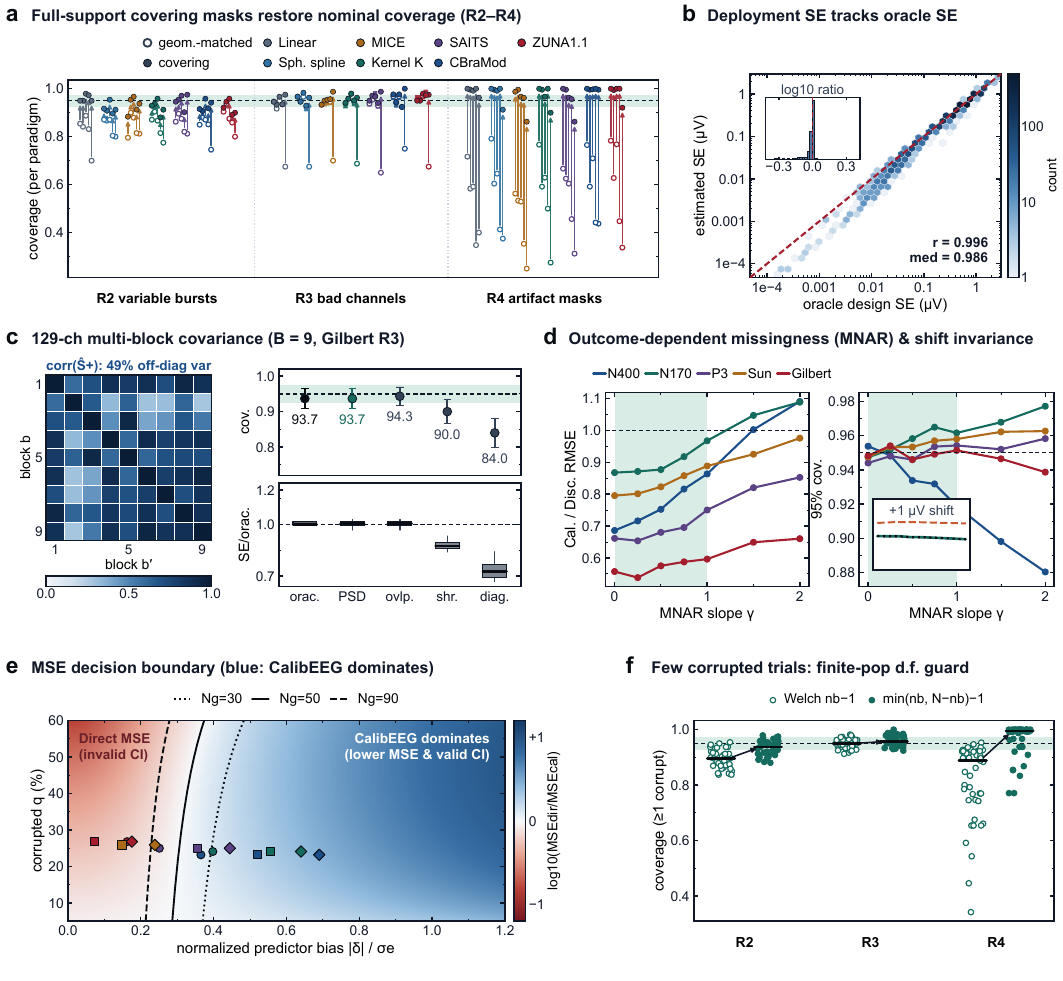}
  \caption{\textbf{Structural requirements for valid interval coverage and analytical operating boundaries.} (\textbf{a}) Coverage of 95\% intervals per paradigm and predictor family under geometry-matched blind-spot masks (open) versus full-support covering masks (filled) across R2--R4. (\textbf{b}) Two-dimensional log-density hexbin of deployment standard error against hidden-truth oracle design standard error across all participants, families and regimes, with top-left inset showing the $\log_{10}(\mathrm{SE}_{\mathrm{est}}/\mathrm{SE}_{\mathrm{oracle}})$ distribution. (\textbf{c}) Multi-block variance audit on 129-channel Gilbert R3 ($B=9$ blocks): empirical PSD-projected inter-block residual correlation matrix showing 49\% off-diagonal design-variance share (left), paired with 1,800-draw 95\% CI coverage (top right) and draw-level estimated-to-oracle SE ratio IQRs and 5--95\% whiskers (bottom right) across oracle and four covariance estimators. (\textbf{d}) Outcome-dependent missingness: calibrated contrast RMSE relative to Discard (left) and 95\% CI coverage (right) against MNAR slope $\gamma$; bottom-left inset contrasts identical curves for unshifted kernel $K$ (solid teal) and $+1\uV$-shifted kernel $K$ (dotted black) against $+1\uV$-shifted direct substitution (dashed terracotta). (\textbf{e}) Analytical $\log_{10}(\mathrm{MSE}_{\mathrm{dir}}/\mathrm{MSE}_{\mathrm{cal}})$ phase diagram with exact iso-trial boundaries ($N_g=30,50,90$), labeled calibration-dominant versus direct-MSE (invalid-CI) regimes and measured R1 operating points (circles, kernel $K$; diamonds, ZUNA1.1; squares, spline; colors, paradigms). (\textbf{f}) Coverage on draws with at least one corrupted readout sample under Welch ($n_b-1$, open) versus finite-population ($\min(n_b,N-n_b)-1$, filled) degrees of freedom, with arrows connecting regime medians.}
  \label{fig:validity}
\end{figure}

Design-based calibration relies on within-condition (or within-stratum) exchangeability between corrupted and observed trials \citep{rubin1976missing,little2019missing}. Mapping the breakdown envelope under non-ignorable outcome-dependent missingness through an exponential-tilting selection model \citep{scharfstein1999mnar}, $\Pr(M_i=1\mid Y_i)=\mathrm{logit}^{-1}(\alpha+\gamma z(Y_i))$, across log-odds slopes $\gamma\in[0,2]$ per standard deviation of hidden readout amplitude quantifies this tolerance explicitly (Fig.~\ref{fig:validity}d; \hyperref[tab:si_mnar]{Supplementary Table~S8}). Calibrated contrast RMSE stayed strictly below complete-case Discard throughout the realistic selection regime ($\gamma\le 1$) in all five paradigms. Intuitively, $\gamma=1$ corresponds to an odds ratio of $\exp(1)\approx 2.72$ per standard deviation of hidden ERP amplitude, meaning trials with 1\,SD stronger hidden responses are nearly three times as likely to be corrupted. The tipping point where calibrated error met Discard occurred at $\gamma^*\vGammaStarNfour$ for N400, $\gamma^*\vGammaStarNonesev$ for N170, $\gamma^*\vGammaStarPthree$ for P3, $\gamma^*\vGammaStarSun$ for Sun LPP and $\gamma^*\vGammaStarGil$ for Gilbert LPP. Adding a constant $+1\uV$ bias to the predictor left calibrated RMSE and coverage unchanged to within $\vShiftInvMax\uV$ across all values of $\gamma$ (Fig.~\ref{fig:validity}d, inset), confirming quantitatively that the estimator decouples predictor misspecification---which cancels algebraically---from non-ignorable outcome selection, which is bounded transparently via sensitivity analysis.

A second analytical boundary determines when design calibration outperforms direct substitution in point mean squared error in addition to guaranteeing interval validity. For a balanced two-condition contrast with $N_g$ trials per condition, corrupted fraction $q$, scalar residual standard deviation $\sigma_e$ and per-trial predictor contrast bias $\delta$, calibration achieves strictly lower mean squared error than direct substitution if and only if $|\delta|/\sigma_e>\sqrt{2(2-q)/\{N_g(1-q)\}}$ (Proposition~\ref{prop:phasecone}(ii), Section~\ref{sec:phasecone}). Because this dimensionless threshold contracts at rate $N_g^{-1/2}$, even modest cross-subject amortization bias overtakes direct substitution's variance advantage as trial counts accumulate. Projecting the empirical R1 operating points of all five paradigms onto this phase diagram cleanly partitions the two signal regimes (Fig.~\ref{fig:validity}e). The three cognitive ERPs (N400, N170 and P3) lie squarely inside the calibration-dominant zone where design calibration improves both point risk and interval coverage. The lower-amplitude affective LPP paradigms sit near the phase boundary, where calibration maintains nominal coverage at virtually matched point error.

\subsection{Generalization across covariate shift, factorial designs, dense montages, and spectral analyses}
\label{sec:res_practice}
\begin{figure}[tbp]
  \centering
  \includegraphics[width=\textwidth]{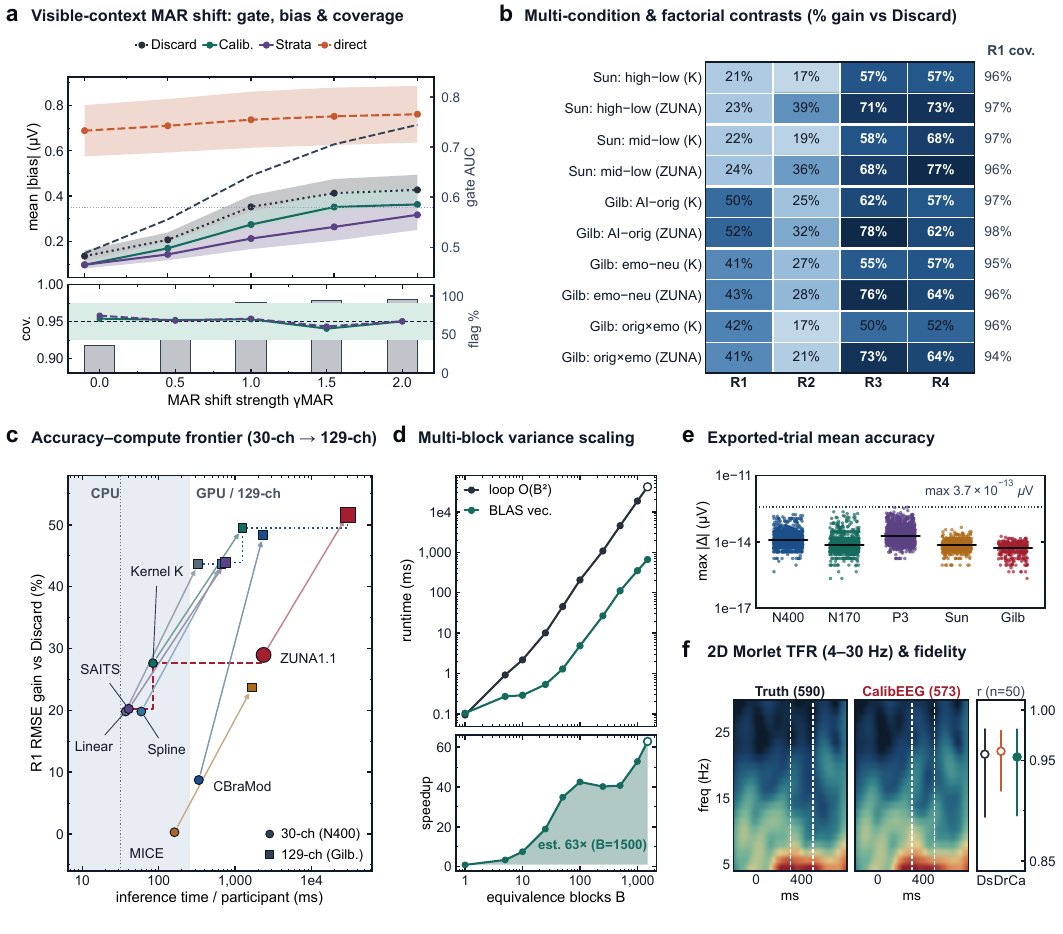}
  \caption{\textbf{Methodological generalization across covariate shift, factorial contrasts, computational scaling and spectral analysis.} (\textbf{a}) Two-tier visible-context MAR diagnostic: mean absolute contrast bias of Discard, direct substitution, CalibEEG and stratified CalibEEG (shading, 95\% CI over participants) alongside gate propensity AUC (gray dashed, right axis; top), paired with 95\% CI coverage and percentage of participants flagged by the gate (gray bars; bottom). (\textbf{b}) Dense $10\times 4$ contrast RMSE gain heatmap relative to Discard across all multi-condition (Sun) and factorial (Gilbert) contrasts in R1--R4 for kernel $K$ and ZUNA1.1, paired with flush right R1 coverage. (\textbf{c}) Dual-montage accuracy--compute scaling frontier from 30-channel N400 (circles) to 129-channel Gilbert (squares) with per-family scaling arrows, Pareto frontiers (dashed/dotted), marker area scaled to peak GPU VRAM and vertical dotted line marking calibration overhead. (\textbf{d}) Multi-block variance runtime for explicit pairwise loops versus BLAS vectorization ($52.8\times$ measured at $B=1{,}000$; estimated $\vVecSpeedup\times$ at $B=1{,}500$, open marker) and resulting speedup curve (bottom). (\textbf{e}) Maximum discrepancy between exported-trial means and calibrated means across all records, regimes and predictors (bars, medians; dotted line, observed maximum $\vExportMax\uV$). (\textbf{f}) Grand-average N400 2D Morlet wavelet time--frequency spectrograms ($4$--$30\,$Hz, log$_{10}$ power; dashed lines mark the 300--500\,ms readout window; headers list peak post-stimulus power) for ground truth versus CalibEEG export, paired with flush right 50-session (30 unique participants) spectral correlation strip (medians and IQRs for Discard, direct substitution and CalibEEG).}
  \label{fig:practice}
\end{figure}

Beyond uniform missingness and two-condition readouts, experimental electrophysiology routinely involves amplitude-dependent artifact occurrence, multi-factor designs, dense sensor arrays and downstream spectral analyses. When corruption probability covaries with observable signal amplitude across trials, the outer visible-shift gate determines whether trials satisfy unstratified exchangeability or require covariate-stratified estimation \citep{rosenbaum1983propensity,imbens2015causal}. Under visible-context missingness at random (MAR), where corruption probability increases with an observable composite strictly outside the gap ($0.65\,z_{\mathrm{flank}}+0.20\,z_{\mathrm{DC}}+0.15\,z_{\mathrm{RMS}}$, combining adjacent 80-ms ROI flanker amplitude, DC offset, and visible RMS), stratified ($\le$5-fold) cross-validated propensity AUC increased monotonically from $\vMarAucZero$ (under completely random masks) to $\vMarAucTwo$ at the strongest shift, elevating the share of flagged records from $\vMarFlagZero\%$ to $\vMarFlagTwo\%$ (Fig.~\ref{fig:practice}a). At that shift intensity, switching to composite visible-context stratified calibration (stratified on the same weighted score) cut mean absolute contrast bias from $\vMarBiasUnsTwo\uV$ (unstratified) to $\vMarBiasStrTwo\uV$---versus $\vMarBiasDiscTwo\uV$ for complete-case Discard---while preserving nominal 95\% coverage ($\vMarCovStrTwo\%$). Without modification, the same difference operator extends directly to multi-condition Sun LPP and $2\times 3$ two-factor Gilbert contrasts (AI $-$ original, emotional $-$ neutral, and origin $\times$ emotion; Fig.~\ref{fig:practice}b). Across all ten contrast--predictor rows, CalibEEG delivered positive RMSE gains in all 40 cells (reaching 73--78\% in R3--R4) alongside nominal 94--98\% R1 coverage.

Computationally, the closed-form calibration core adds negligible latency relative to neural forward passes, leaving the accuracy--compute Pareto frontier governed almost entirely by predictor choice (Fig.~\ref{fig:practice}c). Scaling from 30-channel N400 to 129-channel Gilbert recordings preserved the relative efficiency hierarchy: native kernel $K$ and SAITS captured substantial precision gains within sub-second CPU or entry-level GPU budgets, whereas pretrained ZUNA1.1 achieved the highest absolute accuracy under GPU acceleration. Formulating the multi-block covariance via two BLAS matrix products achieved a measured $52.8$-fold speedup at 1{,}000 equivalence blocks (and an estimated $\vVecSpeedup$-fold speedup at 1{,}500 blocks via quadratic loop extrapolation) relative to explicit pairwise loops while agreeing numerically to within $\vVecMaxDiff$ (Fig.~\ref{fig:practice}d).

Finally, signal-consistent single-trial export reproduced calibrated condition averages to within $\vExportMax\uV$ across every record, regime and predictor, ensuring that any downstream linear trial-averaging or scalp-topography operator inherits the calibrated ERP identically (Fig.~\ref{fig:practice}e). We also audited downstream 2D Morlet wavelet time--frequency power ($4$--$30\,$Hz; \citealp{cohen2014neural}) across 50 sessions from 30 unique held-out participants (10 ERP CORE across 3 tasks, 10 Sun, 10 Gilbert; Fig.~\ref{fig:practice}f). On grand-average N400 spectrograms, direct substitution attenuated peak post-stimulus power from $589.9$ (ground truth) to $403.3$, whereas CalibEEG exports preserved the spectral profile at peak power $572.9$. Across the 50 sessions, exported time--frequency maps attained median correlation $r=\vTfrCorrCalMed$ with ground truth (versus $\vTfrCorrDiscMed$ for complete-case Discard).

% =====================================================================================
\section{Discussion}
\label{sec:discussion}

\subsection{Decoupling predictive waveform fidelity from participant-level inferential validity}
\label{sec:disc_decouple}
Advances in neural EEG reconstruction have shifted the central methodological question for experimental ERP research from predictive waveform fidelity to inferential validity. Our results trace this barrier to cross-subject amortization: any model fitted across external development cohorts approximates a population conditional expectation, which diverges systematically from individual held-out participants whose cortical leadfields, skull conductivities and cognitive response scales span a several-fold range \citep{nunez2006electric,clayson2017psychometric}. Supplying experimental condition labels eliminates attenuation toward the condition-pooled grand mean while preserving shrinkage toward the cohort's condition-specific expectation. Valid participant-level inference therefore demands an orthogonal design-based calibration layer whose statistical guarantees hold independently of model correctness. By generalizing finite-population difference estimation \citep{cassel1976difference,sarndal1992modelassisted,robins1994aipw,angelopoulos2023ppi} to irregular three-dimensional channel--time masks, CalibEEG anchors bias elimination to each participant's observed support and attaches an exact multi-block finite-population variance, transforming foundation models, self-attention imputers and classical interpolants alike into interchangeable engines of statistical precision with valid finite-sample coverage under mask exchangeability.

Viewed through modern semiparametric statistics, the two validity requirements isolated here represent the finite-population, tensor-valued analogues of Neyman orthogonality and cross-fitting \citep{chernozhukov2018dml,imbens2015causal}. First, prediction residuals entering the difference estimator must remain strictly out of sample at every coordinate of the readout support. Geometry-matched blind-spot masking---the workhorse of self-supervised representation denoising \citep{krull2019noise2void,batson2019noise2self,lecoq2021deepinterpolation}---leaves exposed readout coordinates on complete trials whenever corruption masks are partial; those exposed entries inject artificial zero residuals that attenuate both bias removal and variance estimation. Covering shadow masks eliminate this leakage structurally by withholding the entire readout support across all trials while retaining trial-specific visible context outside the readout. Second, irregular multi-block missingness couples observation indicators across space and time: on 129-channel Gilbert R3 data, empirical inter-block residual correlations accounted for 49\% of total design variance, confirming why positive-semidefinite multi-block covariance estimation is indispensable whenever electrodes drop out in spatial clusters. Pairing that covariance matrix with finite-population per-block degrees of freedom \citep{li2017fpclt} aligns the sampling reference with whichever trial set---observed or corrupted---is smaller, bringing deployment standard errors into tight agreement with hidden-truth oracle variances across both 30-channel and 129-channel montages.

\subsection{Inductive biases and geometric selection laws for neural foundation models}
\label{sec:disc_foundation}
Decoupling inferential validity from predictor architecture also yields a clear design law for evaluating biomedical foundation models across structured neural time series, including EEG, MEG, intracranial recordings and functional neuroimaging. Once unbiasedness and coverage are enforced externally, architectural pretraining can be judged purely on calibrated statistical efficiency. The exact variance-reduction phase cone $\rho>r/2$ maps that judgment onto two interpretable quantities---residual alignment $\rho=\mathrm{Corr}(e,d)$ and normalized adjustment scale $r=\sigma_d/\sigma_e$---relative to a fast kernel control. Coordinate-aware 3D diffusion pretraining (ZUNA1.1) achieved high alignment and positive transfer across all five paradigms under both full-channel and real-artifact corruption. By contrast, coarse one-second window pretraining without 3D sensor coordinates (CBraMod) improved efficiency selectively when partial spatial context survived and triggered negative transfer under full-channel temporal occlusion \citep{wang2019negtransfer}. These results identify two concrete inductive biases for scientific neural foundation models: continuous spatial-coordinate encoding and sub-readout temporal tokenization. Both properties preserve fine local boundary conditions around masked physiological events, maximizing alignment $\rho$ with true residual error while keeping adjustment variance $r^2$ disciplined. This geometric diagnostic extends directly to emerging EEG foundation models \citep{jiang2024labram,yang2023biot,wang2024eegpt,jiang2025neurolm} and to cross-modal neurophysiology architectures, guaranteeing that downstream inference stays protected even when pretraining transfer reverses sign.

\subsection{Translational deployment across missingness regimes and compute budgets}
\label{sec:disc_deploy}
From a translational perspective, these properties speak directly to clinical, developmental and high-density cognitive neuroscience cohorts where clean trial budgets are most constrained. Complete-case epoch rejection forces a harsh trade-off between inflated single-participant measurement error \citep{luck2021sme} and selective participant attrition \citep{kappenman2016clinical}, both of which erode group statistical power \citep{boudewyn2018trials}. In patient and pediatric cohorts, where ocular and myogenic artifacts correlate with clinical severity or age, dropping high-loss participants also threatens external validity of cohort-level inference. On unrejected raw ERP CORE recordings, masking only artifact-flagged coordinates while preserving intact portions of flagged epochs lifted trial retention above 99\% and reduced standardized measurement error significantly in high-loss participants without distorting group-level effect sizes. Because CalibEEG requires zero per-participant model retraining and exports signal-consistent completed epochs whose arithmetic average equals the calibrated ERP to machine precision, laboratories gain these precision improvements while keeping existing preprocessing, visualization and second-level statistical pipelines intact.

In empirical study design, the three methodological layers interact cleanly across missingness mechanisms and computational budgets. Evaluating any participant-disjoint reconstruction model under covering shadow masks pairs directly with the visible-shift propensity gate on common observable support \citep{rosenbaum1983propensity,austin2009balance}. Under low shift, unstratified calibration pools trials directly; under moderate visible-context MAR shift, visible-context stratified calibration removes selection bias while preserving nominal coverage; under high shift, the gate triggers explicit MNAR sensitivity bounds or reverts conservatively to trial rejection \citep{scharfstein1999mnar,little2019missing}. Where automated amplitude-threshold detectors might couple coordinate-level mask edges to underlying ERP polarity, readout-block coarsening grounded in coarsening-at-random theory \citep{heitjan1991coarsening} anchors missingness to the macroscopic artifact burst; controlled R4 evaluations verified robustness even without coarsening. Across compute regimes, orthogonal calibration eliminates single-backbone dependency entirely. Self-contained predictors trained without external checkpoints---native kernel $K$ on standard CPUs and SAITS on entry-level GPUs, with SAITS topping the unified R1--R5 composite ranking (Fig.~\ref{fig:real}f)---already deliver large precision gains and strong empirical coverage. Open pretrained foundation architectures such as peer-reviewed CBraMod \citep{wang2025cbramod} and ZUNA1.1 \citep{warner2026zuna} enter strictly as interchangeable statistical-efficiency upgrades, while two-matrix BLAS covariance evaluation scales multi-block inference tractably to 129-channel montages.

\subsection{Analytical operating boundaries, generality, and limitations}
\label{sec:disc_limits}
Clear analytical operating conditions delineate the scope of these guarantees and resolve the classical accuracy--validity decision cleanly. Equation~\eqref{eq:boundary} establishes a transparent trade-off: whenever an investigator requires valid uncertainty quantification or analyzes moderate-to-large ERP contrasts (such as N400, N170 and P3), design calibration dominates direct substitution on both point error and interval coverage simultaneously. Even in lower-amplitude regimes near the boundary (such as small-trial affective LPP contrasts), calibration preserves nominal finite-population coverage at virtually matched point risk. Exact finite-population unbiasedness holds strictly for linear functionals of condition means, encompassing cognitive, affective and motor ERPs (such as lateralized readiness or error-related negativity), scalp topographies and multi-factor interactions. Nonlinear single-trial transforms---such as induced oscillatory power and inter-trial phase coherence \citep{cohen2014neural}---merit dedicated nonlinear influence-function derivations to pair formal asymptotic guarantees with the high empirical Morlet spectral fidelity demonstrated here. Extending orthogonal calibration to multi-session longitudinal recordings and source-space inverse reconstructions represents an equally natural next step, because linear inverse operators commute directly with coordinate-wise residual transport. Observable-support propensity gating audits exchangeability over pre-mask visible covariates; unobservable outcome-dependent selection (MNAR) is non-identifiable from observed data alone \citep{rubin1976missing,little2019missing} and is therefore bounded explicitly through tipping-point sensitivity envelopes \citep{scharfstein1999mnar}. In ultra-high-density montages combining small per-condition trial counts with uncoarsened detector masks---exemplified by 129-channel Gilbert R4 ($N_g\approx 33$), where multi-block covariance estimation approaches the $B\sim N_g$ regime---diagonal covariance shrinkage \citep{ledoit2004shrinkage} and readout-block coarsening offer principled finite-sample stabilization. Because Propositions~1--3 depend only on finite-population mask exchangeability, linear readout projections, and positive-semidefinite block covariances rather than EEG-specific biophysics, the same calibration and phase-cone selection framework extends naturally to other masked spatiotemporal sensor modalities, including magnetoencephalography, intracranial recordings, and wearable multi-sensor arrays. Finally, calibrated participant contrasts and their design standard errors feed directly as first-level inputs into hierarchical mixed-effects models and cluster-based permutation tests \citep{maris2007cluster}, providing a direct bridge to end-to-end two-level calibrated electrophysiology.

% =====================================================================================
\section{Conclusions}
\label{sec:conclusion}
This study resolves the structural tension between cross-subject reconstruction fidelity and participant-level inferential validity in corrupted EEG recordings. Population-trained deep imputers and foundation models minimize cohort-level squared error, which inevitably shrinks unseen individuals toward cohort expectations even when experimental condition labels are supplied. By embedding any fixed participant-disjoint predictor inside a closed-form finite-population calibration interface---combining covering shadow masks, dual-stream residual transport, vectorized positive-semidefinite multi-block covariance, finite-population degrees of freedom, and a common-support propensity gate---CalibEEG decouples representation learning from statistical inference without per-participant retraining.

The primary strengths of this framework are model-agnostic generality, computational tractability, and drop-in pipeline compatibility. Under the stated mask-exchangeability and out-of-sample residual conditions, any classical interpolant, self-attention imputer, or pretrained foundation model yields design-based unbiased linear ERP contrasts, even under negative transfer. Across 140 controlled benchmark cells spanning 63 unique held-out participants (\vNsubTotal\ records), median empirical 95\% interval coverage ranged from $\vCovRbMed\%$ to $\vCovRdMed\%$. Two-matrix BLAS covariance scales tractably to 129-channel montages ($52.8\times$ measured speedup at 1{,}000 blocks; estimated $\vVecSpeedup\times$ at 1{,}500 blocks), while signal-consistent single-trial export reproduces calibrated ERPs within $\vExportMax\uV$ and preserves downstream topographic, factorial, and time--frequency workflows.

Four methodological limitations delineate its operating scope. First, exact finite-population unbiasedness applies strictly to linear functionals of condition means; nonlinear single-trial transforms such as induced oscillatory power and inter-trial phase coherence currently enjoy empirical preservation rather than formal asymptotic theory. Second, while the observable propensity gate diagnoses and stratifies visible covariate shift, unobservable outcome-dependent missingness (MNAR) remains non-identifiable from observed data alone and must be bounded via tipping-point sensitivity analysis. Third, in ultra-high-density montages with small per-condition trial counts approaching $B\sim N_g$ (such as 129-channel Gilbert R4, where lower-tail cells dipped to 86.2\% coverage), pairwise block-covariance estimation loses stability unless combined with shrinkage or readout-block coarsening. Fourth, empirical evaluation focused on offline evoked EEG paradigms rather than online real-time brain--computer interfaces.

These findings offer concrete utility across neuroimaging, behavioral-methodology, and statistical machine-learning communities. Cognitive, developmental, and clinical EEG laboratories can retain 99.7\% of raw epochs using open-source MNE-Python tooling without abandoning established preprocessing pipelines, while machine-learning researchers gain an exact geometric benchmark law ($\rho>r/2$) for diagnosing relative calibrated variance gains over a control baseline. Because Propositions~1--3 depend only on mask exchangeability, linear projections, and positive-semidefinite block covariances rather than EEG-specific biophysics, the same framework extends directly to magnetoencephalography, intracranial recordings, and irregular multi-sensor spatiotemporal arrays. Promising future directions include deriving nonlinear influence-function calibration for induced spectral and phase-locking metrics, integrating first-level calibrated contrasts and design SEs into hierarchical mixed-effects and cluster-permutation tests, propagating residual transport through linear source-space inverse operators across longitudinal sessions, developing adaptive regularized block-covariance estimators for $B\sim N_g$ grids, and designing alignment-aware pretraining objectives targeting the $\rho>r/2$ transfer cone.

% =====================================================================================
\section*{CRediT authorship contribution statement}
\textbf{Xiao Jia:} Conceptualization, Methodology, Software, Validation, Formal analysis, Investigation, Data curation, Visualization, Writing -- original draft, Writing -- review \& editing.

\section*{Declaration of competing interests}
The author declares that there are no known competing financial interests or personal relationships that could have appeared to influence the work reported in this paper.

\section*{Ethics approval and consent to participate}
This study conducts secondary methodological analyses exclusively on publicly archived, fully de-identified human EEG datasets originally collected under institutional review board approval and written informed consent at the University of California, Davis (ERP CORE; \citealp{kappenman2021erpcore}), South China Normal University, Huntington Memorial Hospital, Cedars-Sinai Medical Center, and the California Institute of Technology (Sun 2023; \citealp{sun2023emotion}), and the University of Florida (Gilbert 2026; \citealp{gilbert2026pictures,santosmayo2026concept2brain}). No new human participants were recruited, no new human data were collected, and the author had no access to individually identifiable information or re-identification keys. Under institutional guidelines for secondary analysis of publicly available, previously de-identified data and applicable research ethics standards, no separate additional institutional ethics review was required. All analyses complied with the public licenses and de-identification safeguards of the source repositories.

\section*{Data and code availability}
All five EEG datasets analyzed in this study are publicly available on the Open Science Framework: ERP CORE N400 (\url{https://osf.io/29xpq/}), ERP CORE N170 (\url{https://osf.io/pfde9/}), ERP CORE P3 (\url{https://osf.io/etdkz/}), Sun 2023 (\url{https://osf.io/26rhz/}), and Gilbert 2026 (\url{https://osf.io/qrx8u/}). Open-source reference implementations of the CalibEEG estimators (\texttt{calibeeg}, compatible with MNE-Python \texttt{mne.Epochs} structures; \citealp{gramfort2013mne}), automated mathematical verification tests, SHA-256 cryptographic protocol manifests (\nolinkurl{protocol_v2_locked.json} and \nolinkurl{amendment_A1_covering_shadow_mask.json}), benchmark reproduction scripts, and participant-level numerical result tables are publicly archived on Zenodo (\href{https://doi.org/10.5281/zenodo.24932335}{\nolinkurl{https://doi.org/10.5281/zenodo.24932335}}).

\section*{Acknowledgments}
The author thanks the investigators of ERP CORE, Sun 2023, Gilbert 2026, CBraMod, and ZUNA1.1 for making their de-identified human EEG datasets and pretrained model checkpoints publicly available.

\section*{Funding}
This research did not receive any specific grant from funding agencies in the public, commercial, or not-for-profit sectors.

\section*{Supplementary information}
Supplementary Information (Sections~S1--S10: formal mathematical proofs S1--S6, data preparation, predictor architectures, worked MNE-Python interface, and protocol governance S7--S8, complete benchmark Tables~S1--S8, and Supplementary Figs.~S1--S4) is appended directly after the References in this document.

\bibliographystyle{plainnat}
\bibliography{references}

\clearpage
\input{supplementary_body}

\end{document}

%% file: generated/numbers.tex
\newcommand{\vBestRaGil}{51.6}
\newcommand{\vBestRaMax}{51.6}

\newcommand{\vBestRaNfour}{29.0}
\newcommand{\vBestRaNonesev}{16.4}
\newcommand{\vBestRaPthree}{32.6}
\newcommand{\vBestRaSun}{22.8}

\newcommand{\vBestRcMax}{78.4}

\newcommand{\vBestRdGil}{69.6}
\newcommand{\vBestRdMax}{72.6}

\newcommand{\vBestRdNfour}{71.6}
\newcommand{\vBestRdNonesev}{49.7}
\newcommand{\vBestRdPthree}{69.6}
\newcommand{\vBestRdSun}{72.6}

\newcommand{\vBiasRatioRaMax}{12}

\newcommand{\vBiasRatioRaMin}{8}

\newcommand{\vCBiasRaKer}{0.063}

\newcommand{\vCBiasRaZuna}{0.064}

\newcommand{\vCalRaNfourZuna}{0.791}

\newcommand{\vCovInfRdMed}{99.4}
\newcommand{\vCovRaMax}{98.3}
\newcommand{\vCovRaMed}{96.3}
\newcommand{\vCovRaMin}{94.6}

\newcommand{\vCovRbMed}{93.8}

\newcommand{\vCovRcMed}{95.8}

\newcommand{\vCovRdMed}{99.6}

\newcommand{\vCovWelchInfRdMed}{86.2}
\newcommand{\vDBiasRaCbra}{0.76}

\newcommand{\vDBiasRaKer}{0.51}

\newcommand{\vDBiasRaMice}{1.01}

\newcommand{\vDBiasRaSaits}{0.79}

\newcommand{\vDBiasRaZuna}{0.77}

\newcommand{\vDirRaNfourZuna}{1.510}

\newcommand{\vDirWorseRa}{19/21}

\newcommand{\vDiscRaNfour}{1.143}

\newcommand{\vExportMax}{3.7\times10^{-13}}

\newcommand{\vFracExactRd}{43}

\newcommand{\vGRaNfourZuna}{29.0}

\newcommand{\vGammaStarGil}{>2}
\newcommand{\vGammaStarNfour}{=1.50}
\newcommand{\vGammaStarNonesev}{=1.50}
\newcommand{\vGammaStarPthree}{>2}
\newcommand{\vGammaStarSun}{>2}
\newcommand{\vGilDiagCov}{84.0}
\newcommand{\vGilOracleCov}{93.7}
\newcommand{\vGilPsdCov}{93.7}
\newcommand{\vGreenNfour}{22}
\newcommand{\vGreenNonesev}{19}
\newcommand{\vGreenPthree}{17}
\newcommand{\vMarAucTwo}{0.744}
\newcommand{\vMarAucZero}{0.488}
\newcommand{\vMarBiasDiscTwo}{0.428}
\newcommand{\vMarBiasStrTwo}{0.318}
\newcommand{\vMarBiasUnsTwo}{0.364}
\newcommand{\vMarCovStrTwo}{95.0}
\newcommand{\vMarFlagTwo}{96}
\newcommand{\vMarFlagZero}{36}

\newcommand{\vNHighNfour}{15}
\newcommand{\vNHighNonesev}{16}
\newcommand{\vNHighPthree}{23}
\newcommand{\vNsubTotal}{123}

\newcommand{\vOldCovRbMed}{85.9}

\newcommand{\vOldCovRcMed}{94.6}
\newcommand{\vOldCovRcMin}{65.0}

\newcommand{\vOldCovRdMed}{58.3}
\newcommand{\vOldCovRdMin}{25.0}

\newcommand{\vPreRaCbraGain}{\ensuremath{-}6.46}
\newcommand{\vPreRaCbraK}{7/63}

\newcommand{\vPreRaCbraP}{1.2\times10^{-10}}
\newcommand{\vPreRaCbraRecGain}{\ensuremath{-}6.36}
\newcommand{\vPreRaCbraRecK}{31/123}
\newcommand{\vPreRaCbraT}{\ensuremath{-}7.73}

\newcommand{\vPreRaZunaGain}{+9.80}
\newcommand{\vPreRaZunaK}{60/63}
\newcommand{\vPreRaZunaNSig}{5/5}
\newcommand{\vPreRaZunaP}{4.0\times10^{-20}}
\newcommand{\vPreRaZunaRecGain}{+9.26}
\newcommand{\vPreRaZunaRecK}{113/123}
\newcommand{\vPreRaZunaT}{13.50}
\newcommand{\vPreRdCbraActGain}{+8.68}
\newcommand{\vPreRdCbraActK}{37/47}
\newcommand{\vPreRdCbraActP}{0.004}
\newcommand{\vPreRdCbraActT}{3.07}
\newcommand{\vPreRdCbraDiffP}{7.2\times10^{-5}}
\newcommand{\vPreRdCbraDiffUv}{+0.016}

\newcommand{\vPreRdCbraGain}{+5.43}
\newcommand{\vPreRdCbraK}{37/63}

\newcommand{\vPreRdCbraP}{0.006}
\newcommand{\vPreRdCbraRecGain}{+9.39}
\newcommand{\vPreRdCbraRecK}{78/123}
\newcommand{\vPreRdCbraT}{2.84}
\newcommand{\vPreRdZunaActGain}{+27.99}
\newcommand{\vPreRdZunaActK}{41/47}
\newcommand{\vPreRdZunaActP}{4.4\times10^{-9}}
\newcommand{\vPreRdZunaActT}{7.21}
\newcommand{\vPreRdZunaDiffP}{4.3\times10^{-4}}
\newcommand{\vPreRdZunaDiffUv}{+0.056}

\newcommand{\vPreRdZunaGain}{+19.31}
\newcommand{\vPreRdZunaK}{41/63}

\newcommand{\vPreRdZunaP}{4.9\times10^{-8}}
\newcommand{\vPreRdZunaRecGain}{+24.45}
\newcommand{\vPreRdZunaRecK}{87/123}
\newcommand{\vPreRdZunaT}{6.21}
\newcommand{\vRcVsMiceMax}{57.0}
\newcommand{\vRcVsMiceMin}{42.4}
\newcommand{\vRcVsSplMax}{50.2}
\newcommand{\vRcVsSplMin}{13.2}
\newcommand{\vRedNfour}{4}
\newcommand{\vRedNonesev}{6}
\newcommand{\vRedPthree}{10}
\newcommand{\vRetARNfour}{91.2}
\newcommand{\vRetARNonesev}{90.0}
\newcommand{\vRetARPthree}{87.3}

\newcommand{\vRetNfourZuna}{99.5}

\newcommand{\vRetNonesevZuna}{100.0}

\newcommand{\vRetPthreeZuna}{99.7}
\newcommand{\vSeLogR}{0.996}
\newcommand{\vSeRatioMed}{0.986}
\newcommand{\vShiftInvMax}{3.8\times10^{-15}}

\newcommand{\vSmeRedNfourZuna}{0.77}

\newcommand{\vSmeRedNonesevZuna}{10.83}

\newcommand{\vSmeRedPNonesevZuna}{9.2\times10^{-5}}

\newcommand{\vSmeRedPPthreeZuna}{1.8\times10^{-4}}

\newcommand{\vSmeRedPthreeZuna}{4.52}
\newcommand{\vTfrCorrCalMed}{0.953}
\newcommand{\vTfrCorrDiscMed}{0.956}
\newcommand{\vVecMaxDiff}{6.9\times10^{-18}}
\newcommand{\vVecSpeedup}{63}
\newcommand{\vYellowNfour}{4}
\newcommand{\vYellowNonesev}{5}
\newcommand{\vYellowPthree}{3}

%% file: supplementary_body.tex
% Supplementary Information fragment included by main.tex
\setcounter{section}{0}
\setcounter{table}{0}
\setcounter{figure}{0}
\setcounter{equation}{0}
\renewcommand{\thesection}{S\arabic{section}}
\renewcommand{\thetable}{S\arabic{table}}
\renewcommand{\thefigure}{S\arabic{figure}}
\renewcommand{\theequation}{S\arabic{equation}}
\renewcommand{\theHsection}{S.\arabic{section}}
\renewcommand{\theHtable}{S.\arabic{table}}
\renewcommand{\theHfigure}{S.\arabic{figure}}
\renewcommand{\theHequation}{S.\arabic{equation}}
\newtheorem{siprop}{Proposition}[section]

\begin{center}
  {\LARGE\bfseries Supplementary Information}\\[0.55em]
  {\large Model-agnostic calibration of deep reconstruction models for valid event-related potential inference from corrupted EEG}\\[0.45em]
  {\normalsize Xiao Jia}\\[0.2em]
  {\small School of Artificial Intelligence, The Chinese University of Hong Kong, Shenzhen, China}
\end{center}
\vspace{0.8em}
\noindent\rule{\textwidth}{0.5pt}
\vspace{0.4em}

\section*{Contents}
\begin{enumerate}
  \item[S1] Design unbiasedness, the out-of-sample condition and signal-consistent export.
  \item[S2] Multi-block finite-population variance and degrees of freedom.
  \item[S3] Analytical MSE decision boundary.
  \item[S4] Cross-subject amortization bias under condition conditioning.
  \item[S5] Variance-reduction phase-cone identity.
  \item[S6] Visible-context propensity gate.
  \item[S7] Data preparation, predictor architectures, numerical implementation and MNE-Python interface.
  \item[S8] Protocol governance and reproducibility.
  \item[S9] Complete result tables.
  \item[S10] Supplementary figures.
\end{enumerate}

% =====================================================================================
\section{Design unbiasedness, the out-of-sample condition and signal-consistent export}
\label{sec:si_theory}
Fix a participant and a condition with trials $i=1,\dots,N$, epochs $\mathbf Y_i\in\mathbb R^{C\times T}$ and corruption masks $M_i$; write $O=1-M$. A predictor $f$, fixed before the participant's data are seen, is evaluated under a prediction-context mask $\tilde M_i\supseteq M_i$, giving $\mathbf P_i$ and residuals $e_{i,c,t}=Y_{i,c,t}-P_{i,c,t}$. The calibrated mean and exported trials are
\begin{align}
\hat\mu^{\mathrm{cal}}_{c,t} &= \frac{1}{N}\sum_{i}P_{i,c,t}+\bar e_{O,c,t}, \qquad
\bar e_{O,c,t} = \frac{1}{n_{c,t}}\sum_{i:O_{i,c,t}=1}e_{i,c,t}, \\
\tilde Y_{i,c,t} &= O_{i,c,t}Y_{i,c,t}+(1-O_{i,c,t})(P_{i,c,t}+\bar e_{O,c,t}).
\end{align}

\begin{siprop}[export identity]
$N^{-1}\sum_i\tilde Y_{i,c,t}=\hat\mu^{\mathrm{cal}}_{c,t}$ for every coordinate, every mask and every predictor.
\end{siprop}
\begin{proof}
$\sum_i\tilde Y_{i,c,t}=\sum_{O=1}(P+e)+\sum_{O=0}(P+\bar e_O)=\sum_iP_{i,c,t}+n_{c,t}\bar e_O+(N-n_{c,t})\bar e_O$.
\end{proof}

\begin{siprop}[design unbiasedness]
Let the corruption patterns $\{M_i\}$ be assigned to trials by a uniformly random permutation $\pi$ (exchangeability within condition, or within strata). Whenever the shadow-mask construction satisfies out-of-sample residual orthogonality $\mathbb E_{\pi,d}[\bar e_{O,c,t}]=\mathbb E_{\pi,d}[\bar e_{c,t}]$---in particular whenever $(e_{1,c,t},\dots,e_{N,c,t})$ is invariant to $\pi$---$\mathbb E_{\pi,d}[\hat\mu^{\mathrm{cal}}_{c,t}]=\bar Y_{c,t}$.
\end{siprop}
\begin{proof}
Because $\hat\mu^{\mathrm{cal}}_{c,t}=\bar P_{c,t}+\bar e_{O,c,t}$ and $\bar e_{c,t}=\bar Y_{c,t}-\bar P_{c,t}$, $\mathbb E_{\pi,d}[\bar e_{O,c,t}]=\mathbb E_{\pi,d}[\bar e_{c,t}]$ yields $\mathbb E_{\pi,d}[\hat\mu^{\mathrm{cal}}_{c,t}]=\mathbb E_{\pi,d}[\bar P_{c,t}]+\bar Y_{c,t}-\mathbb E_{\pi,d}[\bar P_{c,t}]=\bar Y_{c,t}$. When $e$ and $P$ do not depend on $\pi$, each trial is observed at $(c,t)$ with equal probability under random assignment, so given $n_{c,t}$ the observed set is a simple random sample and $\mathbb E_\pi[\bar e_{O,c,t}]=\bar e_{c,t}$ identically.
\end{proof}

\paragraph{When does the out-of-sample condition hold?} It holds exactly if every trial is predicted under one common context $\tilde M=\bigcup_iM_i\cup S$, where $S$ is the readout support: $P$ is then a function of samples observed on all trials and does not depend on $\pi$. The default covering construction, $\tilde M_i=M_i\cup S$ (damaged) and $\tilde M_i=M_{d(i)}\cup S$ (complete, with a damaged donor $d(i)$), guarantees that no readout coordinate is visible to the predictor on any trial, so every residual that enters $\hat\theta$ is an out-of-sample error; it retains trial-specific context outside $S$ to improve prediction while introducing negligible context dependence in practice (main text, Fig.~5a,b). The geometry-matched construction $\tilde M_i=M_{d(i)}$ violates the condition: readout coordinates outside $M_{d(i)}$ are visible, the predictor reproduces them ($P=Y$, $e=0$), and $\bar e_O$ mixes zero and genuine residuals, shrinking the correction toward the direct estimate and the variance toward zero. The observable orthogonality diagnostic $\hat\rho_{\mathrm{in}}$ measures the fraction of observed readout entries with $|Y_{i,c,t}-P_{i,c,t}|\le 10^{-9}$ and flags in-sample target exposure above $0.01$.

\paragraph{Invariance.} Adding a coordinate-wise constant $a_{c,t}$ (possibly condition-specific) to $f$ shifts $\bar P_{c,t}$ by $a_{c,t}$ and $\bar e_{O,c,t}$ by $-a_{c,t}$; the calibrated estimate is unchanged. This explains the identical results for kernel $K$ and $K+1\uV$ in the MNAR sweep.

% =====================================================================================
\section{Multi-block finite-population variance and degrees of freedom}
\label{sec:si_var}
Partition the readout support $\Omega$ into blocks $\Omega_b$ of coordinates with identical observation vectors; let $n_b$ and $n_{bb'}$ be counts and overlaps, $U_{i,b}=\sum_{(c,t)\in\Omega_b}w_{c,t}e_{i,c,t}$ and $S_{bb'}$ the finite-population covariance of $U_{\cdot b}$ and $U_{\cdot b'}$.
\begin{siprop}
Under random assignment of the joint patterns and the out-of-sample condition,
\begin{equation}
\mathrm{Var}_\pi\Big(\sum_{(c,t)}w_{c,t}\hat\mu^{\mathrm{cal}}_{c,t}\Big)=\sum_{b,b'}\Big(\frac{n_{bb'}}{n_bn_{b'}}-\frac{1}{N}\Big)S_{bb'}.
\end{equation}
\end{siprop}
\begin{proof}
The error is $\sum_b(n_b^{-1}\sum_iO_{i,b}U_{i,b}-\bar U_b)$. For a uniformly random permutation, $\mathrm{Cov}(O_{i,b},O_{j,b'})$ equals $n_{bb'}/N-n_bn_{b'}/N^2$ for $i=j$ and $(n_bn_{b'}-n_{bb'})/\{N(N-1)\}-n_bn_{b'}/N^2$ otherwise; substituting and collecting terms gives $(n_{bb'}/(n_bn_{b'})-1/N)S_{bb'}$ for each pair, and the result follows by bilinearity.
\end{proof}
\noindent For one block this is $(1-n/N)S^2/n$. Deployment estimates $S_{bb'}$ from jointly observed trials via two matrix products ($\mathbf M_1=\tilde{\mathbf U}^\top\mathbf O$, $\mathbf M_2=\tilde{\mathbf U}^\top\tilde{\mathbf U}$), clips it by $\sqrt{S_{bb}S_{b'b'}}$, symmetrizes it and projects it onto the nearest symmetric positive semidefinite matrix in Frobenius norm \citep{higham1988psd}; we also compared linear diagonal shrinkage \citep{ledoit2004shrinkage} in main text Fig.~5c. Condition variances add with weights $c_g^2$. When visible-context stratification partitions condition $g$ into $H$ strata ($h=1,\dots,H$) with trial shares $w_{gh}=N_{gh}/N_g$, calibrated condition means, design variance and Welch--Satterthwaite effective degrees of freedom \citep{satterthwaite1946variance,welch1947student} combine as
\begin{equation}
\hat\mu^{\mathrm{strat}}_{g,c,t}=\sum_{h=1}^{H} w_{gh}\big(\bar P_{gh,c,t}+\bar e_{O,gh,c,t}\big),\quad
\widehat{\mathrm{Var}}_\pi(\hat\theta^{\mathrm{strat}})=\sum_{g=1}^{G} c_g^2\sum_{h=1}^{H} w_{gh}^2\hat V_{gh},\quad
\hat\nu_{\mathrm{WS}}=\frac{\big(\widehat{\mathrm{Var}}_\pi(\hat\theta^{\mathrm{strat}})\big)^2}{\sum_{g,h} c_g^4 w_{gh}^4 \hat V_{gh}^2 / \hat\nu_{gh}}.
\end{equation}

\paragraph{Degrees of freedom.} The calibrated error of a block is a difference between the mean residual of the $N-n_b$ corrupted and the $n_b$ observed trials, scaled by $(N-n_b)/N$. A finite-population central limit theorem requires both sets to grow \citep{li2017fpclt}; when few trials are corrupted the error is a mean of a few heavy-tailed single-trial residuals. We therefore assign each active block $\min(n_b,N-n_b)-1$ degrees of freedom and combine blocks, strata and conditions by Welch--Satterthwaite's formula \citep{satterthwaite1946variance,welch1947student}. Welch degrees of freedom ($n_b-1$) are reported for comparison (main text Fig.~5f). If no readout coordinate is corrupted the estimate is exact and the interval has zero width; coverage is therefore scored with a tolerance of $10^{-9}\uV$.

\paragraph{Raw recordings.} Without ground truth, the total standard error of a rescued contrast is $\mathrm{SE}_{\mathrm{total}}=\{\mathrm{SME}_{\mathrm{cal}}^2+\widehat{\mathrm{Var}}_\pi\}^{1/2}$, combining the analytic SME of the completed pool \citep{luck2021sme} with the design variance; the effective trial-equivalent gain relative to Autoreject is $N_{\mathrm{eff}}/N_{\mathrm{AR}}=(\mathrm{SME}_{\mathrm{AR}}/\mathrm{SE}_{\mathrm{total}})^2$.

% =====================================================================================
\section{Analytical MSE decision boundary}
\label{sec:si_boundary}
Consider two conditions with $N_g$ trials each, a corrupted fraction $q$, residual variance $\sigma_e^2$ of the scalar readout and a per-trial contrast bias $\delta$ of the predictor. Under random corruption the calibrated contrast is unbiased with
\begin{equation}
\mathrm{MSE}_{\mathrm{cal}}=\frac{2}{N_g}\frac{q}{1-q}\sigma_e^2,
\end{equation}
whereas direct substitution has bias $q\delta$ and variance from the $qN_g$ substituted predictions,
\begin{equation}
\mathrm{MSE}_{\mathrm{dir}}=(q\delta)^2+\frac{2}{N_g}q(1-q)\sigma_e^2.
\end{equation}
Hence $\mathrm{MSE}_{\mathrm{cal}}<\mathrm{MSE}_{\mathrm{dir}}$ if and only if $(q\delta)^2>\frac{2}{N_g}\frac{q^2(2-q)}{1-q}\sigma_e^2$, that is
\begin{equation}
\frac{|\delta|}{\sigma_e}>\sqrt{\frac{2(2-q)}{N_g(1-q)}}.
\end{equation}
The threshold decreases as $N_g^{-1/2}$; below it direct substitution can achieve lower point error while forfeiting nominal interval coverage whenever $\delta\neq 0$.

% =====================================================================================
\section{Cross-subject amortization bias under condition conditioning}
\label{sec:si_amort}
Let a predictor $f$ be fitted on development participants to minimize $\mathbb E_{\mathrm{dev}}\|Y-f(Y_{\mathrm{vis}},g)\|^2$. Its population target is $f^\ast(y,g)=\mathbb E_{\mathrm{pop}}[Y\mid Y_{\mathrm{vis}}=y,g]$. For a held-out participant $s$ with condition mean $\mu_{s,g}$, the participant-level bias of $f$ on corrupted samples decomposes as
\begin{equation}
\delta_{s,g}=\mathbb E_s[f(Y_{\mathrm{vis}},g)-Y]=\underbrace{\mathbb E_s[f^\ast(Y_{\mathrm{vis}},g)]-\mu_{s,g}}_{\text{amortization}}+\underbrace{\mathbb E_s[f-f^\ast]}_{\text{estimation, shift}}.
\end{equation}
The first term vanishes only if the visible context identifies the participant's condition mean exactly. Because the visible context is noisy single-trial EEG and individual ERP amplitudes vary several-fold, $\mathbb E_{\mathrm{pop}}[Y\mid Y_{\mathrm{vis}},g]$ is shrunk toward the cohort mean; conditioning on $g$ removes condition-agnostic attenuation toward the grand mean while preserving shrinkage toward the cohort's condition-specific expectation. Direct substitution inherits $q\sum_gc_g\delta_{s,g}$, whereas calibration removes any participant- and condition-specific constant in $\delta$ (Section~S1).

% =====================================================================================
\section{Variance-reduction phase-cone identity}
\label{sec:si_cov}
For residuals $e=Y-P^{(0)}$ of a control predictor and the change $d=P^{(1)}-P^{(0)}$ introduced by a candidate, $e-d=Y-P^{(1)}$ and
\begin{equation}
S^2_e-S^2_{e-d}=2\,\mathrm{Cov}(e,d)-\mathrm{Var}(d)
\end{equation}
exactly. Because the calibrated variance is proportional to the residual variance (Section~S2), the candidate improves calibrated precision if and only if $\mathrm{Corr}(e,d)>0.5\{\mathrm{Var}(d)/\mathrm{Var}(e)\}^{1/2}$.

% =====================================================================================
\section{Visible-context propensity gate}
\label{sec:si_gate}
For each trial, four core visible features are computed on the channel--time support observed on all trials (falling back to trial-specific supports if this covers less than 5\% of samples): RMS, standard deviation, 95th percentile of absolute amplitude, and mean (augmented with pre-stimulus RMS as a fifth feature when baseline indices are supplied; R5 evaluates the four core features). Following propensity-score balance diagnostics \citep{rosenbaum1983propensity,austin2009balance}, denoting damaged ($D_i=1$) and complete ($D_i=0$) trial groups with sizes $n_{\mathrm{dam}}$ and $n_{\mathrm{comp}}$, the gate reports (i) the stratified cross-validated AUC ($k=\min(5,n_{\mathrm{dam}},n_{\mathrm{comp}})$ folds) of an $\ell_2$-regularized ($C=1.0$) logistic regression predicting damage from standardized features, (ii) the maximal standardized mean difference against the sample-size-adaptive tolerance, and (iii) the share of damaged trials whose cross-validated propensity lies in the central 95\% of complete trials:
\begin{align}
\mathrm{SMD}_j &= \frac{|\bar x_{1,j}-\bar x_{0,j}|}{\sqrt{0.5(s_{1,j}^2+s_{0,j}^2)}},\qquad
\tau_{\mathrm{SMD}} = \max\!\left(0.25,\;1.5\sqrt{n_{\mathrm{dam}}^{-1}+n_{\mathrm{comp}}^{-1}}\right), \\
\mathrm{Overlap}_{95} &= \frac{1}{n_{\mathrm{dam}}}\sum_{i:D_i=1}\mathbb{I}\!\left(\hat\pi_i^{\mathrm{CV}}\in\big[q_{0.025}^{(0)},q_{0.975}^{(0)}\big]\right).
\end{align}
Low shift requires $\mathrm{AUC}_{\mathrm{CV}}<0.58$, $\max_j\mathrm{SMD}_j<\tau_{\mathrm{SMD}}$ and $\mathrm{Overlap}_{95}\ge0.80$; moderate shift $\mathrm{AUC}_{\mathrm{CV}}<0.72$ and $\mathrm{Overlap}_{95}\ge0.65$; all other cases are high shift. Computing features on a common support is essential: with trial-specific supports, a shorter or shifted visible window alters RMS and mean even under completely random masks and inflates the AUC.

% =====================================================================================
\section{Data preparation, predictor architectures, numerical implementation and MNE-Python interface}
\label{sec:si_protocol}
\paragraph{ERP CORE N400, N170, P3} (OSF \texttt{29xpq}, \texttt{pfde9}, \texttt{etdkz}; same 40 participants across all three tasks; 30 channels; 256\,Hz; $-0.2$ to $0.8$\,s with 26-ms stimulus-delay correction). Raw BIDS recordings were scaled to microvolts, band-pass filtered (0.1--30\,Hz), re-referenced as in ERP CORE (mastoids for N400 and P3; average for N170) and baseline-corrected. Participants 1--10 formed the development and 11--40 (30 unique confirmation participants across 3 tasks = 90 records) the confirmation cohort. Controlled regimes used Autoreject-accepted epochs (N400 995/3,282, N170 1,434/4,319, P3 1,649/5,236 development/confirmation trials); R5 used the unrejected raw epochs (3,600, 4,800 and 6,000 confirmation trials across 30 unique participants / 90 sessions, with 1,563 Autoreject rejections total).
\paragraph{Sun 2023} (OSF \texttt{26rhz}; 30 channels; 500\,Hz; $-0.5$ to $1.5$\,s; ROI Pz, 0.4--0.7\,s). Control experiment 1 (10 participants $\times$ 3 sessions, 8,400 trials) formed the development cohort, the main experiment ($N=23$ unique participants, 4,456 trials) the confirmation cohort; contrasts high $-$ low and middle $-$ low.
\paragraph{Gilbert 2026} (OSF \texttt{qrx8u}; 129-channel HydroCel; 500\,Hz; $-0.1$ to $1.4$\,s; 10-channel centroparietal ROI, 0.4--0.8\,s). 33 development participants (6,463 trials) and 10 unique confirmation participants (2,027 trials); $2\times 3$ origin $\times$ emotion factorial design yielding three contrasts: AI $-$ original, emotional $-$ neutral and origin $\times$ emotion. Across all five datasets, the held-out confirmation benchmark comprises 63 unique participants contributing 123 participant--paradigm records.
\paragraph{Predictors.} Linear: within-channel linear interpolation. Spherical spline: \citet{perrin1989spherical} interpolation from observed channels, falling back to temporal interpolation when all channels are missing. MICE: chained-equation ridge regression on $8\times$ downsampled spatiotemporal vectors across three imputations. Kernel $K$: ridge regression with a 0.75 linear $+$ 0.25 centered RBF kernel on visible downsampled waveforms and condition codes, anchored to the spline reconstruction. SAITS: two-layer diagonally masked self-attention (128 dimensions, 4 heads, 35 epochs). CBraMod: TUEG-pretrained criss-cross transformer, frozen with rank-8 LoRA on attention and feed-forward projections and a LayerNorm-stabilized residual head (160 updates). ZUNA1.1: frozen coordinate-aware diffusion encoder--decoder with rank-8 LoRA on decoder query/value projections and a zero-initialized observation projection (100--120 updates). All learned models were trained on development participants under the same covering prediction context they face at evaluation.
\paragraph{Implementation.} The multi-block covariance is computed with two matrix products over block indicator and residual matrices; Welch and finite-population degrees of freedom, strata and oracle variances share one code path. Unit tests cover export identity, shift invariance, multi-block coverage on irregular masks, stratified calibration, the covering construction, the in-sample orthogonality diagnostic, the absence of false gate alarms under random masks, MNAR sweeps and the variance-reduction identity.

\paragraph{Worked MNE-Python interface.} In empirical ERP workflows using MNE-Python \citep{gramfort2013mne}, \texttt{calibrate\_epochs} operates directly on standard \texttt{mne.Epochs} objects and boolean artifact masks \texttt{missing\_mask} of shape $(N, C, T)$:
{\footnotesize
\begin{verbatim}
from calibeeg import calibrate_epochs

result = calibrate_epochs(
    epochs,                         # standard mne.Epochs (stored in Volts)
    missing_mask=missing_mask,      # bool array (N, C, T); True = artifact
    predictor=fitted_predictor_fn,  # fixed (eeg_uv, mask, conds) -> P_uv
    contrasts={"N400": {"unrelated": 1.0, "related": -1.0}},
    readout_channels=["CPz"],
    readout_tmin=0.30,
    readout_tmax=0.50,
)
ce = result.calibration.contrasts["N400"]
print(f"Calibrated ERP: {ce.calibrated_amplitude:+.3f} uV "
      f"(95% CI [{ce.ci_low:+.3f}, {ce.ci_high:+.3f}] uV)")
print(f"Shift gate: {result.diagnostic.status} (AUC={result.diagnostic.propensity_auc:.3f})")
completed_epochs = result.completed_epochs  # signal-consistent mne.EpochsArray
\end{verbatim}
}

% =====================================================================================
\section{Protocol governance and reproducibility}
\label{sec:si_amend}
Participant partitions, corruption generators and benchmark structure were recorded in \nolinkurl{protocol_v2_locked.json} (UTC 2026-12-03T16:01:46Z; SHA-256 \nolinkurl{435109da5b47...}) as a local cryptographic governance archive (distinct from external public preregistration registries). Two execution updates are disclosed verbatim without modifying the original archive. First, whereas the initial manifest listed 100 mask draws per record across R1--R4, execution scaled draws to 50 (R1) and 8 (R2--R4) to remain computationally tractable across seven predictors including 382M-parameter ZUNA1.1. Second, after a 2026-12-04 diagnostic audit established that geometry-matched donor prediction contexts leave readout coordinates exposed on complete trials and that exact zero-width intervals require a numerical rounding tolerance, the updated cryptographic manifest (\nolinkurl{amendment_A1_covering_shadow_mask.json}, 2026-12-05) hashed all six affected source and configuration files, formalizing the covering shadow mask, finite-population degrees of freedom, $10^{-9}\uV$ coverage tolerance and common-support gate features while keeping participant partitions and primary endpoints unchanged. Geometry-matched donor results are archived verbatim in \nolinkurl{experiments/results/ablation_donor_shadow/} and compared directly in main text Fig.~5a: median 95\% coverage rose from $\vOldCovRbMed\%$, $\vOldCovRcMed\%$ and $\vOldCovRdMed\%$ (geometry-matched) to $\vCovRbMed\%$, $\vCovRcMed\%$ and $\vCovRdMed\%$ (covering) across R2, R3 and R4.

\paragraph{Ethics and de-identified reuse.} All five source EEG repositories consist of publicly archived, fully de-identified recordings collected under institutional review board approval and written informed consent in their primary studies (University of California, Davis for ERP CORE \citep{kappenman2021erpcore}; South China Normal University, Huntington Memorial Hospital, Cedars-Sinai Medical Center, and the California Institute of Technology for Sun 2023 \citep{sun2023emotion}; and the University of Florida for Gilbert 2026 \citep{gilbert2026pictures,santosmayo2026concept2brain}). No new human participants were recruited or recorded, and no access to re-identification keys occurred; under institutional guidelines for secondary analysis of publicly archived de-identified data, no separate additional institutional ethics review was required.

% =====================================================================================
\section{Complete result tables}
\label{sec:si_tables}
Tables~\ref{tab:si_full_erp_core_n400}--\ref{tab:si_full_gilbert2026} report every predictor in every regime for each paradigm (primary contrast); Table~\ref{tab:si_r5} reports raw-trial rescue on unrejected ERP CORE recordings; Table~\ref{tab:si_pretrain} reports the foundation-model pretraining ablations; and Table~\ref{tab:si_mnar} reports the outcome-dependent MNAR sweep.

\input{tables/tabS1_all_regimes_full}

\input{tables/tabS3_r5_rescue}
\input{tables/tabS2_pretraining}
\input{tables/tabS4_mnar}

% =====================================================================================
\clearpage
\section{Supplementary figures}
\label{sec:si_figures}

\begin{figure}[!htbp]
  \centering
  \includegraphics[width=0.96\textwidth]{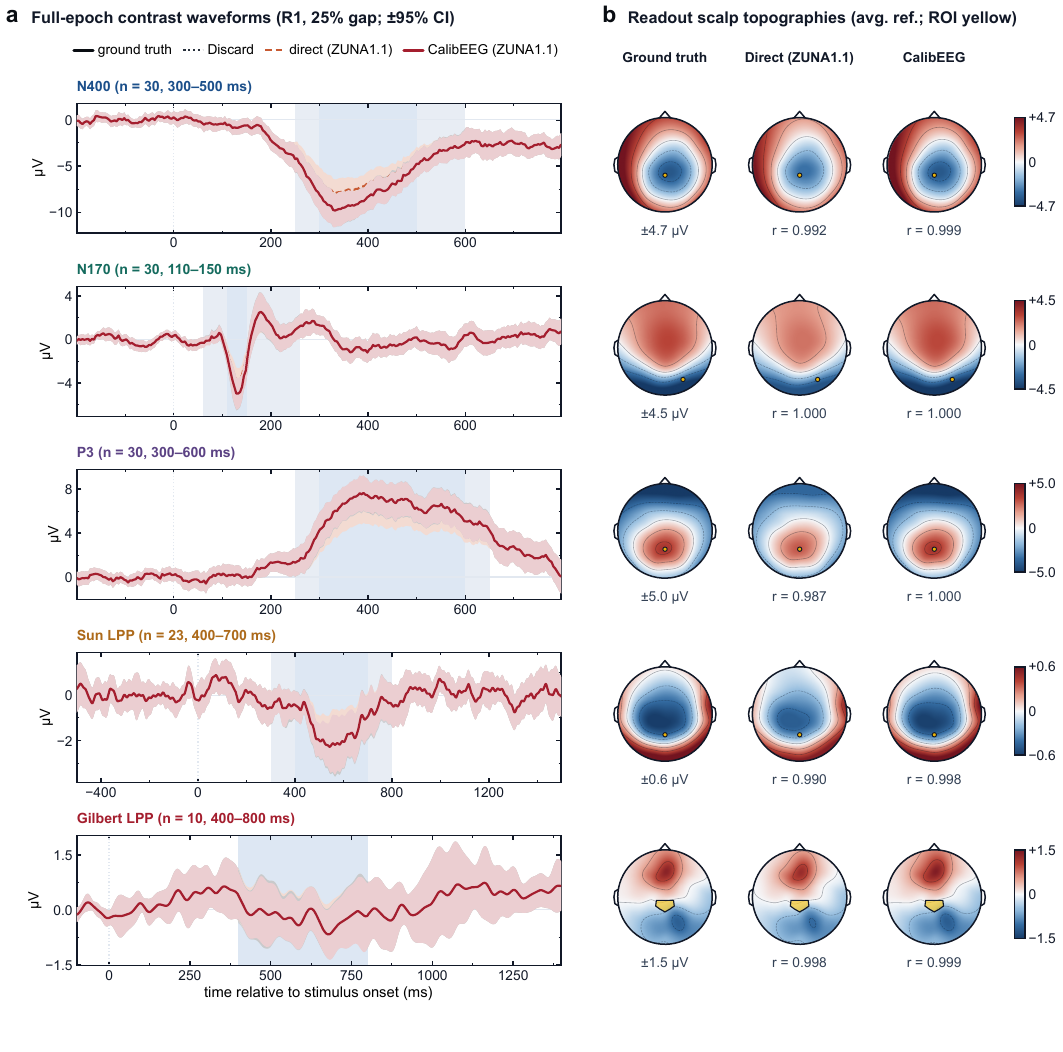}
  \caption{\textbf{Five-paradigm full-epoch waveforms and scalp topographies under temporal-gap corruption (R1, ZUNA1.1).} (\textbf{a}) Grand-average contrast waveforms across all held-out participants in each paradigm (shading, 95\% CI over participants; light gray band, R1 gap; blue band, readout window). Direct substitution attenuates the ERP inside the gap, whereas CalibEEG recovers the ground-truth trajectory with narrower uncertainty than complete-case Discard. (\textbf{b}) Corresponding readout-window scalp topographies (average reference; yellow markers/hull indicate the readout ROI; symmetric per-paradigm color scale; values below Direct and CalibEEG heads report spatial Pearson correlation $r$ with ground truth).}
  \label{fig:si_atlas}
\end{figure}

\begin{figure}[p]
  \centering
  \includegraphics[width=\textwidth]{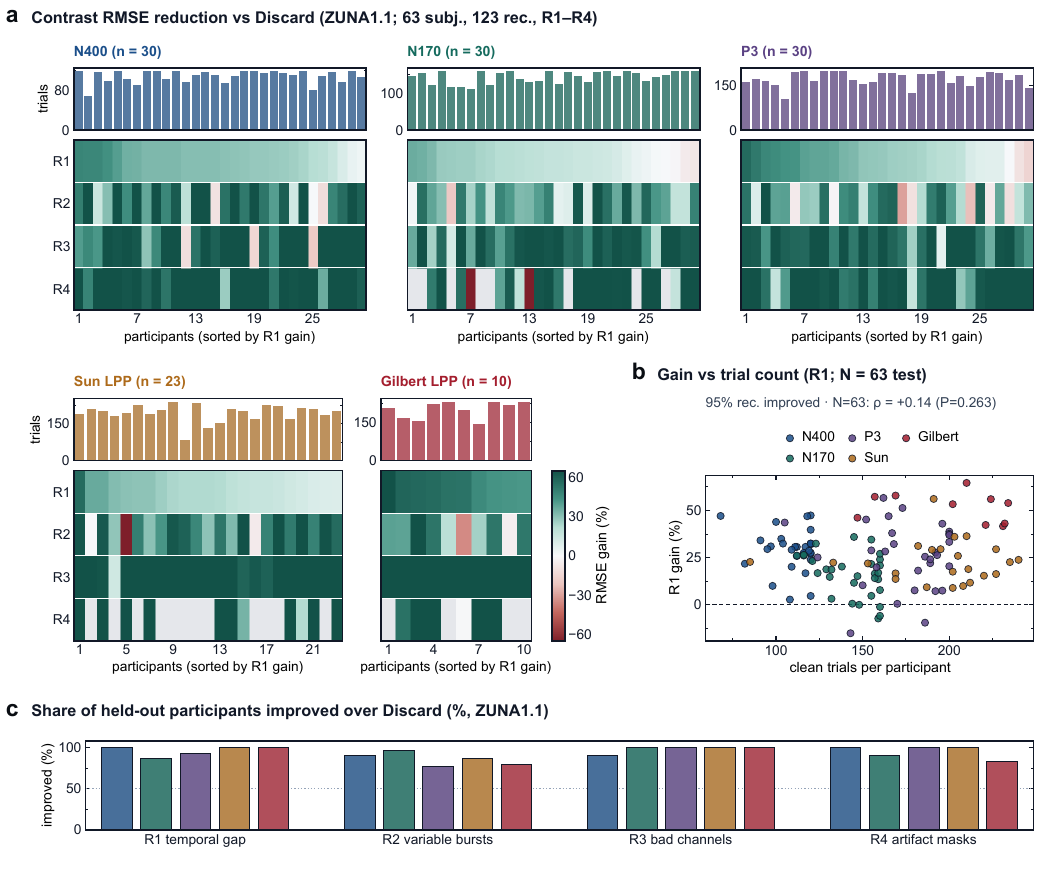}
  \caption{\textbf{Participant-level contrast error reduction across 63 unique held-out participants (\vNsubTotal\ records; ZUNA1.1, R1--R4).} (\textbf{a}) Per-record contrast RMSE reduction relative to Discard across all four controlled corruption regimes, sorted by R1 gain within each paradigm (light gray cells in R4 denote unaffected records with zero corrupted readout samples); top bars show clean trial counts. (\textbf{b}) R1 gain plotted against clean trial count across all \vNsubTotal\ records, with formal Spearman rank correlation evaluated on $N=63$ strictly independent participant averages ($\rho=+0.14$, $P=0.26$). (\textbf{c}) Fraction of affected records improved relative to Discard in each paradigm and regime.}
  \label{fig:si_heatmap}
\end{figure}

\begin{figure}[p]
  \centering
  \includegraphics[width=\textwidth]{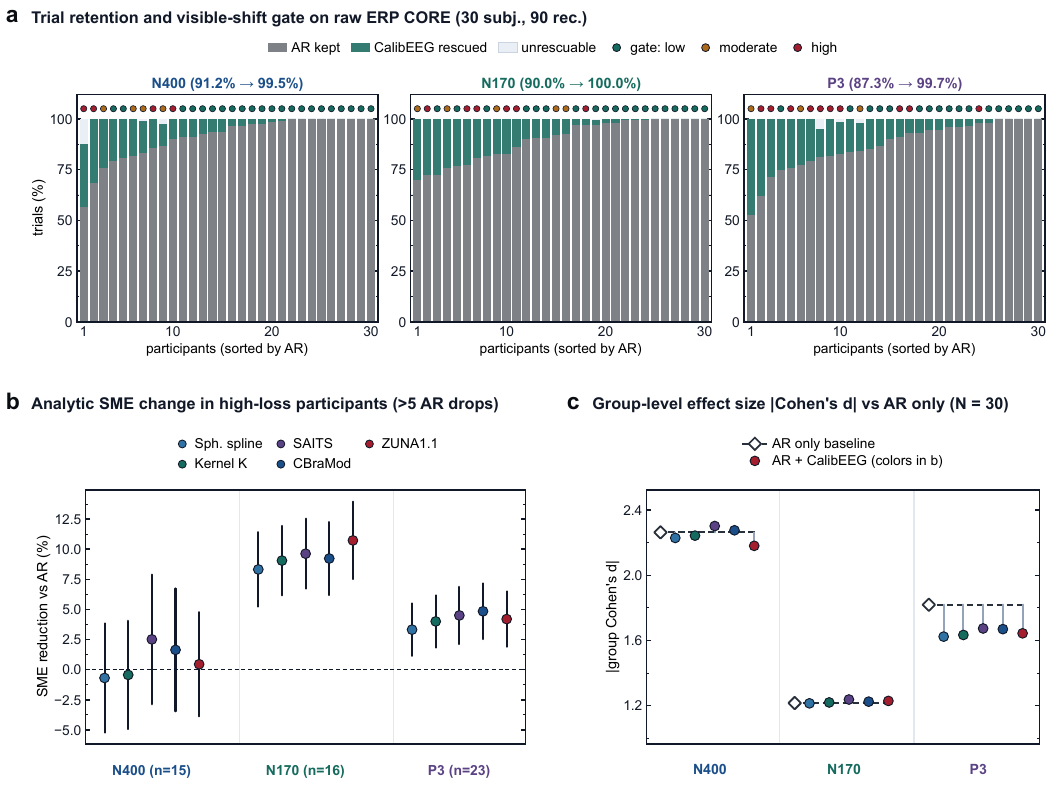}
  \caption{\textbf{Raw-trial rescue audit on unrejected ERP CORE recordings (R5; 30 unique participants across 3 tasks, 90 sessions).} (\textbf{a}) Trial retention per session sorted by Autoreject retention (slate, Autoreject-kept; sage-teal, CalibEEG-rescued; light gray, unrescuable epochs with $<35\%$ observed samples); dots above each bar show the visible-shift gate decision (sage-teal, low; ochre, moderate; burgundy, high shift). (\textbf{b}) Mean $\pm$ 95\% CI analytic SME reduction in high-loss participants ($>5$ Autoreject rejections) across all five predictors wrapped in CalibEEG. (\textbf{c}) Absolute group-level Cohen's $d$ of the primary ERP contrast comparing each calibrated rescue estimator (filled lollipops) against the Autoreject-only baseline (open diamonds and dashed brackets; $N=30$ per paradigm).}
  \label{fig:si_r5}
\end{figure}

\begin{figure}[p]
  \centering
  \includegraphics[width=\textwidth]{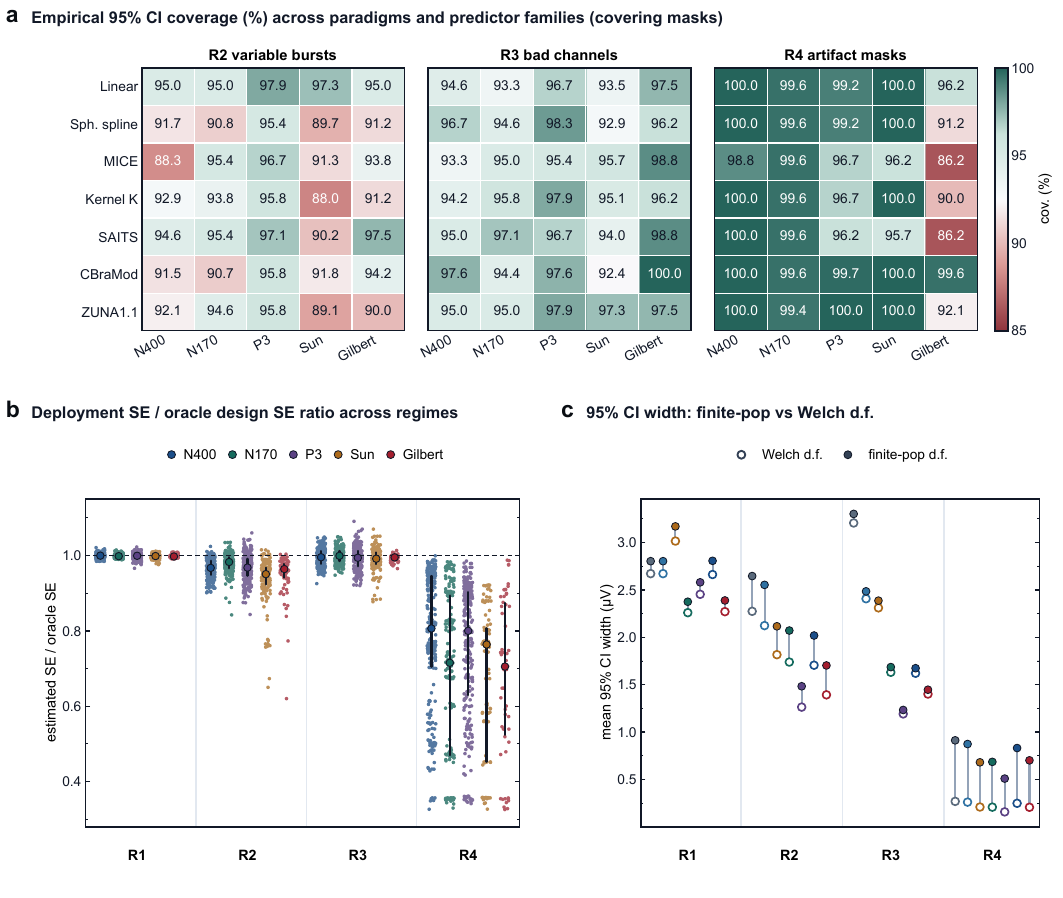}
  \caption{\textbf{Multi-block interval coverage, oracle standard-error calibration and interval widths under covering shadow-mask calibration.} (\textbf{a}) Empirical 95\% confidence-interval coverage (\%) for every paradigm--predictor cell in R2, R3 and R4. (\textbf{b}) Distribution of the ratio of deployment design SE to oracle design SE (points, participant--predictor pairs; vertical bars and dots, IQR and median) across all four regimes and five paradigms. (\textbf{c}) Mean 95\% CI width comparing Welch ($n_b-1$) and finite-population ($\min(n_b,N-n_b)-1$) degrees of freedom across all seven predictor families and four regimes.}
  \label{fig:si_coverage}
\end{figure}

%% file: tables/tabS1_all_regimes_full.tex
% Auto-generated by 16_generate_tables.py
\begin{table}[p]
\centering
\caption{\textbf{ERP CORE N400 ($n=30$), primary contrast.} Calibrated ROI waveform RMSE (WF), calibrated and direct contrast RMSE, mean absolute calibrated and direct bias ($\mu$V); coverage of 95\% intervals with finite-population (Cov.) and Welch (Cov.$_W$) degrees of freedom, and under geometry-matched blind-spot masks (Cov.$_G$, R2--R4).}
\label{tab:si_full_erp_core_n400}
\scriptsize
\setlength{\tabcolsep}{3.4pt}
\begin{tabular}{@{}llccccccccc@{}}
\toprule
Regime & Predictor & WF & Cal.\ RMSE & Dir.\ RMSE & Cal.\ $|$bias$|$ & Dir.\ $|$bias$|$ & Discard & Cov. & Cov.$_W$ & Cov.$_G$ \\
\midrule
\multirow{9}{*}{R1} & Linear & 1.180 & 0.891 & 1.369 & 0.116 & 1.128 & 1.143 & 96.1 & 95.0 & -- \\
 & Sph.\ spline & 1.180 & 0.891 & 1.369 & 0.116 & 1.128 & 1.143 & 96.1 & 95.0 & -- \\
 & MICE & 1.338 & 1.138 & 2.151 & 0.128 & 1.936 & 1.143 & 96.3 & 95.5 & -- \\
 & Kernel $K$ & 1.158 & 0.813 & 1.107 & 0.091 & 0.841 & 1.143 & 96.2 & 95.4 & -- \\
 & SAITS & 1.188 & 0.892 & 1.513 & 0.109 & 1.318 & 1.143 & 96.0 & 95.2 & -- \\
 & CBraMod (pre) & 1.302 & 0.998 & 1.507 & 0.104 & 1.256 & 1.143 & 96.6 & 95.9 & -- \\
 & CBraMod (rand) & 1.147 & 0.803 & 1.345 & 0.092 & 1.157 & 1.143 & 96.6 & 95.7 & -- \\
 & ZUNA1.1 (pre) & \textbf{1.123} & 0.791 & 1.510 & 0.087 & 1.349 & 1.143 & 96.7 & 96.1 & -- \\
 & ZUNA1.1 (rand) & 1.196 & 0.889 & 1.364 & 0.116 & 1.122 & 1.143 & 96.2 & 95.0 & -- \\
\midrule
\multirow{8}{*}{R2} & Linear & 1.165 & 0.773 & 0.993 & 0.250 & 0.687 & 1.008 & 95.0 & 93.8 & 85.4 \\
 & Sph.\ spline & 1.074 & 0.802 & 0.812 & 0.254 & 0.376 & 1.008 & 91.7 & 87.5 & 87.1 \\
 & MICE & 1.136 & 0.826 & 1.367 & 0.383 & 1.213 & 1.008 & 88.3 & 84.2 & 79.6 \\
 & Kernel $K$ & 0.964 & 0.674 & 0.721 & 0.207 & 0.389 & 1.008 & 92.9 & 90.8 & 87.1 \\
 & SAITS & \textbf{0.675} & 0.460 & 0.680 & 0.157 & 0.536 & 1.008 & 94.6 & 90.0 & 86.2 \\
 & CBraMod (pre) & 0.937 & 0.643 & 0.823 & 0.172 & 0.555 & 1.008 & 91.5 & 88.6 & 85.0 \\
 & CBraMod (rand) & 0.952 & 0.639 & 0.839 & 0.176 & 0.577 & 1.008 & 93.2 & 89.7 & 86.7 \\
 & ZUNA1.1 (pre) & 0.714 & 0.499 & 0.539 & 0.146 & 0.283 & 1.008 & 92.1 & 89.6 & 90.4 \\
\midrule
\multirow{8}{*}{R3} & Linear & 1.561 & 1.195 & 1.805 & 0.338 & 1.595 & 1.497 & 94.6 & 94.6 & 94.6 \\
 & Sph.\ spline & 0.996 & 0.949 & 0.749 & 0.336 & 0.417 & 1.497 & 96.7 & 96.7 & 96.7 \\
 & MICE & 1.266 & 1.013 & 1.702 & 0.296 & 1.534 & 1.497 & 93.3 & 93.3 & 93.3 \\
 & Kernel $K$ & 0.783 & 0.649 & 0.578 & 0.237 & 0.360 & 1.497 & 94.2 & 93.8 & 93.8 \\
 & SAITS & \textbf{0.607} & 0.454 & 0.527 & 0.161 & 0.411 & 1.497 & 95.0 & 95.0 & 93.8 \\
 & CBraMod (pre) & 0.708 & 0.523 & 0.617 & 0.146 & 0.476 & 1.497 & 97.6 & 97.4 & 96.8 \\
 & CBraMod (rand) & 0.780 & 0.635 & 0.610 & 0.197 & 0.415 & 1.497 & 95.3 & 95.0 & 94.9 \\
 & ZUNA1.1 (pre) & 0.678 & 0.576 & 0.488 & 0.204 & 0.303 & 1.497 & 95.0 & 95.0 & 95.4 \\
\midrule
\multirow{9}{*}{R4} & Linear & 0.247 & 0.140 & 0.169 & 0.075 & 0.115 & 0.314 & 100.0 & 93.3 & 71.7 \\
 & Sph.\ spline & 0.302 & 0.183 & 0.172 & 0.081 & 0.085 & 0.314 & 100.0 & 95.0 & 79.2 \\
 & MICE & 0.308 & 0.217 & 0.274 & 0.142 & 0.214 & 0.314 & 98.8 & 74.2 & 56.2 \\
 & Kernel $K$ & 0.261 & 0.150 & 0.146 & 0.069 & 0.079 & 0.314 & 100.0 & 93.8 & 76.7 \\
 & SAITS & 0.238 & 0.164 & 0.189 & 0.120 & 0.147 & 0.314 & 100.0 & 82.9 & 66.7 \\
 & CBraMod (pre) & 0.252 & 0.140 & 0.144 & 0.054 & 0.067 & 0.314 & 100.0 & 94.0 & 76.5 \\
 & CBraMod (rand) & 0.305 & 0.172 & 0.181 & 0.056 & 0.085 & 0.314 & 100.0 & 93.1 & 75.1 \\
 & ZUNA1.1 (pre) & \textbf{0.191} & 0.129 & 0.161 & 0.044 & 0.085 & 0.314 & 100.0 & 93.9 & 78.3 \\
 & ZUNA1.1 (rand) & 0.304 & 0.179 & 0.164 & 0.078 & 0.085 & 0.314 & 100.0 & 94.7 & 78.9 \\
\bottomrule
\end{tabular}
\end{table}

\begin{table}[p]
\centering
\caption{\textbf{ERP CORE N170 ($n=30$), primary contrast.} Calibrated ROI waveform RMSE (WF), calibrated and direct contrast RMSE, mean absolute calibrated and direct bias ($\mu$V); coverage of 95\% intervals with finite-population (Cov.) and Welch (Cov.$_W$) degrees of freedom, and under geometry-matched blind-spot masks (Cov.$_G$, R2--R4).}
\label{tab:si_full_erp_core_n170}
\scriptsize
\setlength{\tabcolsep}{3.4pt}
\begin{tabular}{@{}llccccccccc@{}}
\toprule
Regime & Predictor & WF & Cal.\ RMSE & Dir.\ RMSE & Cal.\ $|$bias$|$ & Dir.\ $|$bias$|$ & Discard & Cov. & Cov.$_W$ & Cov.$_G$ \\
\midrule
\multirow{9}{*}{R1} & Linear & 0.703 & 0.664 & 1.244 & 0.083 & 1.076 & 0.619 & 96.5 & 95.9 & -- \\
 & Sph.\ spline & 0.703 & 0.664 & 1.244 & 0.083 & 1.076 & 0.619 & 96.5 & 95.9 & -- \\
 & MICE & 0.643 & 0.583 & 1.155 & 0.076 & 1.036 & 0.619 & 95.5 & 95.1 & -- \\
 & Kernel $K$ & 0.634 & 0.552 & 0.852 & 0.069 & 0.688 & 0.619 & 95.9 & 95.4 & -- \\
 & SAITS & 0.602 & 0.518 & 1.094 & 0.058 & 0.984 & 0.619 & 96.2 & 95.5 & -- \\
 & CBraMod (pre) & 0.598 & 0.517 & 1.118 & 0.058 & 1.010 & 0.619 & 96.0 & 95.4 & -- \\
 & CBraMod (rand) & 0.600 & 0.518 & 1.126 & 0.058 & 1.019 & 0.619 & 95.8 & 95.6 & -- \\
 & ZUNA1.1 (pre) & \textbf{0.598} & 0.520 & 1.148 & 0.063 & 1.037 & 0.619 & 96.6 & 96.1 & -- \\
 & ZUNA1.1 (rand) & 0.706 & 0.665 & 1.249 & 0.083 & 1.080 & 0.619 & 96.6 & 95.8 & -- \\
\midrule
\multirow{8}{*}{R2} & Linear & 0.682 & 0.545 & 1.189 & 0.214 & 1.057 & 0.571 & 95.0 & 94.2 & 84.2 \\
 & Sph.\ spline & 0.795 & 0.682 & 0.849 & 0.257 & 0.551 & 0.571 & 90.8 & 90.8 & 86.7 \\
 & MICE & 0.579 & 0.426 & 0.942 & 0.190 & 0.848 & 0.571 & 95.4 & 93.8 & 90.0 \\
 & Kernel $K$ & 0.669 & 0.511 & 0.720 & 0.199 & 0.528 & 0.571 & 93.8 & 92.1 & 90.4 \\
 & SAITS & \textbf{0.448} & 0.326 & 0.693 & 0.129 & 0.590 & 0.571 & 95.4 & 95.4 & 89.6 \\
 & CBraMod (pre) & 0.692 & 0.548 & 0.876 & 0.208 & 0.723 & 0.571 & 90.7 & 89.4 & 87.9 \\
 & CBraMod (rand) & 0.693 & 0.551 & 0.824 & 0.202 & 0.647 & 0.571 & 92.6 & 91.3 & 88.6 \\
 & ZUNA1.1 (pre) & 0.455 & 0.353 & 0.593 & 0.117 & 0.474 & 0.571 & 94.6 & 93.8 & 93.8 \\
\midrule
\multirow{8}{*}{R3} & Linear & 0.963 & 0.920 & 1.703 & 0.245 & 1.543 & 0.856 & 93.3 & 91.7 & 91.7 \\
 & Sph.\ spline & 0.765 & 0.700 & 0.775 & 0.226 & 0.528 & 0.856 & 94.6 & 94.6 & 94.6 \\
 & MICE & 0.661 & 0.511 & 0.907 & 0.157 & 0.806 & 0.856 & 95.0 & 94.2 & 94.2 \\
 & Kernel $K$ & 0.574 & 0.412 & 0.549 & 0.139 & 0.435 & 0.856 & 95.8 & 95.8 & 95.8 \\
 & SAITS & 0.385 & 0.300 & 0.397 & 0.105 & 0.312 & 0.856 & 97.1 & 96.2 & 95.4 \\
 & CBraMod (pre) & 0.619 & 0.488 & 0.722 & 0.158 & 0.593 & 0.856 & 94.4 & 94.2 & 94.0 \\
 & CBraMod (rand) & 0.621 & 0.494 & 0.716 & 0.165 & 0.585 & 0.856 & 94.0 & 93.7 & 93.9 \\
 & ZUNA1.1 (pre) & \textbf{0.381} & 0.330 & 0.355 & 0.103 & 0.238 & 0.856 & 95.0 & 95.0 & 95.4 \\
\midrule
\multirow{9}{*}{R4} & Linear & 0.081 & 0.078 & 0.120 & 0.038 & 0.077 & 0.069 & 99.6 & 92.1 & 58.3 \\
 & Sph.\ spline & 0.055 & 0.053 & 0.060 & 0.015 & 0.026 & 0.069 & 99.6 & 96.7 & 60.4 \\
 & MICE & 0.063 & 0.051 & 0.069 & 0.022 & 0.040 & 0.069 & 99.6 & 93.8 & 53.3 \\
 & Kernel $K$ & 0.048 & 0.043 & 0.049 & 0.013 & 0.023 & 0.069 & 99.6 & 96.7 & 59.2 \\
 & SAITS & 0.044 & 0.037 & 0.046 & 0.012 & 0.024 & 0.069 & 99.6 & 94.2 & 62.5 \\
 & CBraMod (pre) & 0.051 & 0.048 & 0.055 & 0.015 & 0.024 & 0.069 & 99.6 & 97.2 & 59.2 \\
 & CBraMod (rand) & 0.054 & 0.051 & 0.056 & 0.015 & 0.024 & 0.069 & 99.6 & 96.4 & 58.2 \\
 & ZUNA1.1 (pre) & \textbf{0.037} & 0.035 & 0.035 & 0.015 & 0.013 & 0.069 & 99.4 & 96.8 & 62.8 \\
 & ZUNA1.1 (rand) & 0.062 & 0.064 & 0.107 & 0.022 & 0.048 & 0.069 & 99.6 & 94.4 & 60.7 \\
\bottomrule
\end{tabular}
\end{table}

\begin{table}[p]
\centering
\caption{\textbf{ERP CORE P3 ($n=30$), primary contrast.} Calibrated ROI waveform RMSE (WF), calibrated and direct contrast RMSE, mean absolute calibrated and direct bias ($\mu$V); coverage of 95\% intervals with finite-population (Cov.) and Welch (Cov.$_W$) degrees of freedom, and under geometry-matched blind-spot masks (Cov.$_G$, R2--R4).}
\label{tab:si_full_erp_core_p3}
\scriptsize
\setlength{\tabcolsep}{3.4pt}
\begin{tabular}{@{}llccccccccc@{}}
\toprule
Regime & Predictor & WF & Cal.\ RMSE & Dir.\ RMSE & Cal.\ $|$bias$|$ & Dir.\ $|$bias$|$ & Discard & Cov. & Cov.$_W$ & Cov.$_G$ \\
\midrule
\multirow{9}{*}{R1} & Linear & 1.141 & 0.825 & 1.098 & 0.096 & 0.855 & 1.069 & 96.3 & 94.7 & -- \\
 & Sph.\ spline & 1.141 & 0.825 & 1.098 & 0.096 & 0.855 & 1.069 & 96.3 & 94.7 & -- \\
 & MICE & 1.280 & 1.029 & 1.751 & 0.132 & 1.541 & 1.069 & 95.8 & 94.1 & -- \\
 & Kernel $K$ & \textbf{1.069} & 0.685 & 0.880 & 0.078 & 0.651 & 1.069 & 96.7 & 95.5 & -- \\
 & SAITS & 1.127 & 0.762 & 1.343 & 0.100 & 1.193 & 1.069 & 96.0 & 94.3 & -- \\
 & CBraMod (pre) & 1.214 & 0.891 & 1.310 & 0.104 & 1.063 & 1.069 & 96.3 & 94.9 & -- \\
 & CBraMod (rand) & 1.170 & 0.828 & 1.225 & 0.103 & 1.004 & 1.069 & 96.0 & 94.3 & -- \\
 & ZUNA1.1 (pre) & 1.089 & 0.741 & 1.186 & 0.090 & 1.004 & 1.069 & 96.7 & 94.9 & -- \\
 & ZUNA1.1 (rand) & 1.163 & 0.838 & 1.118 & 0.096 & 0.873 & 1.069 & 95.9 & 94.4 & -- \\
\midrule
\multirow{8}{*}{R2} & Linear & 1.183 & 0.753 & 1.057 & 0.261 & 0.791 & 0.881 & 97.9 & 95.0 & 88.8 \\
 & Sph.\ spline & 1.132 & 0.866 & 0.897 & 0.262 & 0.407 & 0.881 & 95.4 & 89.6 & 87.1 \\
 & MICE & 1.150 & 0.760 & 1.348 & 0.285 & 1.199 & 0.881 & 96.7 & 94.6 & 87.9 \\
 & Kernel $K$ & 1.011 & 0.722 & 0.767 & 0.223 & 0.378 & 0.881 & 95.8 & 88.3 & 86.7 \\
 & SAITS & \textbf{0.709} & 0.471 & 0.707 & 0.094 & 0.560 & 0.881 & 97.1 & 91.7 & 87.5 \\
 & CBraMod (pre) & 1.001 & 0.701 & 0.877 & 0.192 & 0.571 & 0.881 & 95.8 & 91.3 & 87.1 \\
 & CBraMod (rand) & 1.061 & 0.772 & 0.938 & 0.228 & 0.605 & 0.881 & 95.1 & 90.3 & 86.8 \\
 & ZUNA1.1 (pre) & 0.809 & 0.571 & 0.654 & 0.158 & 0.382 & 0.881 & 95.8 & 89.6 & 87.5 \\
\midrule
\multirow{8}{*}{R3} & Linear & 1.412 & 0.939 & 1.392 & 0.214 & 1.219 & 1.268 & 96.7 & 95.0 & 95.0 \\
 & Sph.\ spline & 0.906 & 0.822 & 0.672 & 0.260 & 0.264 & 1.268 & 98.3 & 96.7 & 96.7 \\
 & MICE & 1.120 & 0.829 & 1.392 & 0.269 & 1.251 & 1.268 & 95.4 & 95.0 & 95.0 \\
 & Kernel $K$ & 0.701 & 0.522 & 0.476 & 0.159 & 0.273 & 1.268 & 97.9 & 97.9 & 97.9 \\
 & SAITS & \textbf{0.527} & 0.353 & 0.447 & 0.101 & 0.342 & 1.268 & 96.7 & 96.2 & 97.1 \\
 & CBraMod (pre) & 0.696 & 0.524 & 0.619 & 0.158 & 0.470 & 1.268 & 97.6 & 97.4 & 96.8 \\
 & CBraMod (rand) & 0.719 & 0.549 & 0.605 & 0.158 & 0.437 & 1.268 & 98.5 & 98.2 & 97.9 \\
 & ZUNA1.1 (pre) & 0.656 & 0.510 & 0.528 & 0.110 & 0.332 & 1.268 & 97.9 & 96.2 & 97.1 \\
\midrule
\multirow{9}{*}{R4} & Linear & 0.314 & 0.225 & 0.280 & 0.160 & 0.216 & 0.440 & 99.2 & 82.9 & 59.2 \\
 & Sph.\ spline & 0.304 & 0.216 & 0.209 & 0.141 & 0.134 & 0.440 & 99.2 & 81.2 & 64.6 \\
 & MICE & 0.395 & 0.315 & 0.371 & 0.260 & 0.320 & 0.440 & 96.7 & 69.2 & 52.9 \\
 & Kernel $K$ & 0.273 & 0.192 & 0.188 & 0.134 & 0.132 & 0.440 & 96.7 & 81.2 & 62.9 \\
 & SAITS & 0.235 & 0.186 & 0.199 & 0.148 & 0.165 & 0.440 & 96.2 & 78.8 & 60.4 \\
 & CBraMod (pre) & 0.280 & 0.181 & 0.163 & 0.098 & 0.083 & 0.440 & 99.7 & 90.3 & 71.0 \\
 & CBraMod (rand) & 0.318 & 0.201 & 0.199 & 0.108 & 0.103 & 0.440 & 99.6 & 93.8 & 71.1 \\
 & ZUNA1.1 (pre) & \textbf{0.194} & 0.121 & 0.119 & 0.072 & 0.060 & 0.440 & 100.0 & 93.1 & 76.8 \\
 & ZUNA1.1 (rand) & 0.301 & 0.212 & 0.164 & 0.140 & 0.096 & 0.440 & 99.6 & 82.5 & 68.5 \\
\bottomrule
\end{tabular}
\end{table}

\begin{table}[p]
\centering
\caption{\textbf{Sun 2023 LPP ($n=23$), primary contrast.} Calibrated ROI waveform RMSE (WF), calibrated and direct contrast RMSE, mean absolute calibrated and direct bias ($\mu$V); coverage of 95\% intervals with finite-population (Cov.) and Welch (Cov.$_W$) degrees of freedom, and under geometry-matched blind-spot masks (Cov.$_G$, R2--R4).}
\label{tab:si_full_sun2023}
\scriptsize
\setlength{\tabcolsep}{3.4pt}
\begin{tabular}{@{}llccccccccc@{}}
\toprule
Regime & Predictor & WF & Cal.\ RMSE & Dir.\ RMSE & Cal.\ $|$bias$|$ & Dir.\ $|$bias$|$ & Discard & Cov. & Cov.$_W$ & Cov.$_G$ \\
\midrule
\multirow{9}{*}{R1} & Linear & 0.884 & 0.658 & 0.646 & 0.074 & 0.354 & 0.656 & 96.2 & 95.7 & -- \\
 & Sph.\ spline & 0.884 & 0.658 & 0.646 & 0.074 & 0.354 & 0.656 & 96.2 & 95.7 & -- \\
 & MICE & 0.859 & 0.626 & 0.672 & 0.064 & 0.435 & 0.656 & 94.6 & 94.3 & -- \\
 & Kernel $K$ & 0.806 & 0.512 & 0.519 & 0.051 & 0.300 & 0.656 & 95.7 & 95.2 & -- \\
 & SAITS & 0.860 & 0.618 & 0.650 & 0.075 & 0.389 & 0.656 & 96.5 & 95.7 & -- \\
 & CBraMod (pre) & 0.875 & 0.637 & 0.652 & 0.083 & 0.393 & 0.656 & 95.5 & 94.9 & -- \\
 & CBraMod (rand) & 0.802 & 0.511 & 0.527 & 0.053 & 0.311 & 0.656 & 95.9 & 95.2 & -- \\
 & ZUNA1.1 (pre) & \textbf{0.775} & 0.492 & 0.576 & 0.052 & 0.391 & 0.656 & 97.1 & 95.9 & -- \\
 & ZUNA1.1 (rand) & 0.889 & 0.657 & 0.643 & 0.074 & 0.352 & 0.656 & 96.3 & 95.9 & -- \\
\midrule
\multirow{8}{*}{R2} & Linear & 0.798 & 0.513 & 0.585 & 0.170 & 0.383 & 0.531 & 97.3 & 93.5 & 83.2 \\
 & Sph.\ spline & 0.576 & 0.415 & 0.421 & 0.132 & 0.168 & 0.531 & 89.7 & 85.9 & 80.4 \\
 & MICE & 0.644 & 0.383 & 0.444 & 0.139 & 0.293 & 0.531 & 91.3 & 87.0 & 81.5 \\
 & Kernel $K$ & 0.561 & 0.400 & 0.397 & 0.125 & 0.157 & 0.531 & 88.0 & 85.9 & 81.5 \\
 & SAITS & \textbf{0.410} & 0.272 & 0.281 & 0.101 & 0.159 & 0.531 & 90.2 & 87.5 & 82.1 \\
 & CBraMod (pre) & 0.541 & 0.363 & 0.388 & 0.115 & 0.188 & 0.531 & 91.8 & 87.0 & 85.1 \\
 & CBraMod (rand) & 0.552 & 0.375 & 0.404 & 0.120 & 0.201 & 0.531 & 92.0 & 87.1 & 83.9 \\
 & ZUNA1.1 (pre) & 0.419 & 0.290 & 0.294 & 0.109 & 0.142 & 0.531 & 89.1 & 84.2 & 85.9 \\
\midrule
\multirow{8}{*}{R3} & Linear & 1.156 & 0.892 & 0.772 & 0.267 & 0.465 & 0.799 & 93.5 & 93.5 & 93.5 \\
 & Sph.\ spline & 0.380 & 0.303 & 0.246 & 0.085 & 0.113 & 0.799 & 92.9 & 92.4 & 92.4 \\
 & MICE & 0.659 & 0.394 & 0.364 & 0.084 & 0.226 & 0.799 & 95.7 & 94.6 & 94.6 \\
 & Kernel $K$ & 0.371 & 0.277 & 0.222 & 0.078 & 0.099 & 0.799 & 95.1 & 94.6 & 94.6 \\
 & SAITS & 0.336 & 0.236 & 0.216 & 0.073 & 0.138 & 0.799 & 94.0 & 94.0 & 92.9 \\
 & CBraMod (pre) & 0.377 & 0.299 & 0.244 & 0.084 & 0.112 & 0.799 & 92.4 & 92.4 & 92.4 \\
 & CBraMod (rand) & 0.376 & 0.297 & 0.242 & 0.083 & 0.111 & 0.799 & 93.1 & 92.8 & 92.6 \\
 & ZUNA1.1 (pre) & \textbf{0.330} & 0.202 & 0.175 & 0.037 & 0.089 & 0.799 & 97.3 & 97.3 & 97.8 \\
\midrule
\multirow{9}{*}{R4} & Linear & 0.066 & 0.052 & 0.063 & 0.038 & 0.048 & 0.105 & 100.0 & 94.0 & 34.8 \\
 & Sph.\ spline & 0.048 & 0.026 & 0.027 & 0.017 & 0.019 & 0.105 & 100.0 & 97.3 & 41.3 \\
 & MICE & 0.086 & 0.074 & 0.080 & 0.063 & 0.069 & 0.105 & 96.2 & 92.9 & 35.3 \\
 & Kernel $K$ & 0.047 & 0.024 & 0.025 & 0.015 & 0.017 & 0.105 & 100.0 & 97.8 & 50.0 \\
 & SAITS & 0.066 & 0.059 & 0.064 & 0.053 & 0.057 & 0.105 & 95.7 & 93.5 & 45.7 \\
 & CBraMod (pre) & 0.047 & 0.025 & 0.026 & 0.017 & 0.018 & 0.105 & 100.0 & 97.5 & 44.2 \\
 & CBraMod (rand) & 0.047 & 0.025 & 0.026 & 0.016 & 0.018 & 0.105 & 100.0 & 97.6 & 43.7 \\
 & ZUNA1.1 (pre) & \textbf{0.030} & 0.019 & 0.020 & 0.009 & 0.010 & 0.105 & 100.0 & 97.6 & 44.7 \\
 & ZUNA1.1 (rand) & 0.048 & 0.026 & 0.027 & 0.018 & 0.019 & 0.105 & 100.0 & 97.3 & 45.3 \\
\bottomrule
\end{tabular}
\end{table}

\begin{table}[p]
\centering
\caption{\textbf{Gilbert 2026 LPP ($n=10$), primary contrast.} Calibrated ROI waveform RMSE (WF), calibrated and direct contrast RMSE, mean absolute calibrated and direct bias ($\mu$V); coverage of 95\% intervals with finite-population (Cov.) and Welch (Cov.$_W$) degrees of freedom, and under geometry-matched blind-spot masks (Cov.$_G$, R2--R4).}
\label{tab:si_full_gilbert2026}
\scriptsize
\setlength{\tabcolsep}{3.4pt}
\begin{tabular}{@{}llccccccccc@{}}
\toprule
Regime & Predictor & WF & Cal.\ RMSE & Dir.\ RMSE & Cal.\ $|$bias$|$ & Dir.\ $|$bias$|$ & Discard & Cov. & Cov.$_W$ & Cov.$_G$ \\
\midrule
\multirow{9}{*}{R1} & Linear & 0.480 & 0.224 & 0.194 & 0.035 & 0.081 & 0.407 & 97.4 & 97.2 & -- \\
 & Sph.\ spline & 0.480 & 0.224 & 0.194 & 0.035 & 0.081 & 0.407 & 97.4 & 97.2 & -- \\
 & MICE & 0.582 & 0.314 & 0.283 & 0.027 & 0.125 & 0.407 & 94.8 & 94.8 & -- \\
 & Kernel $K$ & 0.464 & 0.205 & 0.180 & 0.026 & 0.082 & 0.407 & 97.2 & 96.8 & -- \\
 & SAITS & 0.522 & 0.236 & 0.207 & 0.027 & 0.075 & 0.407 & 96.0 & 95.4 & -- \\
 & CBraMod (pre) & 0.455 & 0.208 & 0.190 & 0.027 & 0.098 & 0.407 & 97.7 & 97.5 & -- \\
 & CBraMod (rand) & 0.456 & 0.205 & 0.186 & 0.028 & 0.091 & 0.407 & 97.3 & 97.1 & -- \\
 & ZUNA1.1 (pre) & \textbf{0.449} & 0.199 & 0.181 & 0.028 & 0.090 & 0.407 & 98.3 & 98.1 & -- \\
 & ZUNA1.1 (rand) & 0.480 & 0.224 & 0.194 & 0.035 & 0.081 & 0.407 & 97.3 & 97.1 & -- \\
\midrule
\multirow{8}{*}{R2} & Linear & 0.500 & 0.259 & 0.242 & 0.070 & 0.075 & 0.286 & 95.0 & 83.8 & 70.0 \\
 & Sph.\ spline & 0.532 & 0.275 & 0.271 & 0.130 & 0.124 & 0.286 & 91.2 & 91.2 & 80.0 \\
 & MICE & 0.519 & 0.236 & 0.246 & 0.068 & 0.139 & 0.286 & 93.8 & 90.0 & 81.2 \\
 & Kernel $K$ & 0.459 & 0.196 & 0.195 & 0.073 & 0.095 & 0.286 & 91.2 & 85.0 & 77.5 \\
 & SAITS & 0.398 & 0.152 & 0.171 & 0.045 & 0.089 & 0.286 & 97.5 & 88.8 & 81.2 \\
 & CBraMod (pre) & 0.452 & 0.213 & 0.230 & 0.082 & 0.128 & 0.286 & 94.2 & 86.2 & 74.6 \\
 & CBraMod (rand) & 0.458 & 0.205 & 0.210 & 0.077 & 0.112 & 0.286 & 94.2 & 87.9 & 75.4 \\
 & ZUNA1.1 (pre) & \textbf{0.345} & 0.173 & 0.164 & 0.061 & 0.063 & 0.286 & 90.0 & 83.8 & 80.0 \\
\midrule
\multirow{8}{*}{R3} & Linear & 0.262 & 0.075 & 0.077 & 0.012 & 0.030 & 0.114 & 97.5 & 93.8 & 67.5 \\
 & Sph.\ spline & 0.213 & 0.056 & 0.058 & 0.015 & 0.021 & 0.114 & 96.2 & 91.2 & 67.5 \\
 & MICE & 0.251 & 0.061 & 0.065 & 0.013 & 0.031 & 0.114 & 98.8 & 96.2 & 70.0 \\
 & Kernel $K$ & 0.187 & 0.043 & 0.044 & 0.010 & 0.015 & 0.114 & 96.2 & 95.0 & 68.8 \\
 & SAITS & 0.173 & 0.040 & 0.039 & 0.008 & 0.016 & 0.114 & 98.8 & 95.0 & 65.0 \\
 & CBraMod (pre) & 0.166 & 0.044 & 0.046 & 0.011 & 0.021 & 0.114 & 100.0 & 96.2 & 75.0 \\
 & CBraMod (rand) & 0.175 & 0.048 & 0.050 & 0.010 & 0.020 & 0.114 & 98.3 & 96.3 & 69.6 \\
 & ZUNA1.1 (pre) & \textbf{0.108} & 0.025 & 0.024 & 0.009 & 0.011 & 0.114 & 97.5 & 92.5 & 67.5 \\
\midrule
\multirow{9}{*}{R4} & Linear & 0.184 & 0.057 & 0.060 & 0.053 & 0.057 & 0.091 & 96.2 & 81.2 & 40.0 \\
 & Sph.\ spline & 0.198 & 0.057 & 0.065 & 0.053 & 0.063 & 0.091 & 91.2 & 80.0 & 37.5 \\
 & MICE & 0.223 & 0.073 & 0.081 & 0.070 & 0.078 & 0.091 & 86.2 & 76.2 & 25.0 \\
 & Kernel $K$ & 0.181 & 0.051 & 0.058 & 0.048 & 0.055 & 0.091 & 90.0 & 80.0 & 27.5 \\
 & SAITS & 0.193 & 0.060 & 0.066 & 0.058 & 0.064 & 0.091 & 86.2 & 70.0 & 31.2 \\
 & CBraMod (pre) & 0.145 & 0.023 & 0.022 & 0.019 & 0.019 & 0.091 & 99.6 & 94.6 & 43.8 \\
 & CBraMod (rand) & 0.153 & 0.034 & 0.037 & 0.029 & 0.034 & 0.091 & 96.2 & 90.8 & 39.2 \\
 & ZUNA1.1 (pre) & \textbf{0.131} & 0.031 & 0.034 & 0.029 & 0.033 & 0.091 & 92.1 & 73.3 & 33.8 \\
 & ZUNA1.1 (rand) & 0.198 & 0.057 & 0.065 & 0.053 & 0.063 & 0.091 & 91.2 & 80.0 & 35.0 \\
\bottomrule
\end{tabular}
\end{table}

%% file: tables/tabS3_r5_rescue.tex
% Auto-generated by 16_generate_tables.py
\begin{table}[t]
\centering
\caption{\textbf{Raw-trial rescue on ERP CORE (R5; 30 unique participants across 3 tasks, 90 sessions).} Retention, mean analytic SME and total SE ($\mu$V), SME change in participants losing more than five epochs, and group Cohen's $d$ of the contrast; gate counts are low/moderate/high shift.}
\label{tab:si_r5}
\scriptsize
\setlength{\tabcolsep}{3.5pt}
\begin{tabular}{@{}llccccc@{}}
\toprule
Paradigm (gate) & Estimator & Retention (\%) & SME & Total SE & High-loss $\Delta$SME (\%) & Group $d$ \\
\midrule
\multirow{6}{*}{\shortstack[l]{N400\\(22/4/4)}} & Autoreject only & 91.2 & 2.111 & 2.111 & -- & -2.264 \\
 & + CalibEEG, spline & 99.5 & 2.126 & 2.165 & +0.52 & -2.229 \\
 & + CalibEEG, kernel $K$ & 99.5 & 2.122 & 2.159 & +0.18 & -2.243 \\
 & + CalibEEG, SAITS & 99.5 & 2.066 & 2.105 & -4.47 & -2.302 \\
 & + CalibEEG, CBraMod & 99.5 & 2.083 & 2.133 & -3.17 & -2.276 \\
 & + CalibEEG, ZUNA1.1 & 99.5 & 2.112 & 2.132 & -0.77 & -2.181 \\
\midrule
\multirow{6}{*}{\shortstack[l]{N170\\(19/5/6)}} & Autoreject only & 90.0 & 1.129 & 1.129 & -- & -1.216 \\
 & + CalibEEG, spline & 100.0 & 1.087 & 1.103 & -8.47 & -1.215 \\
 & + CalibEEG, kernel $K$ & 100.0 & 1.082 & 1.096 & -9.24 & -1.220 \\
 & + CalibEEG, SAITS & 100.0 & 1.078 & 1.089 & -9.80 & -1.238 \\
 & + CalibEEG, CBraMod & 100.0 & 1.081 & 1.094 & -9.36 & -1.225 \\
 & + CalibEEG, ZUNA1.1 & 100.0 & 1.072 & 1.085 & -10.83 & -1.230 \\
\midrule
\multirow{6}{*}{\shortstack[l]{P3\\(17/3/10)}} & Autoreject only & 87.3 & 1.896 & 1.896 & -- & +1.820 \\
 & + CalibEEG, spline & 99.7 & 1.842 & 1.875 & -3.54 & +1.624 \\
 & + CalibEEG, kernel $K$ & 99.7 & 1.828 & 1.858 & -4.47 & +1.634 \\
 & + CalibEEG, SAITS & 99.7 & 1.817 & 1.840 & -5.30 & +1.674 \\
 & + CalibEEG, CBraMod & 99.7 & 1.813 & 1.832 & -5.57 & +1.670 \\
 & + CalibEEG, ZUNA1.1 & 99.7 & 1.828 & 1.852 & -4.52 & +1.644 \\
\bottomrule
\end{tabular}
\end{table}

%% file: tables/tabS2_pretraining.tex
% Auto-generated by 16_generate_tables.py
\begin{table}[t]
\centering
\caption{\textbf{Pretraining ablations.} Calibrated ROI waveform RMSE ($\mu$V) of pretrained and randomly initialized backbones (three seeds averaged within record). Relative gain is defined as $0\%$ on unaffected R4 records with zero active readout masking ($\mathrm{RMSE}_{\mathrm{rand}}<10^{-9}\,\mu$V; $24/123$ records: 8 N170, 12 Sun, 4 Gilbert) to avoid near-zero division noise. $P_{\mathrm{Holm}}$ adjusts two-sided paired $t$-tests across the five paradigms. \emph{pooled (123 rec., desc.)} is a descriptive summary across all participant--paradigm records without cross-task $t/P$ tests; \emph{unique (63 subj.)} averages the three ERP CORE tasks within each repeated participant for strictly independent inference ($N=63$; unadjusted two-sided $P$); and \emph{active-masked (47 subj.)} reports the R4 sensitivity subset restricted to the $99/123$ records ($47$ unique participants) with $\mathrm{RMSE}_{\mathrm{rand}}\ge10^{-9}\,\mu$V. Full-cohort ($N=63$) absolute R4 RMSE reductions are $+0.056\,\mu$V ($t=+3.72, P=4.3\times10^{-4}$) for ZUNA1.1 and $+0.016\,\mu$V ($t=+4.26, P=7.2\times10^{-5}$) for CBraMod.}
\label{tab:si_pretrain}
\scriptsize
\setlength{\tabcolsep}{3.2pt}
\begin{tabular}{@{}lllcccccc@{}}
\toprule
Backbone & Regime & Paradigm & Pre. & Rand. & Gain (\%) & $t$ & $P_{\mathrm{Holm}}$ & $k/n$ ($d_z$) \\
\midrule
ZUNA1.1 & R1 & N400 & 1.123 & 1.196 & +5.72 & +6.77 & $6.0\times10^{-7}$ & 25/30 (+1.24) \\
ZUNA1.1 & R1 & N170 & 0.598 & 0.706 & +14.59 & +9.37 & $1.4\times10^{-9}$ & 30/30 (+1.71) \\
ZUNA1.1 & R1 & P3 & 1.089 & 1.163 & +5.76 & +5.79 & $5.7\times10^{-6}$ & 28/30 (+1.06) \\
ZUNA1.1 & R1 & Sun 2023 LPP & 0.775 & 0.889 & +12.43 & +10.22 & $3.2\times10^{-9}$ & 22/23 (+2.13) \\
ZUNA1.1 & R1 & Gilbert 2026 LPP & 0.449 & 0.480 & +7.10 & +2.94 & 0.017 & 8/10 (+0.93) \\
ZUNA1.1 & R1 & pooled (123 rec., desc.) & 0.867 & 0.953 & +9.26 & -- & -- & 113/123 (--) \\
ZUNA1.1 & R1 & unique (63 subj.) & 0.800 & 0.887 & +9.80 & +13.50 & $4.0\times10^{-20}$ & 60/63 (+1.70) \\
\midrule
ZUNA1.1 & R4 & N400 & 0.191 & 0.304 & +35.43 & +8.45 & $1.3\times10^{-8}$ & 28/30 (+1.54) \\
ZUNA1.1 & R4 & N170 & 0.037 & 0.062 & +23.94 & +3.91 & 0.002 & 20/30 (+0.71) \\
ZUNA1.1 & R4 & P3 & 0.194 & 0.301 & +30.15 & +6.87 & $6.1\times10^{-7}$ & 26/30 (+1.25) \\
ZUNA1.1 & R4 & Sun 2023 LPP & 0.030 & 0.048 & +6.76 & +1.14 & 0.268 & 8/23 (+0.24) \\
ZUNA1.1 & R4 & Gilbert 2026 LPP & 0.131 & 0.198 & +16.57 & +1.83 & 0.200 & 5/10 (+0.58) \\
ZUNA1.1 & R4 & pooled (123 rec., desc.) & 0.119 & 0.188 & +24.45 & -- & -- & 87/123 (--) \\
ZUNA1.1 & R4 & unique (63 subj.) & 0.099 & 0.155 & +19.31 & +6.21 & $4.9\times10^{-8}$ & 41/63 (+0.78) \\
ZUNA1.1 & R4 & active-masked (47 subj.) & 0.135 & 0.212 & +27.99 & +7.21 & $4.4\times10^{-9}$ & 41/47 (+1.05) \\
\midrule
CBraMod & R1 & N400 & 1.302 & 1.147 & -14.87 & -6.80 & $9.1\times10^{-7}$ & 1/30 (-1.24) \\
CBraMod & R1 & N170 & 0.598 & 0.600 & +0.20 & +0.87 & 0.782 & 18/30 (+0.16) \\
CBraMod & R1 & P3 & 1.214 & 1.170 & -4.09 & -3.58 & 0.004 & 7/30 (-0.65) \\
CBraMod & R1 & Sun 2023 LPP & 0.875 & 0.802 & -9.63 & -5.99 & $2.0\times10^{-5}$ & 1/23 (-1.25) \\
CBraMod & R1 & Gilbert 2026 LPP & 0.455 & 0.456 & +0.17 & +0.37 & 0.782 & 4/10 (+0.12) \\
CBraMod & R1 & pooled (123 rec., desc.) & 0.960 & 0.898 & -6.36 & -- & -- & 31/123 (--) \\
CBraMod & R1 & unique (63 subj.) & 0.886 & 0.828 & -6.46 & -7.73 & $1.2\times10^{-10}$ & 7/63 (-0.97) \\
\midrule
CBraMod & R4 & N400 & 0.252 & 0.305 & +26.75 & +7.49 & $1.5\times10^{-7}$ & 29/30 (+1.37) \\
CBraMod & R4 & N170 & 0.051 & 0.054 & +4.54 & +2.39 & 0.094 & 18/30 (+0.44) \\
CBraMod & R4 & P3 & 0.280 & 0.318 & +9.33 & +2.21 & 0.106 & 23/30 (+0.40) \\
CBraMod & R4 & Sun 2023 LPP & 0.047 & 0.047 & -0.02 & -0.06 & 0.983 & 4/23 (-0.01) \\
CBraMod & R4 & Gilbert 2026 LPP & 0.145 & 0.153 & -6.36 & -0.72 & 0.983 & 4/10 (-0.23) \\
CBraMod & R4 & pooled (123 rec., desc.) & 0.163 & 0.186 & +9.39 & -- & -- & 78/123 (--) \\
CBraMod & R4 & unique (63 subj.) & 0.133 & 0.149 & +5.43 & +2.84 & 0.006 & 37/63 (+0.36) \\
CBraMod & R4 & active-masked (47 subj.) & 0.183 & 0.206 & +8.68 & +3.07 & 0.004 & 37/47 (+0.45) \\
\bottomrule
\end{tabular}
\end{table}

%% file: tables/tabS4_mnar.tex
% Auto-generated by 16_generate_tables.py
\begin{table}[t]
\centering
\caption{\textbf{Outcome-dependent missingness.} Calibrated contrast RMSE ($\mu$V) for kernel $K$ and kernel $K$ shifted by $+1\,\mu$V, Discard RMSE, direct RMSE of the shifted predictor, and calibrated coverage across MNAR slopes $\gamma$; $\gamma^\ast$, smallest $\gamma$ at which calibrated RMSE reaches Discard.}
\label{tab:si_mnar}
\scriptsize
\setlength{\tabcolsep}{3.2pt}
\begin{tabular}{@{}lcccccc@{}}
\toprule
Paradigm ($\gamma^\ast$) & $\gamma$ & Cal.\ ($K$) & Cal.\ ($K{+}1$) & Discard & Direct ($K{+}1$) & Cov.\ (\%) \\
\midrule
\multirow{5}{*}{N400 (1.50)} & 0.0 & 0.8274 & 0.8274 & 1.2060 & 1.3126 & 95.4 \\
 & 0.5 & 0.8774 & 0.8774 & 1.1659 & 1.4171 & 93.4 \\
 & 1.0 & 0.8948 & 0.8948 & 1.0364 & 1.4740 & 91.9 \\
 & 1.5 & 0.8991 & 0.8991 & 0.8971 & 1.4819 & 89.8 \\
 & 2.0 & 0.8865 & 0.8865 & 0.8131 & 1.4888 & 88.0 \\
\midrule
\multirow{5}{*}{N170 (1.50)} & 0.0 & 0.5694 & 0.5694 & 0.6564 & 0.9688 & 94.7 \\
 & 0.5 & 0.5446 & 0.5446 & 0.6209 & 0.9579 & 95.8 \\
 & 1.0 & 0.5036 & 0.5036 & 0.5205 & 0.9168 & 96.2 \\
 & 1.5 & 0.4642 & 0.4642 & 0.4434 & 0.8978 & 96.8 \\
 & 2.0 & 0.4349 & 0.4349 & 0.3997 & 0.8886 & 97.7 \\
\midrule
\multirow{5}{*}{P3 ($>2$)} & 0.0 & 0.7192 & 0.7192 & 1.0874 & 0.8158 & 94.4 \\
 & 0.5 & 0.6994 & 0.6994 & 1.0280 & 0.7931 & 94.6 \\
 & 1.0 & 0.6787 & 0.6787 & 0.9046 & 0.7716 & 95.4 \\
 & 1.5 & 0.6654 & 0.6654 & 0.8111 & 0.7443 & 95.2 \\
 & 2.0 & 0.6437 & 0.6437 & 0.7550 & 0.7204 & 95.8 \\
\midrule
\multirow{5}{*}{Sun 2023 LPP ($>2$)} & 0.0 & 0.5458 & 0.5458 & 0.6861 & 0.6018 & 94.8 \\
 & 0.5 & 0.5243 & 0.5243 & 0.6370 & 0.6071 & 95.3 \\
 & 1.0 & 0.4880 & 0.4880 & 0.5494 & 0.5935 & 95.8 \\
 & 1.5 & 0.4537 & 0.4537 & 0.4905 & 0.5803 & 96.2 \\
 & 2.0 & 0.4327 & 0.4327 & 0.4436 & 0.5685 & 96.3 \\
\midrule
\multirow{5}{*}{Gilbert 2026 LPP ($>2$)} & 0.0 & 0.3534 & 0.3534 & 0.6338 & 0.3603 & 94.8 \\
 & 0.5 & 0.3450 & 0.3450 & 0.5997 & 0.3630 & 94.6 \\
 & 1.0 & 0.3316 & 0.3316 & 0.5560 & 0.3538 & 95.1 \\
 & 1.5 & 0.3381 & 0.3381 & 0.5208 & 0.3518 & 94.6 \\
 & 2.0 & 0.3230 & 0.3230 & 0.4891 & 0.3385 & 93.9 \\
\bottomrule
\end{tabular}
\end{table}